\documentclass[12pt]{article}
\usepackage{cite}
\usepackage{fontenc}
\usepackage{epsfig}
\usepackage{amssymb}
\usepackage{graphicx,color}
\usepackage{amsmath}
\usepackage{array}
\usepackage[center]{subfigure}
\usepackage{slashed}
\usepackage{appendix}
\usepackage{bbm}
\usepackage{mathrsfs}
\usepackage{ulem}
\usepackage{multirow}
\usepackage{hyperref}
\usepackage{ifthen}
\usepackage{float}
\renewcommand{\text}[1]{%
\ifthenelse{\equal{#1}{rf}}{r_{D\pi}}{}%
\ifthenelse{\equal{#1}{k2}}{k^2}{}%
\ifthenelse{\equal{#1}{q2}}{q^2}{}%
\ifthenelse{\equal{#1}{mpi}}{m_\pi}{}%
\ifthenelse{\equal{#1}{qbark}}{(k \cdot \bar{q})}{}%
\ifthenelse{\equal{#1}{qbarkbar}}{(\bar{k}\cdot \bar{q})}{}%
\ifthenelse{\equal{#1}{qkbar}}{(q\cdot \bar{k})}{}%
\ifthenelse{\equal{#1}{qk}}{(k\cdot q)}{}%
}
\definecolor{darkgreen}{RGB}{0,175,10}
\definecolor{brown}{RGB}{150,50,0}
\definecolor{AK}{rgb}{0,0,1.0}
\definecolor{}{rgb}{0.1,0.6,0.1}

\newcommand{\bra}[1]{\left\langle #1 \right|}
\newcommand{\ket}[1]{\left| #1 \right\rangle}

\newcommand{\be}{\begin{equation}}
\newcommand{\ee}{\end{equation}}
\newcommand{\ba}{\begin{eqnarray}}
\newcommand{\ea}{\end{eqnarray}}

\newcommand{\V}{{\cal V}}
\newcommand{\s}{{\cal S}}
\newcommand{\D}{{\cal D}}
\begin{document}
\begin{titlepage}
\pagestyle{empty}
\begin{flushright}
SI-HEP-2026-33\\
\end{flushright}
 \begin{center}
 {\Large \boldmath
   \textbf{
$D$-meson decay into pions and  invisible particles:
   prospects  for Belle II}\\[.5cm]}
 {\large N.~Akopov$^{\,a}$, A.~Khodjamirian$^{\,b}$, G.~Nazaryan$^{\,a}$ and G.~Karyan$^{\,a}$ }
\vspace*{0.4cm}

\textsl{
{}$^a\,$A.~Alikhanyan National Laboratory, Yerevan, Armenia\\[2mm]
${}^b\,$Theoretische Physik 1\,, Center for Particle Physics Siegen (CPPS),\\
and Cluster of Excellence “Color meets Flavor”
\,,\\
Universit\"at Siegen, D-57068 Siegen, Germany \\[3mm]
}

\begin{abstract}

In various charm-sector extensions of  Standard Model, the flavour-changing  $c\to u\, {\cal I} $ transitions
are predicted, where ${\cal I}$ is an object invisible for detection, such as an axion-like particle, 
light dark-matter boson or a pair of dark-matter fermions.
The Belle II experiment has a unique potential to search for these transitions, observed in a form of charmed hadron decays with a missing energy. We analyse in  detail the  $D^0\to \pi^+\pi^- {\cal I}$  decays for 
a set of generic models of new invisible ${\cal I}$-particles coupled 
to a $c\to u$ current. To obtain the  $D\to \pi^+\pi^-$  
form factors  contributing to these decay amplitudes,  we apply the method of  QCD  light-cone sum rules with dipion distribution amplitudes in the leading 
twist-two approximation, for both isovector ($P$-wave) and 
isoscalar ($S$-wave) $\pi^+\pi^-$  states. 
With this hadronic input, and with the effective couplings bounded by 
previous searches, we find that branching ratios of  the $D^0\to \pi^+\pi^- {\cal I}$ 
decays calculated for all adopted models of invisible particles can still reach the level of 
$10^{-6}-10^{-5}$.
Furthermore, with PYTHIA~8, we simulate a set of exclusive processes  $e^+e^-\to D^0\bar{D}^{(*)}X_{frag}$ at Belle II energy,  where both the $\bar{D}^{(*)}$-meson and the system of light hadrons $X_{frag}$ are tagged and the signal
$D^0 $-meson decays into a pion pair plus missing energy.
The  estimated number of such events is  $(3.56 \pm 0.23) \times 10^6$ 
per one inverse attobarn of integrated luminosity.
We find that minimal branching ratios of $D^0\to \pi^+\pi^- {\cal I}$ accessible 
at Belle II are still well below the theoretically estimated upper bounds
for most of the considered models of invisible particles. 
\end{abstract}

\end{center}

 \vfill
 \end{titlepage}

\section{ Introduction }

Recently, the Belle-II collaboration has observed  \cite{Belle-II:2023esi} the $B^+\to K^+ \nu\bar{\nu}$ decay, with a branching ratio that is 
$2.7\,\sigma$ larger than the Standard Model (SM) prediction
(see also \cite{Belle-II:2025lfq}). 
This measurement initiated  intensive discussions on  possible beyond-SM (BSM) particles that  are generated in the $b\to s$ transition and remain invisible for detection, manifesting themselves only as a missing energy. Also, the upper bounds for $B$-meson decays into 
a light hadron and invisibles have  been very recently improved
\cite{Belle:2026kum}, employing  Belle data.

All this development calls for intensifying the search  for  similar decays of charmed hadrons. In SM, the analogs of $B\to K\nu\bar{\nu}$  are the $D$-meson or $\Lambda_c$-baryon decay modes, generated by the $c \to u \nu\bar{\nu}$ transition, where the  final state is observed as light hadrons plus missing energy. In SM,  branching ratios of the 
charmed hadron decays containing neutrino-antineutrino  pairs in the final state are expected to be extremely small, well beyond the abilities of any experiment. Hence, searches for $c\to u $ transitions with missing energy  provide null tests \cite{Bause:2020xzj}, such that their observation would undoubtedly indicate their BSM origin. 

 A strong theoretical motivation for these searches is provided 
by several viable models, predicting new particles that are coupled (typically via a superheavy mediator) to the $c\!\to\!u$ flavour-changing neutral current (FCNC). Having a vanishingly small interaction with the ordinary matter, these
axion-like particles (ALPs), dark-matter bosons or fermion-antifermion pairs,
being invisible for a direct detection, contribute to a missing energy.
Recent studies of the invisibles coupled to the charm sector can be found in
\cite{MartinCamalich:2020dfe,
Bause:2020xzj,Fajfer:2021woc,
Bauer:2021mvw, Li:2023sjf,
Hiller:2025zgr,DiCanto:2025fpk}, see also the reviews \cite{MartinCamalich:2025srw}, \cite{Ziegler:2026kis}.

The searches for invisible particles in charmed hadron decays  can be performed at Belle II, employing the unique abilities of this  experiment to detect missing
 energy in the final state of a decay event, by efficiently tagging the rest of that event.
The integrated luminosity, already collected by the Belle and Belle~II experiments together, provides  up to $10^9$  $D$ and $D_s$-mesons (see e.g., \cite{Li:2024bmx}). About $60\%$ of them originate from the prompt  $e^+e^-\to \bar{c}c$ production
(see e.g., the estimates presented in the charm physics chapter
 in the review \cite{Belle-II:2018jsg}).
 From the average multiplicities in $e^+e^-$-collisions at
 the energy $\sqrt{s}\simeq 10.52$ GeV,
 presented in \cite{PDG}, one concludes that the largest fraction,
 about $63\%$ of charmed mesons
 produced at Belle or Belle II, are $D^0$-mesons.

It is therefore timely to select and investigate 
various channels  
of the $D^0$ exclusive decays into light hadrons and invisible particles. These decays should have predictable observables, determined, apart from a certain BSM effective interaction, by hadronic form factors computable with 
QCD-based methods. On the other hand, the selected 
$D^0$ decays should be accessible  in upcoming searches with Belle-II
detector. Hence, $D^0$ originating from the 
direct $c\bar{c}$ production,  should be a part of a final state
with feasible  tagging characteristics. 

In this paper, we concentrate on the $D^0$ decay modes of the type
\be
D^0\to\pi^+\pi^-{\cal I},
\label{eq:channel}
\ee
where, hereafter, ${\cal I}$ is a generic notation for any invisible particle, or a pair of such particles,  detectable  as a missing energy.
Previous searches 
of the $c\to u$ transitions with invisibles were concentrated on the decay modes without final-state hadrons, such as $D^0\to {\cal I}$
at Belle \cite{Belle:2016qek} or with  a single  hadron, such as 
$D^0\to \pi^0 +{\cal I}$ 
\cite{BESIII:2021slf}
and  $\Lambda_c\to p+{\cal I}$ \cite{BESIII:2022vrr} at BESIII. 

Here we investigate the ability
of Belle II to detect decay modes with two hadrons and missing energy in the final state,
taking (\ref{eq:channel}) as a study case. 
Having more than one hadron in the final state enlarges
the ability to probe various 
BSM interactions with ${\cal I}$-particles, e.g., their couplings to a pseudoscalar or axial $c\to u$ current,
not accessible in $D\to \pi {\cal I}$.
At the same time, the hadronic input that is needed to evaluate amplitudes of  the decays (\ref{eq:channel}) for various ${\cal I}$ particles  becomes  more complex. 

The $D^0\to \pi^+\pi^-{\cal I}$  decay amplitudes
-- similar to the amplitudes of semileptonic weak decays in SM --
are  reduced to a set of the $D^0\to \pi^+\pi^-$ form factors 
of a $c\to u$ effective local current. We also notice that, in the $U$-spin symmetry limit, the $D^0\to K^+K^-$ form factors, determining the amplitude of another potentially interesting decay mode $D^0\to K^+K^-{\cal I}$, 
are equal to  the $D^0\to \pi^+\pi^-$ form factors.

The evaluation of the $D^0\to \pi^+\pi^-$ form factors for the currents with different spin-parities  represents 
one of the main new results of this paper. To this end,
we apply the QCD-based method of  light-cone sum rules (LCSRs) 
with the ($\pi^+\pi^-$)-dipion
distribution amplitudes (DAs). 
The method was suggested and used in
semileptonic $B\to\pi\pi\ell\nu_{\ell}$ decays \cite{Hambrock:2015aor,Cheng:2017sfk},
see also \cite{Meissner:2013hya}. 

In SM, a $D^0$ decay  (\ref{eq:channel}) is realized 
with ${\cal I}$ being a neutrino-antineutrino pair.
In this paper, for completeness, we evaluate  the $ D^0\to \pi^+\pi^-\nu_\ell\bar{\nu}_\ell$  branching ratio, using our results for the form factors  and confirm the well known fact \cite{Burdman:2001tf} that this process is extremely rare and inaccessible for measurements. In addition, we notice
that the  same final state $\pi^+\pi^-\nu_\ell\bar{\nu}_\ell$
can occur as a result of two ordinary weak processes: the decay
$D^0\to \pi^- \tau^+ \nu_\tau$ followed
by $\tau^+\to \pi^+\bar{\nu}_\tau$. This effect can take place with a slightly off-shell intermediate $\tau$ lepton and we evaluate the
corresponding branching ratio.

The main goal of our study
are $D^0$ decays into two pions and a BSM invisible particle (or a pair of such particles). We consider several generic models of the effective 
pointlike  ${\cal I}\bar{u}c$ interaction.  
The $D^0$-decay amplitude depends on
the  effective coupling of this interaction, the spin-parity of the $c\to u$ transition current and the mass (or the invariant mass) of ${\cal I}$. Other details of the underlying new physics scenarios, e.g., the nature of heavy mediators, do not play a role in our study. Employing our predictions for the form factors, we evaluate  branching ratios of the
 $D^0\to\pi^+\pi^-{\cal I}$ decay for various types of invisible particles. As a benchmark for the effective couplings, we use 
the upper limit available from previous searches for $c\to u$ transitions.

Obtaining  the  branching ratios of 
$D^0\to \pi^+\pi^-{\cal I}$ for various models of invisibles, we turn to the second main goal of this paper - to assess the feasibility of the search for  these decays at Belle II.
The presence of  two charged pions in the final states 
provides a better detectability of the events. Moreover,  a variable invariant mass of the dipion system makes the search sensitive to a 
broader range of masses of ${\cal I}$,
as compared to the decays with a single hadron in the final state.

We choose a  definite set of hadronic states
produced in $e^+e^-\to c\bar{c}$, such that
the signal $D^0$-meson is 
 combined with a tagged anticharm $\bar{D}^{(*)}$ meson and a fragmentation state consisting of pions and kaons. Then, PYTHIA-8 is employed for a  Monte-Carlo
 simulation of the production probabilities of these states. 
  These results, combined with estimated detection efficiencies,  
are used to predict the number 
of detected events of $D^0\to \pi^+\pi^-{\cal I}$ at Belle II for each model of invisible particles.

\begin{figure}
\begin{center}
\includegraphics[scale=0.95]{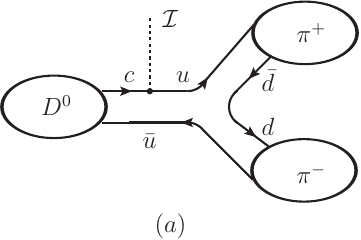}~~~~
\includegraphics[scale=0.95]{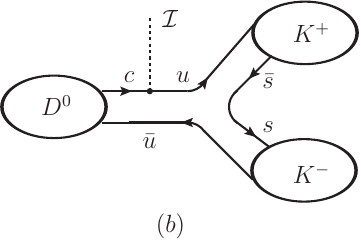}
\end{center}
\caption{Diagrammatic representation of the 
 (a) $D\to \pi^+\pi^-{\cal I} $ and 
  (b) $D\to K^+K^-{\cal I} $ decays. The
  dashed line represents
  invisible particle(s) emitted in $c\to u$ transition.}
\label{fig:SMdiag}
\end{figure}

The plan of this paper is as follows.
In Section \ref{sect:models} we discuss the 
interactions of the $c\to u$ current with invisible particles, 
starting from the neutrino-antineutrino mode in SM and followed by 
several BSM scenarios with various spin-parity structure of the
$ {\cal I}\,\bar{u}\,c$
interaction. In Section 
\ref{sect:width} we specify  the corresponding decay 
amplitudes in terms of hadronic form factors and present the expressions for differential branching ratios.
Section~\ref{sect:lcsr} is devoted to the calculation
of $D^0\to\pi^+\pi^-$ form factors from LCSRs with dipion DAs .
In Section~\ref{sect:num}
we describe the numerical analysis of LCSRs, present our
results for the form factors and 
calculate the resulting branching ratios.
In Section~\ref{sect:belleII} 
we analyze the ability of Belle-II  to detect 
the $D^0\to \pi^+\pi^-{\cal I}$ decays. The  concluding discussion is in Section \ref{sect:concl}.
The paper has four Appendices: in App.~\ref{app:PS}  kinematical formulas for  the four-particle phase-space are collected; App.~\ref{app:FFs} contains definitions 
of the $D^0\to \pi^+\pi^-$ form factors; in App.~\ref{app:DAs}  details on the dipion light-cone DAs are presented;  
and in App.~\ref{app:viatau} we describe our estimate
of the intermediate $\tau$-lepton effect in $D^0\to \pi^+\pi^-\nu\bar{\nu}$.

\section{ Invisibles  in the $c\to u$ transitions} 
\label{sect:models}

\subsection{$c\to u \,\nu\bar{\nu}$  in SM }
\label{ssect:SMint}
\begin{figure}[t]
\begin{center}
\includegraphics[scale=0.95]{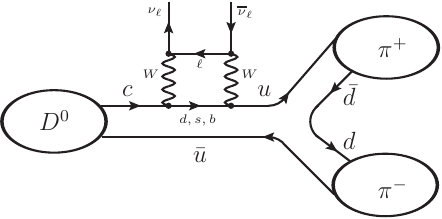}
\end{center}
\caption{One of the diagrams contributing  to 
$D^0\to \pi^+\pi^-\nu_\ell \bar{\nu}_\ell $ decay in SM.
The decay $D^0\to K^+K^-\nu\bar{\nu}$ corresponds to 
replacing the $d\bar{d}$ quark pair  in the final pion
by $\bar{s}s$.}
\label{fig:diag2nu}
\end{figure}

In SM, the  $c\to u \,\nu \bar{\nu}$ transition
is generated by the loops
of intermediate electroweak bosons, leptons and quarks. 
One of the possible loop diagrams  is shown in 
Fig.~\ref{fig:diag2nu}. This short-distance  interaction is expressed in a form of
the effective local Hamiltonian (see e.g.,~\cite{Burdman:2001tf})
\ba
{\cal H}^{(\nu\bar{\nu})}=\frac{4G_F}{\sqrt{2}}
{\cal C}_{eff}^{(SM)}
(\bar{u}_L\gamma_\mu c_L)
(\bar{\nu}_{\ell L}\gamma^\mu \nu _{\ell L})\,,
\label{eq:Heff}
\ea
where  left-handed fermion  fields   
are defined as $f_L=\frac{(1-\gamma_5)}{2} f$
and the dimensionless  coefficient has the following expression  (see e.g., \cite{Badin:2010uh}):
\begin{eqnarray}
{\cal C}_{eff}^{(SM)}=\frac{\alpha_{em}}{2\pi \sin^2 \theta_W}
\sum_{q=s,b}V_{cq}^*V_{uq}
{\cal X}\left(m_q^2/m_W^2,\,m_\tau^2/m_W^2\right)\,.
\label{eq:ceffSM}
\end{eqnarray}
Here we neglect the masses of electron, muon and 
$d$-quark, leaving only the $c\to u\,\nu_\tau \bar\nu_\tau$ transition,
with the loops containing $\tau$-lepton combined  with 
$s$ and $b$ quarks. 
The function ${\cal X}$ in (\ref{eq:ceffSM}) has the following expression:
\begin{eqnarray}
{\cal X}(a,b)&=&\frac{1}{16}\Bigg\{\frac{a\,b}{a-b}\left(\frac{b-4}{b-1}\right)^2
\log b
\nonumber\\
&+&\bigg[ 
\frac{a}{b-a}\left(\frac{a-4}{a-1}\right)^2+1+\frac{3}{(a-1)^2}\bigg]a\log a
\nonumber\\
&+&2a
-3\left(1+\frac{3}{b-1}\right)
\frac{a}{a-1}\Bigg\}\,,
\label{eq:XeffSM}
\end{eqnarray}
and is directly related to one of the 
Inami-Lim functions \cite{Inami:1980fz}.
Using  the 
values of input parameters listed in Table~\ref{tab:inputs1}, we evaluate 
the coefficient (\ref{eq:ceffSM}):
\begin{equation}
|{\cal C}_{eff}^{(SM)}|=(1.32\pm 0.04 )\times10^{-8}\,,
\label{eq:seffSMnum}
\end{equation}
where the dominant part of small uncertainty originates from the CKM matrix elements $V_{ub}$ and $V_{cb}$.

\begin{table}[h]
\begin{center}
\begin{tabular}{|l|l|c|}
\hline
 Parameter    & Value \\
 \hline
 \hline
 e.m. coupling  & $\alpha_{em}=0.00729735 $\\
 Weinberg angle & $\sin^2 \theta_W =0.23129 $   \\
 Fermi constant & 
 $G^2_F=1.36044 \times 10^{-10} \,\mbox{GeV}^{-2}$ \\
 \hline
CKM parameters & $V_{cs}= 0.969 \pm 0.005$\,, 
$V_{us}=
0.22431\pm 0.00085$ \\
  &$V_{cb}= 
  0.0407 \pm 0.0013$, ~~  $|V_{ub}|=0.00389\pm 0.00016$ \\ 
  & $\gamma=(66.4\pm 2.8)^\circ$ \\
  \hline 
  $c$-quark mass & $\bar{m}_c(\bar{m}_c)=1.2729\pm 0.0027$ GeV \\
 $s$-quark mass & $m_s(2~ \mbox{GeV})=92.9\pm 0.4
 $ MeV
 \\
 \hline
 $\tau$ lepton mass, lifetime &$ m_{\tau}=1776.93$ MeV\\
\hline
Hadron masses  & 
$ m_{D^0}=1864.5$ MeV, ~\\
& $ m_{\pi^+}=139.57$ MeV \\
\hline
 $D^0$-meson lifetime  & $\tau_{D^0}=0.29\pm 0.05$ ps\\

\hline
\end{tabular}
\end{center}
\caption{Input parameters 
used in the numerical analysis
and taken from
\cite{PDG}. Negligibly small uncertainties are not shown.
}
\label{tab:inputs1}
\end{table}

Note that, apart from the 
short-distance mechanism described by the loop diagrams like the one in Fig.~(\ref{fig:diag2nu}), there 
are also long-distance contributions to $D^0\to \pi^+\pi^-\nu_\ell\bar{\nu}_\ell$, 
generated by a combination of the weak 
$c\to u\, q \,\bar{q}$ transition $(q=d,s)$
with  the $\nu_\ell \bar{\nu}_\ell$ pair emission via virtual $Z$ boson coupled to the quarks
in this transition. This contribution was
estimated earlier \cite{Burdman:2001tf}
for a simpler decay $D\to P\nu_\ell\bar{\nu}_\ell$ ($P=\pi,K$)
,
but only for the emission topology of the 
weak transition. In reality, the
annihilation topology,
similar to
the one considered for $D\to P \ell^+\ell^-$ decays in 
\cite{Bansal:2025hcf}, can also be important. 
Long-distance contributions
in the case of  
$D^0\to \pi^+\pi^-\nu_\ell\bar{\nu}_\ell$
decay are far beyond our scope and 
demand a dedicated hadronic input
in a form of nonlocal form factors.
Below we will only estimate an unrelated but still 
important background 
for $D^0\to \pi^+\pi^-\nu_\ell\bar{\nu}_\ell$, a sequence  of two ordinary weak decays: $D^0\to \pi^-\tau^+\nu_\tau$ and 
$\tau^+\to \pi^-\bar{\nu}_\tau$ with an intermediate, slightly off-shell  $\tau$-lepton.

\subsection{ Models with light invisible bosons}
\label{ssect:lightI}
Bosons weakly coupled to the neutral $c\to u$ currents were introduced in various BSM scenarios of
flavour-changing interactions 
with axion-like particles (ALPs) or with the 
light dark sector
(see e.g., \cite{MartinCamalich:2020dfe,Fajfer:2021woc} and the recent reviews \cite{MartinCamalich:2025srw,Ziegler:2026kis}).
Our study case, the $D^0\to \pi^+\pi^- {\cal I}$ decay is sensitive to the following mass range of an invisible boson:
$$0\leq m_{\cal I}\leq m_D-2m_\pi.$$ 

Here we briefly introduce several generic models of charm-coupled invisible bosons. We constrain ourselves with the relevant effective interactions, without going into details of their BSM origin. 

We first consider a $c\to u$ transition into a
spin-zero invisible particle ${\cal I}\equiv{\cal S}$,
with the mass $m_{\cal I}=m_{\cal S}$. It could be an axion-like particle (ALP) or a 
light dark boson of another BSM origin.
The interaction of ${\cal S}$ with the scalar or pseudoscalar  $c\to u$ current has a form\cite{MartinCamalich:2020dfe,MartinCamalich:2025srw}:
\be
{\cal H}_{(scalar)}=\frac{i}{\Lambda}\,{\cal S}\,\bar{u}
\big(
m_c\,C^{(\s)}_{cu}- m_c\,C^{(\s5)}_{cu}\gamma_5 \big)c\,,
\label{eq:HS}
\ee
where we neglect the $u$-quark mass. Hereafter, 
the couplings of invisible particles  with $c$ and $u$ quarks are normalized to a universal large BSM scale $\Lambda$, 
and models of these couplings differ by  a dimensionless coefficient, such as 
$C^{(\s)}$ and $C^{(\s5)}$ in the above.

For  a spin-one invisible particle,
that is, a dark vector boson
${\cal I\equiv V}$, with a mass $m_{\cal I}=m_{\cal V}$, there are two possible forms of an 
effective interaction.
First,  a
direct coupling of a four-vector field ${\cal V}_\mu$
with the vector or axial  $c\to u$ current is possible: 
\be
{\cal H}_{(vector)}=\frac{m_{\cal V}}{\Lambda} {\cal V}_\mu\bar{u}\gamma^\mu
\big( C^{(\V)}_{cu}+  C^{(\V5)}_{cu}\gamma_5\big)c\,,
\label{eq:L1}
\ee
with  the mass factor explained e.g., in \cite{Eguren:2024oov,MartinCamalich:2025srw}.

The second possible form is a dipole  interaction 
with the field-strength tensor of the ${\cal V}$ field: 
\be
{\cal H}_{(dipole)}=\frac{1}{\Lambda}{\cal F}_{\mu\nu} 
\bar{u}\,\sigma^{\mu\nu}\big( C^{(\D)}_{cu}+ i C^{(\D 5)}_{cu}\gamma_5\big)c\,,
\label{eq:L1d}
\ee
where ${\cal F}_{\mu\nu}=\partial_{\mu}{\cal V}_\nu-\partial_{\nu}{\cal V}_\mu$ and   $\sigma^{\mu\nu}=\frac{i}{2}[\gamma^\mu,\gamma^\nu]$.

Current upper limits for some of the couplings entering the above
interactions are presented in 
\cite{MartinCamalich:2025srw}, (see also \cite{  Eguren:2024oov,Ziegler:2026kis}):
\ba
&&\frac{|C^{(S)}_{cu}|}{\Lambda} < 0.67 \times 10^{-7}~\mbox{GeV}^{-1}\,,~~
\frac{|C^{(S5)}|}{\Lambda} < 0.71 \times 10^{-7}~\mbox{GeV}^{-1}\,,
\nonumber\\
&&\frac{|C^{(\D,\D5)}_{cu}|}{\Lambda} < 0.30 \times 10^{-7}~\mbox{GeV}^{-1}\,.~~
\label{eq:Climits}
\ea
These limits  mostly 
originate from recasting the results of the
BESIII collaboration search \cite{BESIII:2022vrr}
for the $\Lambda_c$ decay into a proton and 
a  massless invisible boson $X$ ("dark photon" ), with
the result:
\be
BR(\Lambda_c\to X )<8.0\times 10^{-5}\,.
\label{eq:BESSlimit}
\ee
We note that the upper limits  (\ref{eq:Climits}) 
implicitly depend on the hadronic input, that is, on the $\Lambda_c\to p$ transition form factors and can vary, 
depending on the choice of those form factors. 
For definiteness, in our numerical analysis  we will adopt a 
universal value for 
all effective couplings,
\be
\frac{C^{(i)}_{cu}}{\Lambda}=0.3\times10^{-7}~\mbox{GeV}^{-1},~~~ (i=\s,\s5,\V,\V5,\D,\D5)
\label{eq:Ceff}
\ee
consistent with all upper limits (\ref{eq:Climits}).
Depending on the context, this value can  also be
treated as a currently achieved universal upper limit for 
all BSM models considered in this section.
The branching ratios of various $D^0\to \pi^+\pi^-{\cal I}$ decays obtained below will be numerically evaluated using the above chosen value. These branching ratios  can be easily rescaled to any other value of the effective coupling, being simply proportional to the square of 
this quantity.

\subsection{ Model with light dark fermions  }
\label{sect:chimod}
In this BSM scenario \cite{Fajfer:2021woc}, a heavy-particle  
(mediator) exchange between the up-type quarks
and dark fermions $\chi$ generates a
quark-level  $c\to u \chi\bar{\chi}$ transition with
the effective interaction
\begin{equation}
{\cal H}_{(\chi)}=\sqrt{2}G_F\,C^{(RR)}
\big(\bar{u}_R\gamma_\mu c_R\big)
\big(\bar{\chi}_R\gamma^\mu\chi_R\big)\,,
\label{eq:Hchi}
\end{equation} 
where the right-handed fermion fields are 
defined as, e.g. $c_R\equiv\frac{(1+\gamma_5)}{2} c$.
Here $C^{(RR)}$ is a dimensionless coefficient
absorbing the short-distance  BSM dynamics
determined by heavy mediators,
and $G_F$ is the Fermi constant chosen  for a convenient normalization.
According to \cite{Fajfer:2021woc}, the right-handed structure
of (\ref{eq:Hchi}) is the most realistic possibility among 
these types of BSM scenarios with heavy moderators. 

It is straightforward to 
calculate the branching ratio of the $D^0\to \chi \bar{\chi}$ decay
from (\ref{eq:Hchi}):
\be
BR(D^0\to \chi \bar{\chi})=
\frac{G_F^2f_D^2m_D}{16\pi}|C^{(RR)}|^2m_\chi^2
\sqrt{1-\frac{4m_\chi^2}{m_D^2}}\tau_{D^0}\,,
\label{eq:D2chi}
\ee
where $f_D$ is the decay constant of $D$-meson defined 
below in (\ref{eq:fD}). 
This decay can be  observed  as an
annihilation of $D^0$ into a totally invisible state.
For the latter process, the upper limit
\be
BR(D^0\to invisibles)< 9.4\times 10^{-5}\,,
\label{eq:D0inv}
\ee
has been measured  by Belle collaboration \cite{Belle:2016qek},
yielding an  upper bound  on the effective coupling $C^{(RR)}$ 
\footnote{For the sake of simplicity and generality,
we ignore  effective four-quark interactions 
emerging in the models of the same type \cite{Fajfer:2021woc} and 
yielding a stronger constraint on the same effective 
coupling from the $D^0-\bar{D^0}$ mixing.}. This bound  strongly depends 
on the mass of the dark fermion
due to the chiral suppression of the $D^0\to \chi\bar{\chi}$ decay 
amplitude. 

Note that, according to \cite{Fajfer:2021woc},
there is a lower limit: $$m_\chi>(m_K-m_\pi)/2\simeq 177~ \mbox{MeV}\,,$$ following from confronting  this BSM scenario with data on the $K\to \pi\nu\bar{\nu}$ decay. On the other hand, the kinematical upper limit for the $D^0\to\pi^+\pi^-\chi\bar{\chi}$ decay
is $m_\chi<(m_D-2m_\pi)/2\simeq$ 793 MeV. In what follows, we will
adopt three different values of $m_\chi$ within these limits.

Combining (\ref{eq:D0inv}) with (\ref{eq:D2chi}),  
using  all other  parameters 
from Table~\ref{tab:inputs1} and the $f_D$ value 
from Table~\ref{tab:inputs2}, we obtain the following upper bounds:
\begin{equation}
C^{(RR)}<\Bigg\{ \begin{array}{c c}
0.130, & m_\chi=200~ \mbox{MeV}\,,  \\
0.068,  & m_\chi=400~\mbox{MeV} \,, \\
0.049,  & m_\chi=600~\mbox{MeV}\,.  \\
\end{array}
\label{eq:CRR}
\end{equation}

\section{Decay amplitudes and  widths}
\label{sect:width}
\subsection{Hadronic matrix elements}
The interactions of invisible particles
considered in the previous section, can be 
described in a generic way by a local effective operator 
\be
 {\cal H}=\bar{u}\Gamma_a c\,{\cal I}^a \,,
 \label{eq:operH} 
 \ee
where $\Gamma_a$ is the relevant Dirac matrix,
and the index $a$ denotes corresponding Lorentz indices.
In SM, the effective interaction ${\cal H}^{(\nu\bar{\nu})}$ given in (\ref{eq:Heff}) contains a left-handed combination of  the vector and axial currents, so that $\Gamma_a \to \gamma_\mu(1-\gamma_5)$.
The variety of BSM interactions
(\ref{eq:HS}),(\ref{eq:L1}),(\ref{eq:L1d}) 
and (\ref{eq:Hchi})
includes the full set of 
independent  Dirac matrices:  $\Gamma_a \to \{1,\gamma_5,\gamma_\mu,
\gamma_\mu\gamma_5, \sigma_{\mu\nu}\}$, entering, respectively,
the scalar, pseudoscalar, vector, axial and tensor 
$c\to u$ currents. 

Given the operator (\ref{eq:operH}), the $D^0\to \pi^+\pi^-{\cal I}$ decay amplitude is written as:
\be
 {\cal A}(D^0\to \pi^+\pi^-{\cal I}) =
 \langle \pi^+(k_1)\pi^-(k_2){\cal I}(q)| 
 {\cal H}| D^0(p)\rangle\,, 
\label{eq:me}
 \ee
where the three independent momenta are chosen as 
$q,k_1,k_2$, such that the initial $D$ meson  momentum $p=q+k_1+k_2$. The on-shell conditions are $p^2=m_D^2$, $k_{1,2}^2=m_\pi^2$. Accordingly,  $q^2=m_{\cal I}^2$ is the mass squared of the ${\cal I}$ particle or the invariant mass squared of a pair of 
invisible particles. In the latter case (e.g. in SM, where 
${\cal I}=\nu\bar{\nu}$) there is  
a four-body final state, so that $q$ is a sum of two momenta, $q=q_1+q_2$.

\begin{figure}[htb!]
\begin{center}
\includegraphics[scale=0.85]{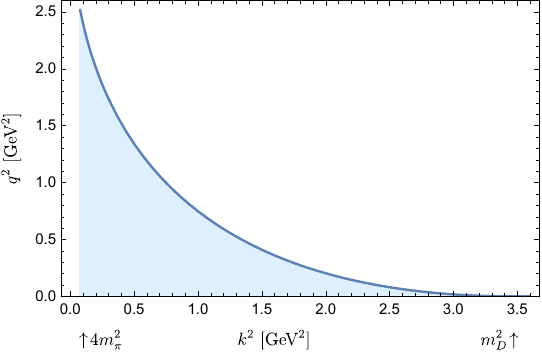},
\includegraphics[scale=0.95]{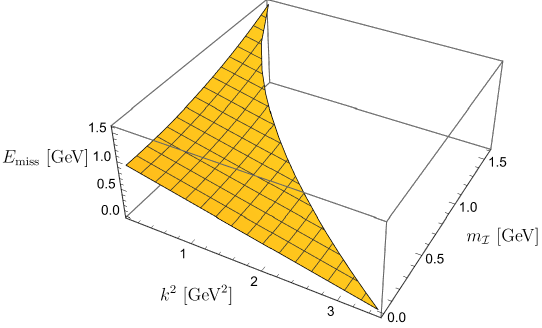},
\end{center}
\caption{ Physical  region of 
the variables $k^2$ and $q^2=m_{\cal I}^2$ (upper panel) and of the corresponding missing energy (lower panel) in the  $D^0\to \pi^+\pi^- {\cal I}$ decay. }
\label{fig:region}
\end{figure}

For illustration, we plot in Fig.~\ref{fig:region}
the allowed kinematical region of 
the variables $q^2$ and $k^2$.
The main experimental signature of the invisible particles in the decay processes $D^0\to \pi^+\pi^-{\cal I}$
is the missing energy $E_{miss}$, or the corresponding three-momentum $\vec{p}_{miss}$. 
In the rest frame of the decaying $D^0$-meson\,,
\ba
E_{miss}=\frac{m_{D}^2+m_{\cal I}^2-k^2}{2m_D}\,,~~~
|\vec{p}_{miss}|=\frac{\sqrt{\lambda(m_D^2,k^2,m_{\cal I}^2)}}{2m_D}\,.
\label{eq:Einv}
\ea
Measuring the missing energy together with the 
invariant mass squared $k^2$ of the pion pair, allows one to evaluate the (invariant) mass of invisible particle(s):
\be
m_{\cal I}=\sqrt{2m_D E_{miss}-m_D^2+k^2 }\,.
\label{eq:Invmass}
\ee

Since  invisible particles do not interact 
 strongly or electromagnetically, it is straightforward 
 to factorize their fields from the decay amplitude (\ref{eq:me}). The remaining part of the amplitude is the matrix element of the $c\to u$  transition current, sandwiched between the $D^0$ and $\pi^+\pi^-$ hadronic states:
 \be
 \langle \pi^+(k_1)\pi^-(k_2)| \bar{u} \Gamma_a c| D^0(p)\rangle 
= \sum_{{\cal F}} L^{({\cal F})}_a(q,k_1,k_2){\cal F}\,. 
 \label{eq:hme1}
 \ee
 This matrix element is decomposed  into a set of independent Lorentz structures $L_a^{({\cal F})}$, each of them  
 multiplied  by an invariant function ${\cal F}$, representing one of the $D^0\to\pi^+\pi^-$ form factors. 
 These decompositions for all relevant  
 Dirac-matrices $\Gamma_a$ are presented in 
 Appendix~\ref{app:FFs}, (see (\ref{eq:vectFF})$-$
 (\ref{eq:pstensFF})). 
 The form factors  depend on three invariant 
 variables,
  ${\cal F}\equiv {\cal F}( k^2,q^2, q\cdot \bar{k})$,
 where  $q\cdot \bar{k}$ is related to an angular variable 
 (see (\ref{eq:4-kinematics})). In what follows, 
 we suppress this  dependence for brevity.
 \begin{table}
 \begin{center}
 \begin{tabular}{|c||c|c|c|c|c|}
 \hline
  $\Gamma_a$& $im_c\gamma_5$ & $\gamma_\mu$ & $\gamma_\mu\gamma_5$ & $\sigma_{\mu\nu}q^\nu$& $\sigma_{\mu\nu}q^\nu\gamma_5$\\
  \hline
   &&&&&\\[-3mm]  
   ${\cal F}$ & $F_t$ & $F_\perp$ & $F_t,F_0,F_\parallel$& $F_\perp^T$ & $F^T_0,F_\parallel^T$\\[2mm]
   \hline
\end{tabular}
 \end{center}
 \caption{ $D\to \pi\pi$ form factors ${\cal F}
 \equiv {\cal F}(k^2,q^2,q \cdot \bar{k})$ for different 
Dirac structures $\Gamma^a$ in (\ref{eq:hme1}).}
\label{tab:fflist}
 \end{table}

 The correspondence between the Dirac structure in the $c\to u$ current 
 and the form factors entering the decomposition (\ref{eq:hme1})
 is shown in Table~\ref{tab:fflist}.
 Note that the scalar $c\to u$ current with the unit matrix $\Gamma=
\mathbbm{1}$ does not
contribute to the $D\to\pi\pi$ transition. Indeed, a transition of the pseudoscalar $D$-meson under the scalar current yields  a final hadronic state with a minimal spin-parity $J^P=1^+$, and that can only  be constructed from at least three pseudoscalar mesons.

Furthermore, the $D\to \pi\pi$ form factors are expanded in partial waves of the dipion state.
In Appendix~\ref{app:FFs} we present  these expansions in full. 
The angular dependence of the form factors ${\cal F}$ is factorized  
and one is  left with the  partial-wave
form factors denoted as ${\cal F}^{(\ell=L)}(k^2,q^2)$
for the dipion state with the angular momentum $L=0,1,\dots$ . In our analysis of 
decay widths we only include the lowest $S$- and $P$-waves in each form factor (see (\ref{eq:spwav}),(\ref{eq:spwavT})),  
assuming that the contributions of higher partial waves are suppressed. Note that for the $\bar{B}\to \pi^+\pi^0$ form factors
evaluated in \cite{Hambrock:2015aor} with the same 
method, the higher partial waves were indeed found suppressed with respect to the lowest $P$-wave.
The calculation of  the  $D^0\to\pi^+\pi^-$ form factors from LCSRs
presented below, in Section~\ref{sect:lcsr}, is one of the main new results of this paper.

\subsection{ Comment on $D^0\to K^+K^-{\cal I}$ decays} 
From the experimental perspective, the search for $D^0\to K^+K^-{\cal I}$ decays is also interesting and accessible via  missing energy measurements. 
Note that from the point of view of underlying 
BSM scenarios, these decays for various ${\cal I}$ are 
generated by the same $c\to u$ transitions.
Moreover, within a typical accuracy of the 
$SU(3)$-flavour symmetry,  
there is a  $U$-spin symmetry relation between 
hadronic matrix elements:
\be
\langle K^+(k_1)K^-(k_2)| \bar{u} \Gamma_a c| D^0(p+q)\rangle
\simeq \langle \pi^+(k_1)\pi^-(k_2)| \bar{u} \Gamma_a c| D^0(p+q)\rangle\,,
\label{eq:Uspin}
\ee
hence, between $D^0\to K^+K^-$ form factors and their $D^0\to \pi^+\pi^-$ counterparts. 
Here we take into account that 
both $D^0$-meson and the effective interactions of the type $\bar{u}\,c\,{\cal I}$ are $U$-singlets.

However, as will be shown below, the key hadronic 
objects of the method used in this paper to calculate 
the $D^0\to \pi^+\pi^-$ form factors are the dipion amplitudes which are basically related to the 
set of pion form factors of local operators
with different spin-parities. Therefore, for an
independent calculation of the $D^0\to K^+K^-$ form factors
we need, respectively, DAs of $K^+K^-$ (dikaon) states. These objects were so far
not worked out at the same level as the dipion DAs,
and  their detailed investigation is out of our scope here. In particular, the level of $SU(3)$-flavour 
symmetry violation in the kaon versus pion form factors 
deserves a separate study \footnote{ For the e.m. form factors of pion and kaon this difference was studied at a phenomenological model level, e.g. in 
\cite{Bruch:2004py }.}. Still, for an order of magnitude estimates of the $D^0\to K^+K^-{\cal I}$ widths, the relation (\ref{eq:Uspin}) can be used, approximating the 
$D\to K^+K^-$ form factors to the $D\to \pi^+\pi^-$
ones and  taking into account
only  kinematical corrections, that is, replacing $m_\pi\to m_K$ in the phase space expressions.

\subsection{ $D^0\to \pi^+\pi^-\nu\bar{\nu}$ decay in SM}

Before turning to the decays involving  BSM invisible
particles, it is instructive to obtain the branching ratio
of the $D^0\to \pi^+\pi^-\nu\bar{\nu}$ decay, which plays the role of  the invisible mode 
(\ref{eq:channel}) in SM,
and is determined by the same $D\to\pi\pi$ form factors.

Inserting  the effective Hamiltonian 
${\cal H}^{(\nu\bar{\nu})}$ given by 
(\ref{eq:Heff}) 
into the matrix element (\ref{eq:me})
and factorizing the neutrino pair, we
express the hadronic matrix element of the $V-A$ current of $c\to u$ transition via form factors, employing the definitions  
(\ref{eq:vectFF})
and (\ref{eq:axiFF}). The resulting decay amplitude reads:
\ba
&&{\cal A}\big(D^0(p)\to \pi^+(k_1)\pi^-(k_2)\nu(q_1)\bar{\nu}(q_2)\big)
=\frac{G_F}{\sqrt{2}}
C_{eff}^{(SM)}
\bar{u}_\nu (q_1)\gamma_\mu(1-\gamma_5)v_\nu(q_2)
\nonumber\\
&&\times \Big\{ 
- \frac{4}{\sqrt{k^2}\sqrt{\lambda_D}} 
\varepsilon^{\mu\alpha\beta\gamma} q_\alpha k_{1\beta} k_{2\gamma}F_\perp
-i \frac{2\sqrt{q^2}}{\sqrt{\lambda_D}}k^\mu F_0 
\nonumber\\
&&
-i\frac{1}{\sqrt{k^2}} 
 \Big( \bar{k}^\mu-
 \frac{4(q\cdot k)(q\cdot \bar{k})}{\lambda_D}k^\mu\Big)F_\parallel\Big\}\,,
\label{eq:amplnunubar} 
\ea
where    $u_\nu(v_\nu)$ is the neutrino (antineutrino) bispinor, and the first (second and third) term(s) 
in curly brackets represent the contribution of the vector (axial) current. Hereafter, we denote $\bar{k}=k_1-k_2$,
and
$\lambda_D\equiv \lambda(m_D^2,k^2,q^2)$ is the K\"allen function
defined as $\lambda(a,b,c)=a^2+b^2+c^2-2ab-2bc-2ac$.
We  also use the convention
$\varepsilon_{0123}=-\varepsilon^{0123}= 1$ for the Levi-Civita tensor.
Note that the form factor $F_t$ and all other terms in the hadronic matrix element 
proportional to $q_\mu$ are omitted in (\ref{eq:amplnunubar}), because their contribution is 
proportional to the negligible neutrino mass. 

According to the adopted approximation, 
we retain in the form factors only the $S$- and $P$-waves, using the expansion (\ref{eq:spwav}).
Integration over the four-particle phase-space (see details in Appendix~\ref{app:PS})
yields the branching ratio
of $D^0\to \pi^+\pi^-\nu\bar{\nu}$
in a form of an integral over 
the double differential distribution in the dineutrino and dipion squared invariant masses:
\begin{eqnarray}
BR(D^0\to\pi^+\pi^-\nu \bar{\nu})&=&
G_F^2
|C_{eff}^{(SM)}|^2
\!\!\!\!\!\!\!\int\limits_{0}^{(m_D-2m_\pi)^2}\!\!\!\! \!\!dq^2\
\!\!\!\int\limits_{4m_\pi^2}^{(m_D-\sqrt{q^2})^2}\!\!\!\!\!\! dk^2\,\frac{
\beta_\pi\sqrt{\lambda_D}}{3\cdot 2^{10}\,\pi^5 m_{D}^3}
\nonumber\\
&\times& \!\!\!\Bigg[|\sqrt{q^2}F^{(\ell=0)}_{0}(k^2,q^2)|^2
+|\sqrt{q^2}F^{(\ell=1)}_{0}(k^2,q^2)|^2
\nonumber\\
&+& \!\!\!2q^2\beta_\pi^2\bigg(|F^{(\ell=1)}_{\perp}(k^2,q^2)|^2
+|F^{(\ell=1)}_{\parallel}(k^2,q^2)|^2\bigg)
\Bigg]\tau_{D^0}\,,
\nonumber\\
\label{eq:dBRdkdq}
\end{eqnarray}
where $\tau_{D^0}$ is the 
lifetime of $D^0$-meson.


.

\subsection{ Amplitudes and widths of $D^0\to \pi^+\pi^-{\cal I}$  decays }
\label{sect:amplw}

We start from the model with an effective coupling (\ref{eq:HS}) of the $c$ and $u$ quarks with  a spin-zero ALP, so that the
invisible particle in this case is ${\cal I}={\cal S}$
with a mass $m_{\cal S}$. In the $D^0\to\pi^+\pi^-{\cal S}$ decay 
(\ref{eq:channel}) only the pseudoscalar $c\to u$ current  contributes, hence the amplitude is expressed via single $D^0\to \pi^+\pi^-$
form factor $F_t$, defined in (\ref{eq:g5FF}) and taken at $q^2=m_S^2$:
\ba
{\cal A}(D^0(p)\to \pi^+(k_1)\pi^-(k_2) \s(q))
&=&
-\frac{C^{(\s5)}_{cu}}{\Lambda}
\langle \pi^+(k_1)\pi^-(k_2)|m_c\bar{u}i\gamma_5c |D^0(p)\rangle
\nonumber\\
&=&-\frac{C^{(S5)}_{cu}}{\Lambda}\sqrt{q^2}F_t(k^2,q^2,q\cdot \bar{k})\Big|_{q^2=m_S^2}
\,.
\label{eq:amplS} 
\ea
 To proceed, we apply the partial wave expansion (\ref{eq:pwexpFt}), in which, in accordance with the adopted approximation,
only the $S$- and $P$-wave components of the form factor $F_t$ are retained, hence we use (\ref{eq:spwav})). Squaring the amplitude (\ref{eq:amplS}) and integrating 
over the three-particle phase space, we obtain the branching ratio as a function of the invisible mass $m_{\s}$:
\ba
BR(D^0\to \pi^+\pi^- {\cal S})&= &
\frac{|C^{(S5)}_{cu}|^2}{\Lambda^2}\
\!\!
\int\limits_{4m_\pi^2}^{(m_{D^0}-m_S)^2}
\!\! \! \!\!\!\!\!\!\! dk^2 \,
\frac{\sqrt{\lambda(m_D^2,k^2, m_{S}^2)}\beta_\pi}{2^8\pi^3m_D^3}
\nonumber\\
&\times&
\bigg[\Big|\widetilde{F}_t^{(\ell=0)}(k^2,m_{S}^2)\Big|^2 \!\!\! + 
\Big|\widetilde{F}_t^{(\ell=1)}(k^2,m_{S}^2)\Big|^2
\bigg] \tau_{D^0}\,,\nonumber\\
\label{eq:D2piIS5}
\ea
where we use a short-hand notation
 $$\widetilde{F}_t^{(\ell=0,1)}(k^2,m_{S}^2)\equiv 
 \sqrt{q^2}F_t^{(\ell=0,1)}(k^2,q^2)\Big|_{q^2=m_S^2}\,.$$\

 In  the next BSM model described by the interaction (\ref{eq:L1}), a spin-one  invisible particle ${\cal I}={\cal V}$, (dark vector boson or photon)
 has in general different 
 effective couplings $C^{(\V)}_{cu}$ and $C^{(\V5)}_{cu}$ with the vector and axial-vector $c\to u$ currents, respectively. Both interactions 
 contribute to the $D^0\to \pi^+\pi^-{\cal V} $ decay. For simplicity, we consider them as two separate models. 
Isolating the interaction with the vector current. we have 
the amplitude with a single form factor, defined 
according to (\ref{eq:vectFF}):
\ba
&&{\cal A}\big(D^0(p)\to \pi^+(k_1)\pi^-(k_2) \V(q)\big)
=
\frac{C^{(\V)}_{cu}}{\Lambda}
\frac{2m_{\V}}{\sqrt{k^2}\sqrt{\lambda(m_D^2,k^2, m_{\V}^2)}} 
\nonumber\\
 &&\times  \varepsilon^{\mu\alpha\beta\gamma} 
    \epsilon_{\mu}^*q_\alpha k_{\beta} \bar{k}_{\gamma}\,
    F_\perp(k^2,m_{\V}^2,q\cdot k)\,,
\label{eq:Vampl}
\ea
where $\epsilon_\mu$ is the polarisation vector 
of the particle $\V$ with momentum $q$, such that $\epsilon\cdot q=0$.
The resulting branching ratio is  
\ba
BR(D^0\to \pi^+\pi^- \V)&=&
\frac{|C^{(\V)}_{cu}|^2m_{\V}^2}{\Lambda^2} \!\!
\int\limits_{4m_\pi^2}^{(m_{D^0}-m_{\V})^2}
\!\! \! \!\!\!\!\!\!\! dk^2 \,\frac{ \sqrt{\lambda(m_D^2,k^2, m_{\V}^2)}\beta_\pi^3}{2^7\pi^3 m_D^3}
\nonumber\\
&\times&\big|F_\perp^{(\ell=1)}(k^2,m_{\V}^2)|^2
\tau_{D^0}\,.
\label{eq:D2piIV}
\ea

In the model where a spin-one invisible partice $\V$ is 
emitted by the axial current, 
the amplitude of $D\to\pi^+\pi^-\V$ is obtained,
using the decomposition into form factors shown in  (\ref{eq:axiFF}).
We obtain:
\ba
&&{\cal A}\big(D^0(p)\to \pi^+(k_1)\pi^-(k_2) \V(q)\big)
=i\frac{C^{(\V5)}m_{\V}}{\Lambda}\Bigg( 
   \frac{2\sqrt{q^2}}{\sqrt{\lambda_D}}(k\cdot\epsilon^*)F_0 
\nonumber\\
&&+\, \frac{1}{\sqrt{k^2}} 
    \Big[ (\bar{k}\cdot\epsilon^*) -\frac{4(q\cdot k)(q\cdot \bar{k})}{\lambda_D}
    (k\cdot \epsilon^*) \Big]F_\parallel \Bigg)\,.
\label{eq:Aampl}    
\ea
Due to the condition $\epsilon\cdot q=0$,  the terms
in  (\ref{eq:axiFF}) proportional to $q_\mu$ do not contribute to this amplitude, leaving only two form factors: $F_0$ and $F_\parallel$. 
For the branching ratio we obtain:
\ba
&&\!\!BR(D^0\to \pi^+\pi^- \V)=
\frac{|C^{(\V5)}_{cu}|^2}{\Lambda^2}
\!\!
\int\limits_{4m_\pi^2}^{(m_{D^0}-m_{\V})^2}
\!\! \! \!\!\!\!dk^2\,
\frac{\sqrt{\lambda(m_D^2,k^2, m_{\V}^2)}\,\beta_\pi}{2^8\pi^3m_D^3}
\nonumber\\
&&\!\!\times\!\bigg[\left|\widetilde{F}_0^{(\ell=0)}(k^2,m_{\V}^2)\right|^2 \!\! \!+ \!
\left|\widetilde{F}_0^{(\ell=1)}(k^2\!\!,m_{\V}^2)\right|^2
\!\!\!+\!
2m_{\V}^2\beta_\pi^2\left|F_\parallel^{(\ell=1)}(k^2\!,m_{\V}^2)\right|^2
\bigg] \tau_{D^0},
\nonumber
\\
\label{eq:D2piA}
\ea
where
$$\widetilde{F}_0^{(\ell=0,1)}(k^2,m_{\V_5}^2)\equiv 
 \sqrt{q^2}F_0^{(\ell=0,1)}(k^2,q^2)\Big|_{q^2=m_{\V}^2}\,.$$\

Turning to the model  with 
the effective dipole interaction (\ref{eq:L1d}), 
we first consider the version
where only the  tensor $c\to u$ current  
interacts with the spin-one particle $\V$. 
The decay amplitude contains a single form factor
defined according to (\ref{eq:tensFF}):
\ba
{\cal A}\big(D^0(p)\to \pi^+(k_1)\pi^-(k_2) \V(q)\big)
&=& \!\!\frac{4C^{(\D)}_{cu}}{\Lambda\sqrt{k^2} \sqrt{\lambda(m_D^2,k^2, m_{\V}^2)}} 
\nonumber\\
&\times&\!\! i\varepsilon^{\mu\alpha\beta\gamma} \epsilon^*_\mu q_\alpha \, k_{\beta} \, \bar{k}_{\gamma}\,F_\perp^T \,,
\label{eq:D2piT}
\ea
and the resulting formula for the branching ratio is:
\ba
&&BR(D^0\to \pi^+\pi^- \V)=
\frac{|C^{(\D)}_{cu}|^2}{\Lambda^2}
\!\!
\int\limits_{4m_\pi^2}^{(m_{D^0}-m_{\V})^2}
\!\! \! \!\!\!\!\!\!\! dk^2
\frac{\sqrt{\lambda(m_D^2,k^2, m_{\V}^2)}\beta_\pi^3}{2^5\pi^3m_D^3}
\nonumber\\
&&\times \big|F_\perp^{T(\ell=1)}(k^2,m_{\V}^2)|^2
\tau_{D^0}\,.
\label{eq:D2piIT}
\ea

Finally, retaining only the  pseudotensor
$c\to u$ current in the effective interaction (\ref{eq:L1d})
leads to an amplitude containing the two form factors defined 
in (\ref{eq:pstensFF}):
\ba
&&
{\cal A}\big(D^0(p)\to \pi^+(k_1)\pi^-(k_2) \V(q)\big)
=\frac{2C^{(\D5)}_{cu}}{\Lambda}
\Bigg(
\frac{2\sqrt{q^2}}{\sqrt{\lambda(m_D^2,k^2,m_{\V}^2})} \, 
(k\cdot \epsilon^*) \ F_0^T 
\nonumber\\
&&+ \, 
\frac{1}{\sqrt{k^2}} \,
\Big((\overline{k}\cdot \epsilon^*) 
- \frac{4 (q\cdot k) (q \cdot \overline{k})}{\lambda(m_D^2,k^2, m_{\V^2})} \, 
(k\cdot \epsilon^*)  \Big)\,
F^T_\parallel \Bigg)\,.
\label{eq:amplpstens}
\ea

The resulting total branching ratio in this model is
\ba
&&BR(D^0\to \pi^+\pi^-\V)=
\frac{|C^{(\D5)}_{cu}|^2}{\Lambda^2}
\!\!
\int\limits_{4m_\pi^2}^{(m_{D^0}-m_{\V})^2}
\!\! \! \!\!\!\!\!\!\! dk^2\,
\frac{\sqrt{\lambda(m_D^2,k^2, m_{\V}^2)}\beta_\pi}{2^6\pi^3m_D^3}
\nonumber\\
&&\times \bigg[\left|F_0^{T(\ell=0)}(k^2,m_{\V}^2)\right|^2  
+ 
\left|F_0^{T(\ell=1)}(k^2,m_{\V} ^2)\right|^2
+2\beta_\pi^2\left|F_\parallel^{T(\ell=1)}(k^2,m_{\V}^2)\right|^2
\bigg]\tau_{D^0} \,.
\nonumber\\
\label{eq:D2piAdk2}
\ea

\subsection{Decay into a dark fermion pair}
Here we derive the expression for the $D^0\to\pi^+\pi^-\chi\bar{\chi} $ decay width
in the model of dark fermions described by the effective interaction
(\ref{eq:Hchi}). Assuming that the mass $m_\chi$ of invisible $\chi$-particles is nonvanishing,
we encounter a richer kinematics than in SM decay into neutrino pair.
As we already discussed in Section~\ref{sect:chimod}, the mass of the dark fermion accessible in $D^0\to \pi^+\pi^-\chi\bar{\chi}$
decay lies within the interval
\be
\frac{m_K-m_\pi}{2}<m_\chi<\frac{m_D-2m_\pi}{2}\,,
\label{eq:chimass}
\ee
where the lower (upper) limit is determined by the specific constraint of this BSM model (by kinematics).
The decay amplitude has a similar structure as the one of the dineutrino decay,
but contains more form factors, due the fact that the terms proportional to $q_\mu$ 
are nonvanishing: 
\ba
&&{\cal A}\big(D^0(p)\to \pi^+(k_1)\pi^-(k_2)\chi(q_1)\bar{\chi}(q_2)\big)
=\frac{G_FC^{(RR)}}{2\sqrt{2}}
\bar{u}_\chi(q_1)\gamma_\mu(1+\gamma_5)v_\chi(q_2)
\nonumber\\
&&\times \Big\{ 
\frac{2}{\sqrt{k^2}\sqrt{\lambda_D}} 
\varepsilon^{\mu\alpha\beta\gamma} q_\alpha k_{\beta} \bar{k}_{\gamma}F_\perp
+i\frac{q_\mu}{q^2}\widetilde{F}_t
+i \frac{2\sqrt{q^2}}{\sqrt{\lambda_D}}\bigg(k^\mu-\frac{(q\cdot k)}{q^2}q_\mu\bigg) F_0 
\nonumber\\
&&
+i\frac{1}{\sqrt{k^2}} 
 \bigg( \bar{k}^\mu-
 \frac{4(q\cdot k)(q\cdot \bar{k})}{\lambda_D}k^\mu
 +\frac{4k^2(q\cdot\bar{k})}{\lambda_D}q^\mu
 \bigg)F_\parallel\Big\}\,.
\label{eq:amplchichibar} 
\ea
From this amplitude we obtain the formula for the  branching ratio
\begin{eqnarray}
&&BR(D^0\to\pi^+\pi^-\chi \bar{\chi})=
\!\!\!\!\!\!\!\int\limits_{4m_\chi^2}^{(m_D-2m_\pi)^2}\!\!\!\! \!\!dq^2\
\!\!\!\int\limits_{4m_\pi^2}^{(m_D-\sqrt{q^2})^2}\!\!\!\!\!\! dk^2\,\frac{G_F^2
|C_{eff}^{(RR)}|^2
\beta_\pi\beta_\chi\sqrt{\lambda_D}}{3\cdot 2^{12}\,\pi^5 m_{D}^3}
\nonumber\\
&&\times\Bigg\{\!\!\!\left(1-\frac{m_\chi^2}{q^2}
\right)\Bigg[|\sqrt{q^2}F^{(\ell=0)}_{0}(k^2,q^2)|^2
+|\sqrt{q^2}F^{(\ell=1)}_{0}(k^2,q^2)|^2
\nonumber\\
&&+2q^2\beta_\pi^2\bigg(|F^{(\ell=1)}_{\perp}(k^2,q^2)|^2
+|F^{(\ell=1)}_{\parallel}(k^2,q^2)|^2\bigg)
\Bigg]
\nonumber\\
&&+3\frac{m_\chi^2}{q^2}
\Big(|\sqrt{q^2}F^{(\ell=0)}_{t}(k^2,q^2)|^2
+|\sqrt{q^2}F^{(\ell=1)}_{t}(k^2,q^2)|^2\Big)
\Bigg\}\tau_{D^0}\,,
\nonumber\\
\label{eq:Brchichibar}
\end{eqnarray}

\section{ $D\to \pi^+\pi^-$ form factors from LCSRs}
  \label{sect:lcsr}
\subsection{Derivation of the sum rules}
We will use the LCSRs  with dipion distribution amplitudes (DAs) following  \cite{Hambrock:2015aor,Cheng:2017sfk}\,, where  these sum rules were applied to the semileptonic 
$\bar{B}^0\to \pi^+\pi^0\ell\bar{\nu}_\ell$ decay 
\footnote{ An earlier application to the $B\to K\pi,\pi\pi$ form factors with scalar  dimeson states can be found in \cite{Meissner:2013hya}.}\,, with the isospin $I=1$  dipion final state in the $P$-wave.
Replacing $b$-quark by $c$-quark and $B$-meson by $D$-meson in the LCSRs obtained
in \cite{Hambrock:2015aor,Cheng:2017sfk} it is straightforward to obtain sum rules for 
$D^0\to\pi^-\pi^0\ell\nu_\ell$ semileptonic decays
\cite{ RKThesis}.
In this paper we use LCSRs to obtain the  $D^0\to \pi^+\pi^- $  form factors, 
in which case the $\pi^+\pi^-$ dipion state  emerges both in the $S$- and $P$-waves, and, respectively, with the isospins $I=0$ and $I=1$. 
Hence, in addition to the $P$-wave DAs, that were used before, we have to apply the $S$-wave dipion DAs.

The underlying object of the method
is the correlation function: 
\begin{equation}
  {\cal P}_a(q,k_1,k_2) =i \int d^4x \, e^{iqx} \langle  \pi^+(k_1)\pi^-(k_2)|T\{\bar{u}(x)\Gamma_a c(x),m_c\bar{c}(0)i\gamma_5 u(0)\}|0\rangle \,,
  \label{eq:corr}
\end{equation}
in which the time-ordered product of two quark currents is sandwiched between the vacuum 
and dipion state. The $c\to u$ transition current
with four-momentum $q$ 
has a generic Dirac structure $\Gamma_a$.
To generate LCSRs for certain $D^0\to \pi^+\pi^-$ form factors,
we should choose a definite structure,
according to Table~\ref{tab:fflist}.
 The  pseudoscalar  current 
$m_c\bar{c}i\gamma_5u$ with the four-momentum $p=q+k$, with $k=k_1+k_2$,
interpolates the $D^0$ meson.

The correlation function (\ref{eq:corr}) is related to the $D^0\to\pi^+\pi^-$ form factors via hadronic dispersion relation in the variable $p^2$  of the interpolating current:
\be
{\cal P}_a(q,k_1,k_2) = \frac{\langle \pi^+(k_1)\pi^-(k_2)|
    \bar{u}\Gamma_a c|D^0(p)\rangle f_D m_D^2}{m_D^2 - p^2} + 
    \int\limits_{s_h}^\infty ds \,\frac{\rho^h_a(q,k_1,k_2)}{s-p^2}\,.
\label{eq:hadrdisp}
\ee
The ground-state $D^0$ term in this relation has a residue containing the hadronic matrix element (\ref{eq:hme1}) of the $D^0\to \pi^+\pi^-$ transition, multiplied by
the $D^0$-meson  decay constant, defined as  
\be
\langle D^0(p)|m_c\bar{c} i\gamma_5 u|0\rangle =m_D^2f_D\,.
\label{eq:fD}
\ee
Decompositions of the  $D^0\to \pi^+\pi^-$ hadronic matrix elements in terms of form factors for each choice of $\Gamma_a$ are given in 
Appendix~\ref{app:FFs}.  The hadronic spectral density
$\rho_a^h$  in (\ref{eq:hadrdisp})  receives contributions of all  continuum states and resonances  with the same quantum numbers as $D^0$.  The lightest state of this kind is $D^{*0}\pi^0$, with the threshold $s_h=(m_{D^{*0}}+m_{\pi^0})^2$.
Note that in (\ref{eq:hadrdisp})  possible subtraction terms  are ignored since they will be removed by Borel transform.

Furthermore, it is convenient to decompose the correlation function (\ref{eq:corr}) in the same Lorentz structures 
as in the form factor expansion (\ref{eq:hme1}):  
\be
{\cal P}_a(q,k_1,k_2)=
\sum_{{\cal F}} L^{({\cal F})}_a(q,k_1,k_2)
{\cal P}_{({\cal F})}(p^2,k^2,q^2,q\cdot \overline{k})\,,
\label{eq:LP}
\ee
where ${\cal P}_{({\cal F})}$ are the invariant amplitudes  depending on four independent invariant variables.
Using the same  decomposition  for the spectral density
of heavier than $D^0$ hadronic states:
\be
\rho_a^h(q,k_1,k_2)= \sum_{{\cal F}}L_a^{({\cal F})}(q,k_1,k_2)
\rho^{h}_{({\cal F})}(s, k^2,q^2,q\cdot \overline{k}) \,,
\label{eq:Lrhoh}
\ee
we substitute (\ref{eq:LP}) and (\ref{eq:Lrhoh})  in
the dispersion relation (\ref{eq:hadrdisp}) 
together with the decomposition  (\ref{eq:hme1}) of the $D\to\pi\pi$ matrix element.
Matching then the  terms multiplying the same structure $L_a^{({\cal F})}$, we 
obtain a dispersion relation  for 
the invariant amplitude ${\cal P}_{({\cal F})}$, where the form factor ${\cal F}$
enters the $D$-meson pole term:
\be
{\cal P}_{({\cal F})}(p^2,k^2,q^2,q\cdot \overline{k}) = \frac{
 m_D^2f_D{\cal F}(k^2,q^2,q\cdot \overline{k})
}{m_D^2 - p^2} + 
    \int\limits_{s_h}^\infty ds \,\frac{\rho^{h}_{({\cal F})}(s, k^2,q^2,q\cdot \overline{k})}{s-p^2}\,.
\label{eq:hadrdispinv}
\ee

The correlation function (\ref{eq:corr}) is calculated, as described in detail 
below, applying  light-cone OPE in terms of dipion DAs.  The OPE result for 
the invariant amplitude ${\cal P}_{({\cal F})}$, valid in the region
of spacelike $q^2$ and $p^2$,  is conveniently represented in 
the form of 
a dispersion integral : 
\be
{\cal P}^{(OPE)}_{({\cal F})}(p^2,k^2,q^2,q\cdot \overline{k}) = 
\frac{1}{\pi} 
\int\limits_{m_c^2}^\infty ds \,
\frac{\mbox{Im} {\cal P}^{(OPE)}_{({\cal F})}
(s,k^2,q^2,q\cdot \overline{k})}{s-p^2}\,.
\label{eq:OPEdisp}
\ee
Replacing the amplitude on l.h.s. of (\ref{eq:hadrdispinv}) by the above equation, we then apply the quark-hadron duality approximation:
\be
\int\limits_{s_h}^\infty ds \,\frac{\rho^{h}_{({\cal F})}
(s, k^2, q^2,q\cdot \overline{k})}{s-p^2} =\frac{1}{\pi}\int\limits_{s_0}^\infty ds \,
\frac{\mbox{Im} {\cal P}^{(OPE)}_{({\cal F})}
(s,k^2,q^2,q\cdot \overline{k})
}{s-p^2}\,,
\label{eq:dual}
\ee
introducing the effective threshold $s_0$.
Subtracting equal integrals
from both sides of (\ref{eq:hadrdispinv}) and applying  Borel transform, we 
obtain the final form of LCSR for 
a selected form factor:
\be
{\cal F} (k^2,q^2,q\cdot \overline{k})=
\frac{1}{m_D^2f_D}
\int\limits_{m_c^2}^{s_0} ds \,e^{(m_D^2-s)/M^2}
\mbox{Im} {\cal P}^{(OPE)}_{({\cal F})}
(s,k^2,q^2,q\cdot \overline{k})\,.
\label{eq:lcsrFi}
\ee

To  exemplify this sum rule, we consider the 
case of the vector $c\to u$ transition current, where $\Gamma_a$ is replaced by $\gamma_\mu $, so that in 
(\ref{eq:hadrdisp})
we have the hadronic matrix element 
$\langle \pi^+\pi^-| \bar{u}\gamma_\mu c|D^0\rangle$, 
defined in (\ref{eq:vectFF})) via a single form factor $F_\perp$. 
Matching the  decomposition  (\ref{eq:LP}) to that definition, we 
represent the 
correlation function in this case as:
\be
{\cal P}_\mu(q,k_1,k_2)=
 L^{(F_\perp)}_\mu(q,k_1,k_2)
{\cal P}_{({F_\perp})}(p^2,k^2,q^2,q\cdot \overline{k})\,,
\label{eq:LPperp}
\ee
with the Lorentz-structure  $$L^{(F_\perp)}_\mu(q,k_1,k_2)=\varepsilon_{\mu\nu\alpha\beta}
q^\nu k^\alpha \bar{k}^\beta\,. $$

Following further the procedure described above, 
we obtain the LCSR (\ref{eq:lcsrFi}) where  
$${\cal F}
(k^2,q^2,q\cdot \overline{k})
= \frac{2}{\sqrt{k^2}\sqrt{\lambda_D}}F_\perp
(k^2,q^2,q\cdot \overline{k})
\,.$$
The calculation of $\mbox{Im} {\cal P}^{(OPE)}_{(F_\perp)
}$
using OPE is presented in the next subsection.
\begin{figure}
\begin{center}
\includegraphics[scale=0.95]{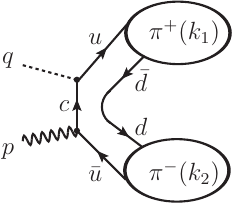}
\end{center}
\caption{Diagram representing the leading-order contribution to 
OPE for the correlation function (\ref{eq:corr}).
The wavy (dashed) line corresponds to the $D$-meson intepolating 
($c\to u {\cal I}$ ) current; the double blob represents
the dipion DAs.}
\label{fig:diag}
\end{figure}

\subsection{Light-cone OPE of the correlation function}
Here we will obtain the right-hand side of the sum rule (\ref{eq:lcsrFi}) for various $c\to u$ transition currents,
applying light-cone OPE to the correlation function
(\ref{eq:corr}). 
To this end, we contract the virtual $c$-quark fields into a free propagator, yielding  expression for the leading-order
diagram in Fig.~\ref{fig:diag}: 
\ba
{\cal P}_a^{(OPE)}(q,k_1,k_2) =i^3m_c \int d^4x \, e^{iq\cdot x} 
\int \frac{d^4f}{(2\pi)^4}e^{-if\cdot x}\Big[ \Gamma_a\frac{\slashed f+m_c}{f^2-m_c^2} \gamma_5  \Big]_{\alpha\beta}
\nonumber\\
\times \langle  \pi^+(k_1)\pi^-(k_2)|T\{\bar{u}_\alpha(x) u_\beta(0)\}|0\rangle \, ,
\label{eq:diag1}
\ea
where Dirac indices are shown explicitly,
and the index $a$ indicates possible Lorentz indices. In this expression, the short-distance perturbative kernel
represented by the $c$-quark propagator, is convoluted with the long-distance, nonperturbative part 
encoded by the vacuum-dipion matrix element. The latter in its turn
is represented by  decomposition  in the dipion 
light-cone distribution amplitudes (DAs) given in (\ref{eq:decompPhi}). Other details described in Appendix~\ref{app:DAs}). 

To proceed, we
integrate out in (\ref{eq:diag1})  the coordinate $x$ and, subsequently,  the  four-momentum $f$,  obtaining 
a general expression
for arbitrary $\Gamma_a$ in the $c\to u $ transition current:
\ba
&&{\cal P}_a^{(OPE)}(q,k_1,k_2) =  -\frac{im_c}4  \int\limits_0^1 \!\!du \,\frac{1}{(q + uk)^2 - m_c^2} 
\nonumber\\
&&\times\Big\{-\mbox{Tr}
\big[\Gamma_a(\slashed{q}+u\slashed{k}+m_c)\gamma_5 \slashed k\big]
\Big[ 
\Phi_{(I=0)}^{\parallel}(k^2\!,u, \zeta)-
\Phi_{(I=1)}^{\parallel}(k^2\!,u,\zeta)\Big]
\nonumber\\
&&+\mbox{Tr}
\big[\Gamma_a(\slashed{q}+u\slashed{k}+m_c)\gamma_5\big(\slashed k_{1} \slashed k_{2} - 
\slashed k_{2} \slashed k_{1}\big)\big]
\frac{\Phi_{(I=1)}^{\perp}(k^2\!, u, \zeta)}{2\zeta - 1} \Big\}
\,,
\label{eq:OPEtot}
\ea
where the definitions of  DAs $\widehat{\Phi}_{\parallel,\perp}$ and of their variables $u$ and $\zeta$    are given  in 
Appendix~\ref{app:DAs}.

To exemplify further steps  in the calculation of
(\ref{eq:OPEtot}), we 
consider in detail the case of the 
vector $c\to u$ current, taking $\Gamma_a=\gamma_\mu$.
In this case, the first term 
in (\ref{eq:OPEtot}) vanishes and the second term  yields:
\ba
{\cal P}_\mu^{(OPE)}(q,k_1,k_2) &=&  
\varepsilon_{\mu\nu\alpha\beta}\,q^\nu k^\alpha \bar{k}^\beta
\nonumber\\
&\times&\left[
-m_c \int\limits_0^1 \!\!\,\frac{du}{(q + uk)^2 - m_c^2}
\frac{\Phi_{(I=1)}^{\perp}(k^2\!, u, \zeta)}{2\zeta - 1} 
\right]\!,
\label{eq:OPEgammu}
\ea
where, according to (\ref{eq:LPperp}),
the expression in square brackets is the  invariant amplitude 
${\cal P}^{(OPE)}_{(F_\perp)}(p^2,k^2,q^2,q\cdot \overline k)$. 
Instead of calculating directly the imaginary part of this amplitude which is needed in LCSR (\ref{eq:lcsrFi}), we follow \cite{Hambrock:2015aor} and 
transform the integral in (\ref{eq:OPEgammu}) to a dispersion form.
To this end, the variable $u$ is replaced by
$$s(u)=\frac{m_c^2 +u\bar{u}k^2 -\bar{u}q^2 }{u}, ~~~\bar{u}\equiv 1-u\,.$$ 
This transformation brings the amplitude 
${\cal P}^{(OPE)}_{(F_\perp)}$
to the form 
(\ref{eq:OPEdisp}) that allows us to apply quark-hadron duality approximation (\ref{eq:dual}), introducing the effective threshold $s_0$.  After  Borel transform, it is convenient to return to the initial integration variable 
\be
u(s)= \frac{k^2+q^2-s+\sqrt{4k^2(m_c^2-q^2)+(s-k^2-q^2)^2}}{2k^2}.
\label{eq:uvss}
\ee
After this transformation we arrive at the final form   
(\ref{eq:lcsrFi}) of the LCSR for the vector-current form factor:
\begin{equation}
 F_\perp(k^2,q^2,\zeta)=
 \frac{\sqrt{k^2}\sqrt{\lambda_D}\, m_c }{2m_D^2f_D}
\int\limits_{u_0}^1\frac{du}{u}
\, 
e^{\big(\frac{m_D^2}{M^2}-\frac{m_c^2 + u\bar{u}k^2-\bar{u}q^2 }{uM^2}\big)}\frac{\Phi_{(I=1)}^{\perp}(k^2\!, u, \zeta)}{2\zeta - 1} 
\,,
\label{eq:FperpSR}
\end{equation}
where $u_0=u(s_0)$, and we replaced the variable $(q\cdot \bar{k})$  in the form factor 
 by the  variable $\zeta$ using the relation  (\ref{eq:zetarel}).

LCSRs for all other $c\to u$ currents and form factors
listed in Table~\ref{tab:fflist}  
are derived, applying a similar
procedure, and below we only 
present the resulting expressions.
For the pseudoscalar current, with $\Gamma_a=im_c\gamma_5$\,,
the sum rule for the single invariant amplitude reads:
\ba
&&\sqrt{q^2}F_t(k^2,q^2,\zeta) = -\frac{m_c^2}{2 m_D^2f_D} \int\limits_{u_0}^{1} \!\frac{du}{u^2} \Big(m_c^2  + u^2k^2- q^2\Big) 
\nonumber\\
&&\times e ^{\left(\frac{m_D^2}{M^2}-\frac{m_c^2 + u\bar{u}k^2-\bar{u}q^2}{uM ^2}\right)} 
\Big[ 
\Phi_{(I=0)}^{\parallel}(k^2\!,u, \zeta)-
\Phi_{(I=1)}^{\parallel}(k^2\!,u,\zeta)\Big]\,.     
\label{eq:FtSR}
\ea

In the case of  the axial-vector current, with $\Gamma_a=\gamma_\mu \gamma_5$\,, 
there are three form factors. For one of them, $F_t$, we will use 
the above sum rule. For the form factor
$F_\parallel$, we derive a separate LCSR, employing the invariant amplutude
multiplying $\bar{k}_\mu$ :
\begin{eqnarray}
F_{\parallel}(k^2,q^2,\zeta)\!\!&=&\!\! 
\frac{\sqrt{k^2}\, m_c }{2m_D^2f_D}\int\limits_{u_0}^1\frac{du}{u^2}
\Big(m_c^2+u^2k^2-q^2\Big)
\nonumber \\
&\times&\!\! e^{\big(\frac{m_D^2}{M^2}
-\frac{m_c^2 +u\bar{u}k^2 -\bar{u}q^2 }{uM^2}\big)}
\frac{\Phi_{(I=1)}^{\perp}(k^2\!, u, \zeta)}{2\zeta - 1} 
\,.
\label{eq:FparSR}
\end{eqnarray}
We also find that the invariant amplitude multiplying $q_\mu$ in the correlation function vanishes. This leads to an additional  relation 
between the three form factors corresponding to the axial current:
\ba
\sqrt{q^2}F_0(k^2,q^2,\zeta) &=& \frac{1}{m_D^2-q^2-k^2} \Big[\sqrt{\lambda_D} 
\sqrt{q^2}F_t(k^2,q^2,\zeta) 
\nonumber\\
&+& 2\sqrt{k^2}q^2(2\zeta -1)F_\parallel(k^2,q^2,\zeta)\Big] \, .
\label{eq:F0}
\ea
This relation, combined with the LCSRs (\ref{eq:FperpSR}) and 
(\ref{eq:FparSR}), respectively,
for $\sqrt{q^2}F_t$ and $F_{\parallel}$, will be used to obtain the  form factor 
$F_0$.

In the case of tensor current, where $\Gamma_a=\sigma_{\mu\nu}q^\nu$\,, the LCSR for 
the form factor $F^T_{\perp}$ obtained from the 
single invariant amplitude is reduced to the one for 
the vector \-current form factor $F^T_{\perp}$, yielding  the simple relation
\begin{equation}
F^T_\perp(k^2,q^2,\zeta)=m_c F_\perp(k^2,q^2,\zeta)\,.
\label{eq:FTperpSR}
\end{equation}
The above two relations are valid only in the leading twist-2 approximation adopted here
and will be violated by power-suppressed corrections of higher-twist DAs.

finally, considering the pseudotensor current with the Dirac structure $\Gamma_a=\sigma_{\mu\nu}q^\nu\gamma_5$,  we obtain the LCSR for one of the form factors from the invariant amplitude multiplying $\bar{k}_\mu$:
\begin{eqnarray}
F_{\parallel}^T(k^2,q^2,\zeta)\!\!&=& \!\!
\frac{\sqrt{k^2}\, m_c^2 }{2m_D^2f_D}\int\limits_{u_0}^1\frac{du}{u^2}
\Big(m_c^2 -u^2 k^2  -q^2\Big)
\nonumber \\
&\times& \!\!e^{\big(\frac{m_D^2}{M^2}
-\frac{m_c^2 +u\bar{u}k^2 -\bar{u}q^2 }{uM^2}\big)}
\frac{\Phi_{(I=1)}^{\perp}(k^2\!, u, \zeta)}{2\zeta - 1} 
\,.
\label{eq:FTparSR}
\end{eqnarray}
Furthermore, from the invariant amplitude multiplying  $q_\mu$, we obtain LCSR  for a linear combination of 
both form factors $F^T_\parallel$ and $F^T_0$, yielding the relation for the latter: 
\ba
&&F_0^T(k^2,q^2,\zeta) \!\!
= \frac{\sqrt{q^2}}{m_D^2-k^2-q^2}
\Bigg\{2\sqrt{k^2}(2\zeta-1)F_{\parallel}^T(k^2,q^2,\zeta)
\nonumber\\
&&-\frac{\sqrt{\lambda_D}\,m_c}{2m_D^2f_D}
\int\limits_{u_0}^1\frac{du}{u^2}
\, 
e^{\big(\frac{m_D^2}{M^2}-\frac{m_c^2 + u\bar{u}k^2-\bar{u}q^2 }{uM^2}\big)}
\Big[ 
\Phi_{(I=0)}^{\parallel}(k^2\!,u, \zeta)-
\Phi_{(I=1)}^{\parallel}(k^2\!,u,\zeta)\Big]\Bigg\}\,.
\label{eq:FT0SR}
\nonumber\\
\ea

Note that here, as in \cite{Hambrock:2015aor} and \cite{Cheng:2017sfk}, 
we confine ourselves with the leading twist-2 
approximation for dipion amplitudes.
Higher twists in the light-cone expansion were not worked out for dipion DAs. Their contributions are expected to 
induce power corrections to the LCSRs, inverse proportional
to the large scale which in our case is of $O(M)$.

\subsection{LCSRs for $S$-wave and $P$-wave form factors}
\label{sect:pwe}
Each $D^0\to \pi^+\pi^-$ form factor 
can be decomposed into a sum over separate components corresponding to 
a definite orbital momentum of the final dipion state. These partial-wave expansions for all seven form factors 
of our interest are  
collected in (\ref{eq:pwexpFpar}-(\ref{eq:pwexpFT}).
Using them, LCSRs obtained above, can be transformed, as shown in 
\cite{Hambrock:2015aor,Cheng:2017sfk}, into separate
sum rules for the  $S$-wave $(\ell=0)$ and $P$-wave $(\ell=1)$ form factors.
In the approximation adopted here, only these two partial waves enter
the $D^0$ decay widths into dipion and invisibles. 

To give one example in detail, we derive here the LCSR   for the $P$-wave of the form factor $F_\perp(k^2,q^2,\zeta)$, denoted as $F^{(\ell=1)}_\perp(k^2,q^2)$. Substituting  
into the left-hand side of LCSR  (\ref{eq:FperpSR}) 
the partial wave expansion for this form factor given in 
(\ref{eq:pwexpFpar}),  we simultaneously use the  
the double (Gegenbauer-polynomial and partial-wave) expansion 
of the DAs entering this LCSR. The latter expansions are presented in 
Appendix~\ref{app:expDA}. According to our assumption, substantiated
in the next section, we retain only
asymptotic terms of the Gegenbauer expansion, which have the lowest index $n$. 
After that, we
multiply  both sides  of the resulting equation   with the first-order 
Legendre polynomial $P_{1}^{(0)}(\cos\theta_\pi)$ and integrate over $\cos\theta_\pi$. As a result, only the term with $n=0$ and $\ell=1$  
from the expansion of the chiral-odd DA with $I=1$ remains. The $I=0$ 
chiral-odd DA has no $\ell=1$ term, in accordance with  symmetry.
We thus obtain the sum rule for the $P$-wave of the form factor $F_\perp$:  
\ba
F_\perp^{(\ell=1)}(k^2,q^2) =-\frac{\sqrt{3}\sqrt{k^2}\sqrt{\lambda_D} }{m_D^2 f_D f_{2\pi}^\perp}
B_{01(I=1)}^{\perp}(k^2)\,m_c\!\!
\int\limits_{u_0}^{1}\!\! du\, \bar{u}\, e^{\big(\frac{m_D^2}{M^2}-\frac{m_c^2
+ u\bar{u}k^2  -\bar{u}q^2 }{uM^2}\big)}\,. \label{eq:Fperplcsr} 
\label{eq:FperpPw}
\ea

In a similar way, all other partial waves of form factors in the decompositions (\ref{eq:spwav}) in Appendix~\ref{app:FFs} are obtained. We have, from the LCSR (\ref{eq:FtSR}):
\ba
&&\sqrt{q^2}F_t^{(\ell=0)}(k^2,q^2)= 
\frac{9\, \beta_\pi}{m_D^2\,f_D}
B_{10(I=0)}^{\parallel}(k^2)\,
\nonumber\\
&&\times m^2_c \! 
\int\limits_{u_0}^1\frac{du}{u}\bar{u}
(1-2u)\Big(m_c^2+u^2k^2-q^2\Big)
e^{\big(\frac{m_D^2}{M^2}
-\frac{m_c^2 + u\bar{u}k^2 -\bar{u}q^2 }{uM^2}\big)}\,,
\label{eq:FtSwav} 
\ea
\ba
&&\sqrt{q^2}F_t^{(\ell=1)}(k^2,q^2)
= \frac{\sqrt{3}\beta_\pi}{m_D^2\,f_D}
B_{01(I=1)}^{\parallel}(k^2)
\nonumber\\
&&\times m^2_c\!
\int\limits_{u_0}^1\frac{du}{u}\bar{u}
\Big(m_c^2+u^2k^2-q^2\Big)
e^{\big(\frac{m_D^2}{M^2}
-\frac{m_c^2 + u\bar{u}k^2 -\bar{u}q^2 }{uM^2}\big)}
 \,, 
\label{eq:FtPwav}
\ea
and from the LCSR (\ref{eq:FparSR}):
\begin{eqnarray}
&&F^{(\ell=1)}_{\parallel}(k^2,q^2)= 
-\frac{\sqrt{3}\sqrt{k^2}}{m_D^2f_D f_{2\pi}^\perp }
 B_{01(I=1)}^{\perp}(k^2)
\nonumber\\
&&\times m_c\int\limits_{u_0}^1\frac{du}{u}\,\bar{u}
\Big(m_c^2+u^2k^2-q^2\Big)
 e^{\big(\frac{m_D^2}{M^2}
-\frac{m_c^2 + u\bar{u}k^2  -\bar{u}q^2 }{uM^2}\big)}
 \,.
\label{eq:Fparpwav}
\end{eqnarray}
Furthermore, separating $S$- and $P$-waves in  the relation (\ref{eq:F0}), we obtain: 
\begin{eqnarray}
\sqrt{q^2}F_0^{(\ell=0)}(k^2,q^2) &= &\frac{\sqrt{\lambda_D}}{m_D^2-q^2-k^2} \sqrt{q^2}F_t^{(l=0)}(k^2, q^2)
 \,,
\label{eq:F0relsw}\\
\sqrt{q^2} F_0^{(\ell=1)}(k^2,q^2) &=&\frac{1}{m_D^2-q^2-k^2}\Bigg[\sqrt{\lambda_D}
\sqrt{q^2}F_t^{(\ell=1)}(k^2,q^2) 
\nonumber\\
&+&2 \sqrt{k^2} \beta_\pi q^2 F_\parallel^{(\ell=1)}(k^2,q^2)\Bigg] \,.
\label{eq:F0relpw}
\end{eqnarray}

Since the LCSR for the tensor-current form factor $F^T_{\perp}$
only differs by an extra factor $m_c$ from the LCSR 
(\ref{eq:FperpSR})  for the vector-current
form factor, 
the same relation holds for their lowest $P$-waves, yielding
\ba
&&F_\perp^{T(\ell=1)}(k^2,q^2) =m_c F_\perp^{(\ell=1)}(k^2,q^2)\,.
\label{eq:FTperpPwav}
\ea

For one of the pseudotensor-current form factors we obtain
\ba
&&F_\parallel^{T(\ell=1)}(k^2,q^2) =-\frac{\sqrt{3}\sqrt{k^2}}{m_D^2f_D 
f_{2\pi}^\perp }B_{01(I=1)}^{\perp}(k^2)
\nonumber\\
&&\times m_c^2\!\int\limits_{u_0}^1 \frac{du}{u}\,\bar{u}
\Big(m_c^2-u^2k^2-q^2\Big)
 e^{\big(\frac{m_D^2}{M^2}
-\frac{m_c^2 + u\bar{u}k^2 -\bar{u}q^2}{uM^2}\big)}\,,
 \label{eq:FTparPwav}
\ea
whereas, the LCSRs for the $S$- and $P$-waves of the other form factor $F_0^T$
follow from (\ref{eq:FT0SR}): 
\ba
&&  F_0^{T(\ell=0)}(k^2,q^2) = \frac{9\sqrt{\lambda_D} \beta_\pi
\sqrt{q^2}}{m_D^2 f_D
(m_D^2-k^2-q^2)}B_{10(I=0)}^{\parallel}(k^2)
\nonumber\\
&&\times m_c\!\!\int\limits_{u_0}^{1}\! \frac{du}{u}\bar{u}(1-2u)
(m_c^2-u^2k^2-q^2)
\, e^{\big(\frac{m_D^2}{M^2}-\frac{m_c^2  + u\bar{u}k^2-\bar{u}q^2}{uM^2}\big)}\,, 
\label{eq:FT0sw} 
\ea
\ba
&&F_0^{T(\ell=1)}(k^2,q^2) =\frac{\beta_\pi \sqrt{q^2} }{m_D^2-k^2-q^2}\Bigg[
2\sqrt{k^2}F_\parallel^{T(\ell=1)}
+\frac{\sqrt{3}\sqrt{\lambda_D}}{m_D^2 f_D}
B_{01(I=1)}^{\parallel}(k^2)\!\!
\nonumber\\
&&\times m_c\!\int\limits_{u_0}^{1}\!\! \frac{du}{u} \,\bar{u} (m_c^2-u^2k^2-q^2)\,
e^{\big(\frac{m_D^2}{M^2}-\frac{m_c^2  + u\bar{u}k^2  -\bar{u}q^2}{uM^2}\big)}
\Bigg]. 
\label{eq:FT0pw} 
\ea
\section{ Numerical results}
\label{sect:num}

\subsection{Input parameters and choice of dipion DAs}
We  turn to  numerical evaluation of the $S$- and $P$-wave 
$D^0\to \pi^+\pi^-$ form factors,
given by the LCSRs  (\ref{eq:FperpPw}) -(\ref{eq:FT0sw}).
\begin{table}[h]
\begin{center}
\begin{tabular}{|l|l|c|}
\hline
 Parameter & Value & Ref. \\
 \hline
 $D$-meson decay constant & $f_D= 212.0 \pm 0.7$ MeV &  \cite{FLAG:2024oxs} \\    
 Renormalization scale &$\mu =1.4$ GeV  &\\ 
 $m_c(\mu=1.4 ~\mbox{GeV})$ & $1.22 \pm 0.02$ GeV&\\
 Borel parameter &
 $M^2= 4.5\pm 1.0 ~\mbox{GeV}^2 $ &
 \cite{Khodjamirian:2009ys} \\
 Duality threshold & $s_0^D= 7.0\pm 0.5~\mbox{GeV}^2$ &\\
 \hline
 \hline
\end{tabular}
\end{center}
\caption{Input used in the numerical analysis of LCSRs for $D^0\to \pi^+\pi^-$
form factors.}.
\label{tab:inputs2}
\end{table}
The pion and $D$-meson masses, as well as 
the $c$-quark mass are taken from \cite{PDG} (see Table~\ref{tab:inputs1}). 
We employ the scale-dependent $\overline{MS}$ quark mass, as it is usual for the QCD sum rule  applications, where a virtual quark perturbatively propagates in the OPE diagrams.
Furthermore, for the $D$-meson
decay constant $f_D$, defined in (\ref{eq:fD}), we use
the average value of lattice QCD calculations presented in \cite{FLAG:2024oxs}. The renormalization scale $\mu$,
the intervals of the Borel mass  and of the effective duality threshold are taken  the same as in the LCSRs for 
the $D\to \pi$ form factors in \cite{Khodjamirian:2009ys}.  Our choice is justified by the fact that in both cases the correlator with the same $D$-meson interpolating current is used. All these input
parameters are presented in Table~\ref{tab:inputs2}.

The choice of dipion DAs in LCSRs deserves a separate discussion.
These DAs are fully determined by the 
coefficient functions $B^{\perp,\parallel}_{n\ell,(I)}(k^2)$ multiplying the Gegenbauer polynomials 
in the expansions (\ref{eq:phiparCPWI1}) and 
(\ref{eq:phiparCPWI0}).
Since we confine ourselves to the $S$- and $P$-wave form  factors, only the coefficient functions with $\ell=0$ and $\ell=1$
are taken into account. 

Furthermore, we need to justify that in the resulting LCSRs (\ref{eq:FperpPw}) -(\ref{eq:FT0sw}), only the functions
\be
B_{01(I=1)}^{\perp}(k^2), ~~~B_{01(I=1)}^{\parallel}(k^2),~~~
B_{10(I=0)}^{\parallel}(k^2)\,,
\label{eq:allcoeffs}
\ee
with  $n=0,1$ are retained
\footnote{Here, for brevity, we suppress the scale-dependence given in (\ref{eq:ERBL}).}.
 Note that this approximation is analogous to the asymptotic form of the  
single-pion twist-two  DA. 
In LCSRs with the single-pion DA, the expansion in 
Gegenbauer polynomials
is usually truncated at a certain low $n$, typically, at $n=4$.
A general argument in favour of this truncation is
that at large scales used in the OPE, there is 
a numerical suppression of  the expansion coefficients (Gegenbauer moments) at large $n$,
due to the anomalous dimension growing with $n$.
It is also important, that low-scale values of the first few nonasymptotic moments
are reasonably small with respect to the  $n=0$ moment normalized to unit.
This assessment is based on estimates of the Gegenbauer coefficients with $n=2,4$ using various methods, which include lattice QCD, two-point QCD sum rules or comparison of LCSRs for the pion form factors with data
(see e.g. \cite{Cheng:2020vwr}). 

In the case of dipion DAs, the first argument mentioned above --  a suppression due to evolution to a sufficiently large scale -- is also valid, due to the 
same scale dependence \cite{Polyakov:1998ze}
of the twist-two dipion  and single-pion DAs. 
Note that in (\ref{eq:allcoeffs}) only the coefficient function
with $(n\,\ell)=(1 0)$ is scale-dependent.
To fully assess the accuracy 
of  including only the first three coefficient functions listed in (\ref{eq:allcoeffs}), we  need estimates of the next coefficient functions with $(n\,\ell)=(21),(41),..$ 
and $(n\,\ell)=(30),(50),..$ with respect to  the ones with $(n\,\ell)=(01)$  and, respectively, $(n\,\ell)=(10)$ at a low scale. 
To this end, we employ a general representation \cite{Polyakov:1998ze} for the coefficient functions,
based on the dispersion relation with $N$ subtractions and on its  Omn\'{e}s solution:
 \ba
B_{n\ell(I)}(k^2)&=&B_{n\ell(I)}(0)
\exp\Bigg[\sum\limits_{r=1}^{N-1}\frac{(k^2)^r}{r!} 
\frac{d^{\,r}}{d(k^2)^r}\ln B_{n\ell(I)}(k^2)\Bigg|_{k^2=0}
\nonumber\\
&+&\frac{(k^2)^N}{\pi}\!\!\int\limits_{4m_\pi^2}^{\infty}\!\!
ds \frac{\delta^{(I)}_\ell(s)
}{s^N(s-k^2-i\epsilon)
}
\Bigg]\,,
 \label{eq:Omnes}
 \ea
valid for both chiral-even and chiral-odd DAs and for both isospins. 
In the above, $\delta^{(I)}_\ell(s)$ is the phase shift of the pion-pion scattering with isospin $I$ and orbital momentum $\ell$. 
The  Omn\'{e}s solution is strictly valid only up to the inelastic threshold, at $k^2<(4m_\pi)^2$. Nevertheless,  as 
many analyses of this channel demonstrate, for $\ell=0,1$ it can practically  be used at larger values of $k^2$.
Following \cite{Polyakov:1998ze}, we will apply (\ref{eq:Omnes}) with $N=2$, so that for each combination ($n\ell$),
only two low-energy parameters, 
$B_{n\ell}(0)$ and $d/dk^2 \ln\,B_{n\ell}(k^2)|_{k^2=0}$, are needed.

 Numerical estimates of the  coefficient functions at low $k^2$ were obtained in \cite{Polyakov:1998td}
(see also \cite{Polyakov:1998ze}), 
employing the instanton model of QCD vacuum 
\footnote{This model was also used in \cite{Hambrock:2015aor} 
as an input to LCSRs for the $B\to\pi\pi$ form-factors.}. Using these estimates
for $B^{\perp,\parallel}_{n1(I=1)}(0)$ and $d/dk^2 B^{\perp,\parallel}_{n1(I=1)}(k^2)|_{k^2=0}$ at $n=0,2,4$
(see Table~1 in \cite{Polyakov:1998ze}) 
we obtain the ratios
$$|B^\perp_{n1(I=1)}(k^2)|/| B^\perp_{01(I=1)}(k^2)|,~~
|B^\parallel_{n1(I=1)}(k^2)|/| B^\parallel_{01(I=1)}(k^2)|, ~~(n=2,4)\,,
$$ 
at $k^2>4m_\pi^2$ using (\ref{eq:Omnes}). Note that these ratios 
are independent of the integrals over scattering phases.
We find that, numerically, all above ratios are less than 20\% 
in the whole physical region $4m_\pi^2<k^2<m_D^2$. 

Turning to  the remaining coefficient functions 
$B^\parallel_{n0(I=0)}(k^2)$, we find in 
\cite{Polyakov:1998ze} the instanton-model 
estimate only for the function with $(n\ell)=(10)$.
Still, a relative suppression of the functions with $n=(30),(50)$ -- at the same level as 
in the case of the functions with $(n\ell)=(21),(41)$ -- can be
inferred from the analytical expression for the  DA 
$\Phi_{(I=0)}^\parallel(k^2,u,\zeta)$ obtained in the same 
instanton-vacuum model in \cite{Polyakov:1998td}.

Adopting for our LCSRs the set  of 
three functions listed in (\ref{eq:allcoeffs}), we specify their
numerical inputs one by one.
\begin{figure}[t]
\begin{center}
\includegraphics[scale=1.0]{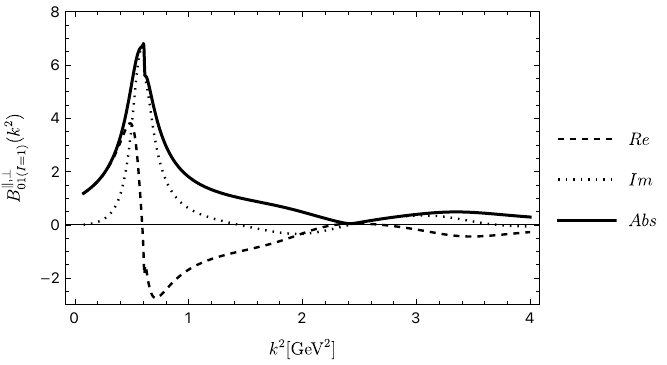}
\end{center}
\caption{  
The coefficient function $B_{01(I=1)}^{\parallel,\perp}(k^2)$  equal to the pion e.m. form factor in the timelike region of the dipion invariant mass.
The form factor is extracted from the measurements of 
$e^+e^-(\gamma)\to \pi^+\pi^-$ \cite{BaBar:2012bdw} fitted to the four $\rho$-resonance model. 
Plotted separately are the real (dashed), imaginary (dotted) parts and the absolute value (solid)  at the central values of fit parameters.
}
\label{fig:B01}
\end{figure}
We start with $B_{01(I=1)}^{\parallel}(k^2)$, which, according to the normalization condition (\ref{eq:B01par}), is equal to the 
pion e.m. form factor. The most accurate measurement of this form factor was obtained by BaBar collaboration \cite{BaBar:2012bdw},
from the cross section of $e^+e^-(\gamma)\to \pi^+\pi^- $  with the initial-state radiation.  The results
as a function of  $\sqrt{s}=\sqrt{k^2}$
were fitted  to a model of $F^{(em)}_{\pi}(k^2)$, containing 
a superposition of the $\rho(770)$ and its three subsequent radial excitations, and 
taking into account also the minor effect of the $\rho-\omega$ mixing. For brevity, we do not repeat here the bulky fit formula (26) and 
Table VI of fit parameters from \cite{BaBar:2012bdw}, including 
the residues of 
resonance terms, masses and widths of $\rho$-resonances.
(see also \cite{Cheng:2020vwr} where the same fit was used and the resonance-model formula is written in a somewhat more clear form). Here we prefer this simpler option for the e.m. pion form factor to a more 
rigorous Omn\'{e}s representation (see e.g., \cite{Colangelo:2018mtw})
where the BaBar data are also used as a part of the input.
In Fig.~\ref{fig:B01} we plot 
\begin{eqnarray}
 B_{01(I=1)}^{\parallel}(k^2)&=& \big[F_{\pi}^{\rm (em)}(k^2)\big]_{BaBar fit} 
\label{eq:Fpiem_model}
\end{eqnarray}
in the region of dipion invariant
mass $4m_\pi^2\leq k^2\leq m_D^2$ relevant for the $D\to \pi^+\pi^-{\cal I}$ decays.

For the coefficient function 
$B_{01(I=1)}^{\perp}(k^2)$ entering LCSRs for 
$P$-wave form factors,  
we use (\ref{eq:B01perp}), relating thos function to the pion tensor form factor.
The key observation, following from the dispersive 
analysis of this form factor in 
\cite{Hoferichter:2018zwu}, is  that we can use the 
relation between the pion vector (or e.m.) and tensor
form factors:
\be
F^t_\pi(k^2)=F^t_\pi(0)F_\pi^{em}(k^2)\,,
\label{eq:vect_vs_tensFF}
\ee
hence 
\be
B_{01(I=1)}^{\perp}(k^2)= F_\pi^{em}(k^2)\,.
\label{eq:normB01perp}
\ee
The relation 
(\ref{eq:vect_vs_tensFF}) is strictly valid 
in the region of elastic unitarity of the 
pion-pion $P$-wave scattering. 
We will use it as an approximation also at larger $k^2$, 
having in mind that 
the magnitude of the
form factor is very small there compared to the region 
around the $\rho(775)$ resonance.

For the dimensionful constant 
$f^\perp_{2\pi}$ which normalizes  $F_\pi^t$ according to  (\ref{eq:fperp2pi}),  we use the value 
\be
f_{2\pi}^\perp=1.43\pm 0.08~\mbox{GeV} \,, 
\label{eq:fperp2pinum}
\ee
obtained from the lattice QCD result  \cite{Baum:2011rm} for the pion tensor
form factor at zero momentum transfer:
$B^{T,u}=0.195\pm 0.010$ . Here we employ the
relation: $f_{2\pi}^\perp=2m_\pi/B^{T,u}$,
following from the comparison of normalizations.

To complete the input for dipion DAs, we need to specify also  the 
coefficient function $B_{10(I=0)}^{\parallel}(k^2)$.
Contrary the $I=1$ coefficient functions, it cannot be directly related to any measurable pion form factor,
in particular the normalization condition (\ref{eq:PhiI0norm})
is rather nontrivial. 
Nevertheless, we still can use the general Omn\'{e}s representation (\ref{eq:Omnes}) at $N=2$ and $\ell=0$:
 \ba
B^\parallel_{10(I=0)}(k^2)&=&B^\parallel_{10(I=0)}(0)
\exp\Bigg[k^2
\frac{d}{dk^2}\ln B^\parallel_{10(I=0)}(k^2)\Bigg|_{k^2=0}
\nonumber\\
&+&\frac{(k^2)^2}{\pi}\!\!\int\limits_{4m_\pi^2}^{\infty}\!\!
ds \frac{\delta^{(I=0)}_0(s)
}{s^2(s-k^2-i\epsilon)
}
\Bigg]\,,
 \label{eq:Omnes0}
 \ea
where $\delta_0^{(I=0)}(k^2)$ is the $S$-wave (isospin zero) 
phase shift of the pion-pion scattering.
We take the latter from one of the most recent analyses performed in \cite{Garcia-Martin:2011iqs} 
up to $k^2=(1.42~\mbox{GeV})^2$, with a  smooth continuation to larger dipion masses as  suggested in \cite{Blackstone:2024ouf}.
Furthermore, the low-energy parameters in (\ref{eq:Omnes0}) are 
taken from the instanton-vacuum model estimate \cite{Polyakov:1998td},\cite{Polyakov:1999gs}:
\be
B^\parallel_{10(I=0)}(0)=0.55, ~~
\frac{d}{dk^2}\ln B^\parallel_{10(I=0)}(k^2)\Bigg|_{k^2=0}=0.73 
~\mbox{GeV}^{-2}\,.
\label{eq:Bpar10mu0}
\ee
Note that, according to \cite{Polyakov:1998td}, this
coefficient function is normalized at a low scale 
$\mu_0=0.7$ GeV. Therefore, we take into account the evolution to the adopted scale $\mu=1.4$ GeV for the OPE, applying the relation (\ref{eq:ERBL}) at $n=1$, with $\gamma_1=32/9$, and at $N_f=3$. 
%
\begin{figure}[htb!]
\begin{center}
\includegraphics[scale=1.0]{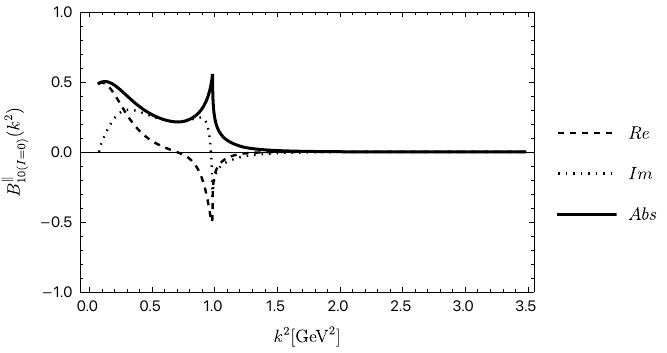}
\end{center}
\caption{  
The coefficient function $B_{10(I=0)}^{\parallel}(k^2)$ 
in the region of dipion invariant mass $2m_\pi<\sqrt{k^2}<m_D$.
The real (dashed), imaginary (dotted) parts and the absolute value (solid)  calculated at the central values of input parameters are plotted separately.
}
\label{fig:B10}
\end{figure}
As a result,
both entries in (\ref{eq:Bpar10mu0})
are multiplied by a renormalization factor
equal to 0.74. 
In Fig.~\ref{fig:B10} our result for the coefficient  function  (\ref{eq:Omnes0}) is plotted 
in the physical region of the dipion mass. We see that the absolute value of this
function has  prominent maxima near $\sqrt{k^2}=350$ MeV  and  $\sqrt{k^2}=990$ MeV, that is, respectively,
in the vicinity of the scalar/isoscalar resonances $f_0(500)$ and $f_0(980)$ \cite{PDG}.

\subsection{ LCSR results for the form factors at $q^2< 0$}

After specifying  input parameters in the LCSRs (\ref{eq:FperpPw}) -(\ref{eq:FT0sw}),
we numerically evaluate  the seven $P$-wave and three $S$-wave 
$D^0\to \pi^+\pi^-$ form factors. 
Importantly, in these LCSRs,
the complex phase of each form factor at $q^2<0$ depends only on the dipion mass squared $k^2$, as it is the phase of the corresponding coefficient function
$B_{01(I=1)}^\perp(k^2),~ B_{01(I=1)}^\parallel(k^2)$  or $B_{10(I=0)}^{\parallel}(k^2)$, and simultaneously, the phase
of $\pi\pi$ scattering  in the $P$-wave or $S$-wave, respectively. 
Therefore, each form factor ${\cal F}(k^2,q^2)$
obtained from LCSRs, can be 
represented  in a generic form: 
\be
{\cal F}(k^2,q^2)= |B_{{\cal F}}(k^2)|{\rm Arg}\left[i\,B_{{\cal F}}(k^2)\right] 
\overline{{\cal F}}(k^2,q^2)= |{\cal F}(k^2,q^2)| {\rm Arg}\left[i\,B_{{\cal F}}(k^2)\right]\,, 
\label{eq:absform}
\ee
where $B_{\cal F}(k^2)$ is the corresponding 
coefficient function of dipion DA, and 
$\overline{{\cal F}}(k^2,q^2)$ is a real-valued
function at $q^2<0$.
Since in this paper we are only interested in the differential branching ratios, in which the form factors do not interfere, 
in the following numerical analysis we constrain ourselves
with the absolute values $|{\cal F}(k^2,q^2)|$.

Furthermore, we should keep in mind that our LCSRs are
obtained with  the lowest twist-two accuracy 
for dipion DAs. Hence, in order 
to avoid large power corrections from unaccounted higher-twist contributions to OPE, 
we calculate the form factors 
at sufficiently large $|q^2|$ at $q^2<0$.
We choose the following interval: 
\be
\big(q^2_{0}=-6.0~\mbox{GeV}^2\big)\leq q^2 \leq \big(q^2_{1}=-3.0~\mbox{GeV}^2\big)\,,
\label{eq:region}
\ee
so that the dominant  region of  
the dipion invariant mass, $4m_\pi^2\leq k^2\lesssim 1.0$ GeV$^2$,
is still much smaller than $|q^2|$.
Note that at larger than 1.0 GeV dipion masses, the Gegenbauer coefficient functions
are  suppressed, as can be seen from 
Figs.~\ref{fig:B01},\, \ref{fig:B10}.

Our numerical results for all $D^0\to\pi^+\pi^-$ $P$-wave ($S$-wave) form factors in the region defined in (\ref{eq:region}) are plotted 
in Figs.~\ref{fig:FPwavVA}, \ref{fig:FPwavT},
(Fig.~\ref{fig:FSwav}) for the central values of the input, as functions of $q^2$ and 
at the dipion mass squared $k^2=m_\rho^2$ ($k^2=1.0$ GeV$^2$) at which the coefficient functions 
$B_{01(I=1)}^\perp(k^2),~ B_{01(I=1)}^\parallel(k^2)$ ( $B_{10(I=0)}^{\parallel}(k^2)$)
have their maxima. 
To display more details, 
in Tables~\ref{tab:FFpwavq}, (\ref{tab:FFSwav}) we 
present the results for the  $P$-wave ($S$-wave) form factors at  the boundaries
$q_0^2$ and $q_1^2$ of (\ref{eq:region}).
Presented in these tables are the mean values and standard deviations obtained by evaluating each LCSR  at $10^4$ random 
combinations of the inputs parameters.
We vary only those parameters of LCSRs which have 
noticeable (larger than $ 1\%$) uncertainties. Taken into account are: 
\begin{itemize}
\item the scale variation of  the $c$-quark mass: $1.09~\mbox{GeV}<m_c<1.26~\mbox{GeV}$ (at $2.0~\mbox{GeV}>\mu >1.3$ GeV); 
\item the intervals of the Borel parameter $M^2$ and of the duality threshold $s_0^D$ quoted in Table~\ref{tab:inputs2} ;
\item the uncertainty  of the pion tensor form factor $f_{2\pi}^\perp$ in (\ref{eq:fperp2pinum}). 
\end{itemize}
The above mentioned ranges are interpreted as flat intervals and, for a more conservative
estimate, we assume no correlations between them.
{\small
\begin{table}[t!]
\centering 
\begin{tabular}{|c||c|c|}
\hline 
&&\\[-2.5mm]
${\cal F}$ & $|{\cal F}(m_\rho^2,q_0^2)|$ 
&$|{\cal F}(m_\rho^2,q_1^2)|$\\
&&\\[-2.5mm]
\hline
&&\\[-2.5mm]
$F^{(\ell=1)}_\perp$ 
& $ 7.04\pm 0.37$  
&$ 8.37\pm 0.40 $ 
\\
&&\\[-2.5mm]
\hline
&&\\[-2.5mm]
$ \!\sqrt{q^2} F^{(\ell=1)}_t$\! [GeV]
& $ 15.40\pm 0.94$
& $ 18.68 \pm 1.03 $
\\
&&\\[-2.5mm]
\hline
&&\\[-2.5mm]
$ F^{(\ell=1)}_\parallel$ 
& $ 7.61\pm 0.46  $
& $ 9.25 \pm 0.49 $
\\
&&\\[-2.5mm]
\hline
&&\\[-2.5mm]
$ \sqrt{q^2}F^{(\ell=1)}_0$ [GeV]
&$24.20 \pm 1.33$
& $ 27.36 \pm 1.33$
\\
&&\\[-2.5mm]
\hline
&&\\[-2.5mm]
$ F^{T(\ell=1)}_\perp$ [GeV]
& $8.27 \pm 0.46 $
& $ 9.84 \pm 0.48 $
\\
&&\\[-2.5mm]
\hline
&&\\[-2.5mm]
$ F^{T(\ell=1)}_\parallel$ [GeV]
& $ 8.29\pm 0.52 $
& $ 9.88 \pm 0.55$
\\
&&\\[-2.5mm]
\hline
&&\\[-2.5mm]
$ F^{T(\ell=1)}_0$ [GeV]
& $ 29.91 \pm 2.28  $
& $ 23.70 \pm 1.71   $
\\
&&\\
\hline
\end{tabular}
\caption{ Mean absolute values and standard deviations of the $P$-wave form factors at 
$k^2=m_\rho^2$ obtained from LCSRs   at $q_0^2=-6.0\,\mbox{GeV}^2$ (second row)  and 
$q_1^2=-3.0\,\mbox{GeV}^2$ (third row).
} 
\label{tab:FFpwavq}
\end{table}

{\small
\begin{table}[t!]
\centering 
\begin{tabular}{|c||l|l|}
\hline 
&&\\[-2.5mm]
${\cal F}$ 
&$|{\cal F}(1.0~\mbox{GeV}^2,q_0^2)|$
& $|{\cal F}(1.0~\mbox{GeV}^2,q_1^2)|$\\
&&\\[-2.5mm]
\hline
&&\\[-2.5mm]
$ \sqrt{q^2} F^{(\ell=0)}_t$ [GeV]
&$ 1.47\pm 0.08 $
& $  1.19\pm 0.10 $    \\
&&\\[-2.5mm]
\hline
&&\\[-2.5mm]
$ \sqrt{q^2}F^{(\ell=0)}_0$ [GeV]
& $ 1.70\pm 0.10  $
& $ 1.41 \pm 0.11 $ \\
&&\\[-2.5mm]
\hline
&&\\[-2.5mm]
$ F^{T(\ell=0)}_0$  [GeV] 
& $ 3.10 \pm 0.11 $
& $ 1.64 \pm 0.03 $ \\ 
&&\\
\hline
\end{tabular}
\caption{  The same as in Table \ref{tab:FFpwavq}, 
for the $S$-wave form factors at 
$k^2=1.0$ GeV$^2$.
} 
\label{tab:FFSwav}
\end{table}
}

The parametric uncertainties of 
the form factors shown in 
Tables~\ref{tab:FFpwavq}, (\ref{tab:FFSwav}
 are all in the ballpark of  $(5-8)\%$.
 It is more difficult to assess additional  uncertainties  
 introduced by our limited knowledge of the 
 coefficient functions 
 $B_{01(I=1)}^\perp(k^2)$, $ B_{01(I=1)}^\parallel(k^2)$  and $B_{10(I=0)}^{\parallel}(k^2)$,
 entering LCSRs. Note that their experimental 
 inputs stemming from the  pion form-factor and pion-pion
 scattering measurements generally have small errors.
 We neglect these errors  here because they are in any case 
 smaller than the unknown uncertainties of the parameters
 (\ref{eq:Bpar10mu0}) as well as the contributions of neglected  higher Gegenbauer functions. Rather
 conservatively, we attribute an additional $\pm 20\%$ error to all three coefficient functions. This corresponds to the estimated upper limit of the relative size 
 of the neglected coefficient functions  $B_{n1}$ with $n=2,4,...$  and 
 $B_{n0}$ with $n=3,5,...$ . 
 In addition, we include into the error budget 
a  $\pm 10\%$ uncertainty of the unknown NLO, $O(\alpha_s)$ contributions to the OPE in LCSRs. This assessment is based on the 
maximal size of analogous terms   in LCSRs 
for $D\to \pi$ form factors \cite{Khodjamirian:2009ys} that have  a similar
short-distance part of OPE with a virtual $c$-quark.
All  uncertainties mentioned above will be 
added in quadrature and taken into account
below in the evaluation of branching ratios containing the squares of form factors.

\subsection{ Form factors at $q^2\geq 0$ 
from $z$-expansion }

\begin{figure}[t]
\begin{center}
\includegraphics[scale=0.72]{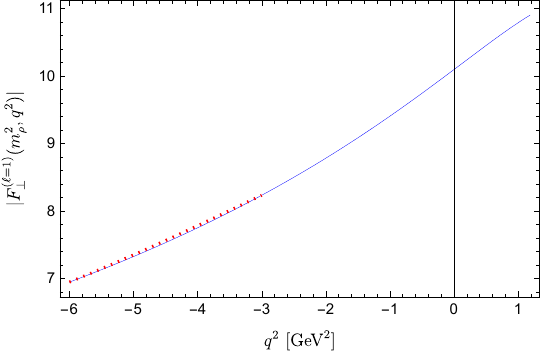}
\includegraphics[scale=0.72]{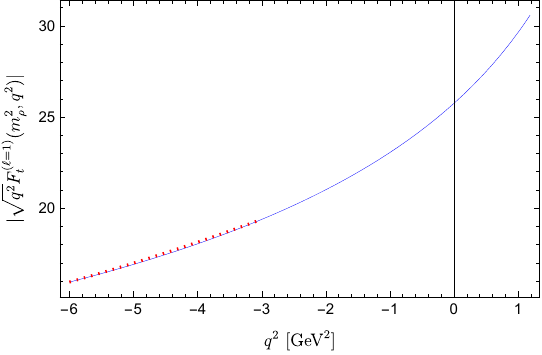}\\
\includegraphics[scale=0.72]{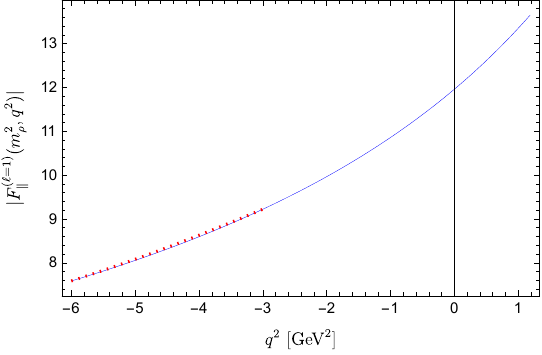}
\includegraphics[scale=0.72]{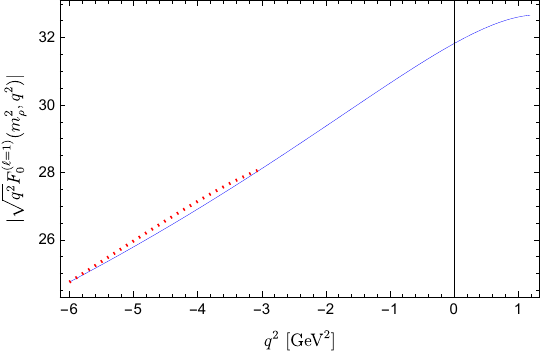}
\end{center}
\caption{  
Absolute values of the $P$-wave 
$D^0\to \pi^+\pi^-$
form factors of the vector and axial 
$c\to u$ currents at $k^2=m_\rho^2$, calculated 
 from LCSRs using central input (red-dotted) 
and fitted to the z-expansion (blue-solid). 
}
\label{fig:FPwavVA}
\end{figure}
To obtain differential widths of $D^0\to \pi^+\pi^-{\cal I}$
decays, we need to evaluate the  $D^0\to \pi^+\pi^-$ form factors
${\cal F}^{(\ell)}(k^2,q^2)$
in the physical region 
\be
0\leq q^2 =m_{\cal I}^2\leq (m_D-2m_\pi)^2\,.
\label{eq:q2reg}
\ee

To this end, we apply the standard procedure
of $z$-expansion, based on the transformation of 
the $q^2$ variable: 
\begin{figure}[h]
\begin{center}
\includegraphics[scale=0.74]{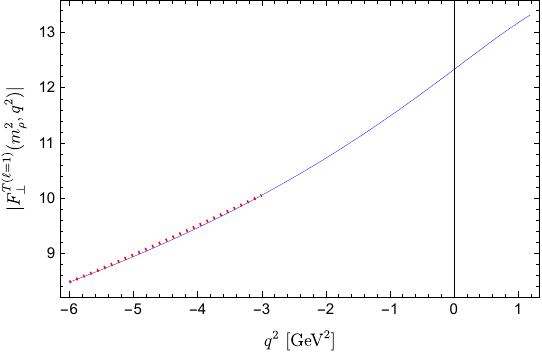}
\includegraphics[scale=0.74]{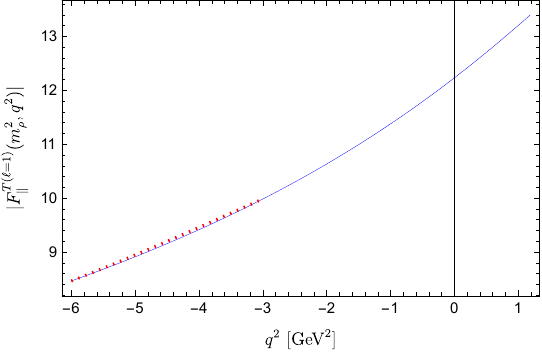}\\[1mm]
\includegraphics[scale=0.74]{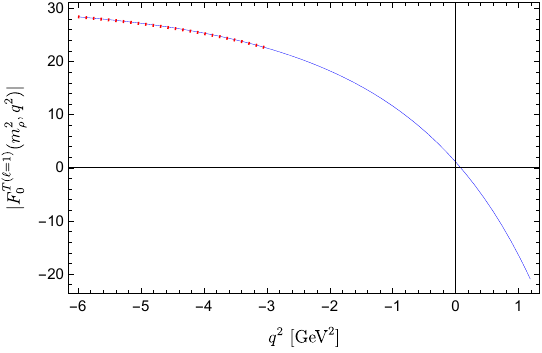}
\end{center}
\caption{  
The same as in Fig.~\ref{fig:FPwavVA} for the $P$-wave 
$D^0\to \pi^+\pi^-$
form factors of the tensor 
and pseudotensor currents. 
}
\label{fig:FPwavT}
\end{figure}
\begin{equation}
 z(q^2,t_+)=\frac{\sqrt{t_+-q^2}-\sqrt{t_+-t_0}}{\sqrt{t_+-q^2}+\sqrt{t_+-t_0}},
 \label{eq:z}
\end{equation}
where $t_{+}$ is the lowest threshold in the channel of that variable. 
For simplicity, we put the arbitrary parameter $t_0< t_+$ to zero.
We use the BCL version \cite{Bourrely:2008za}
of $z$-expansion, in the same form as in \cite{Khodjamirian:2009ys}, where it was applied to LCSRs 
for the $D\to\pi$ form factors, which have 
similar analytical properties in the channel of the $q^2$-variable.

At $t_+=(m_D+m_\pi)^2$ , the interval  (\ref{eq:region}) used for LCSRs is mapped via (\ref{eq:z}) onto
the interval $0.22>z>0.14$, whereas the whole physical timelike region (\ref{eq:q2reg})
is mapped 
onto $0 \geq z\geq -0.24$. At the second possible value 
of the threshold, $t_+=(m_D+2m_\pi)^2$, both z-intervals
become slightly narrower.
The smallness of $z$-variable in
both spacelike and  timelike regions allows us to retain two powers of the power expansion in $z$ around $z=0$, so that the form factors acquire  the following 
generic expression: 
\ba
{\cal F} (k^2,q^2) &=& \frac{{\cal F} (k^2,0)}{1-q^2/m_{D_{\cal F}}^2}
\Bigg(1+\beta^{\cal F}(k^2)\zeta^{\cal F}(q^2)
\label{eq:BCLFz}\Bigg)\,, 
\ea
where we introduce a short-hand notation 
$$
\zeta^{\cal F}(q^2)=z(q^2,t_+^{\cal F})-z(0,t_+^{\cal F})
\nonumber\\
+\frac12\bigg[z(q^2,t_+^{\cal F})^2-
z(0,t_+^{\cal F})^2\bigg]\,.
$$
The parameter $m_{D_{\cal F}}$ determining the pole location in (\ref{eq:BCLFz})\,,
is equal to the mass of the lowest near-threshold charmed meson  with the same quantum numbers as  the $c\to u$ current, associated with the form factor ${\cal F}$. The mesons and thresholds for all form factors  are given in Table~\ref{tab:FFpole}.
The $q^2$-shape of each form factor
${\cal F}$, apart from the pole term,
is determined by a single  parameter $\beta^{\cal F}(k^2)$ depending on the dipion
invariant mass.
\begin{table}[H]
 \begin{center}
 \begin{tabular}{|c||c|c|}
 \hline
 &&\\[-4mm]
${\cal F}$&$D_{\cal F}$& $t_+^{\cal F}$\\[2mm]
 \hline
 &&\\[-4mm]
 $F_t^{(\ell=0,1)}$ & $D^0$ & $(m_{D} + 2m_\pi)^2$\\[2mm]
   \hline
&&\\[-4mm]
 $F^{(\ell=1)}_\perp$,~$F^{T(\ell=1)}_\perp$ & $D^*(2007)^0$  &$(m_{D} + m_\pi)^2$\\[2mm]
   \hline
 &&\\[-4mm]
   $F_0^{(\ell=0,1)} $, $F^{(\ell=1)}_\parallel$,
   $F^{T(\ell=0,1)}_0$ , $F^{T(\ell=1)}_\parallel$
   & $D_1(2420)$& $(m_{D} + 2m_\pi)^2$\\[2mm]
\hline
\end{tabular}
 \caption{ The lowest poles and thresholds 
entering  the $z$-expansion  (\ref{eq:BCLFzabs})  for different $D^0\to \pi^+\pi^-$ form factors.}
 \label{tab:FFpole}
 \end{center}
 \end{table}

\begin{figure}[t]
\begin{center}
\includegraphics[scale=0.74]{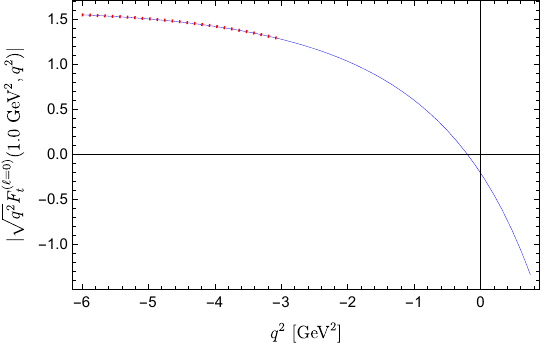}
\includegraphics[scale=0.74]{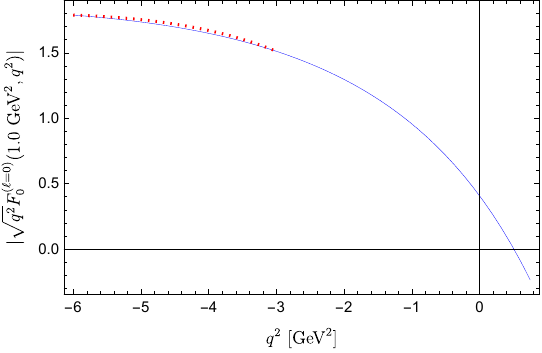}\\
\includegraphics[scale=0.74]{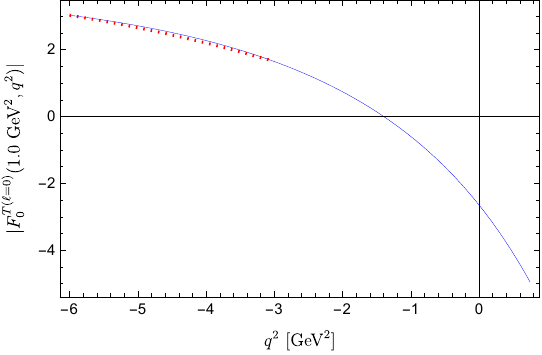}
\end{center}
\caption{  
The $S$-wave $D^0\to \pi^+\pi^-$ form factors at $k^2=1.0$ GeV$^2$ of the axial (upper panel) and pseudotensor (lower panel)
currents. 
}
\label{fig:FSwav}
\end{figure}

 Furthermore, we can use the property of the 
 LCSR form factors expressed in (\ref{eq:absform}), and telling  us that both sides 
 of (\ref{eq:BCLFz}) have equal complex phases which we simply  cancel, obtaining a
 $z$-expansion for the absolute value of the form factor:
\ba
|{\cal F} (k^2,q^2)| &=& \frac{|{\cal F} (k^2,0)|}{1-q^2/m_{D_{\cal F}}^2}
\Bigg(1+\beta^{\cal F}(k^2)\zeta^{\cal F}(q^2)\Bigg)\,,
~~q^2<(m_D-2m_\pi)^2\,,
\label{eq:BCLFzabs} 
\ea
 where the slope parameter $\beta^{\cal F}(k^2)$ is real-valued.
 
 We calculate both 
$|{\cal F}(k^2,0)|$  and $\beta^{\cal F}(k^2)$ at given $k^2$,  solving the system of 
two linear equations for these quantities 
following  from (\ref{eq:BCLFzabs}) at two different values of $q^2<0$, for which we take the boundaries of the interval (\ref{eq:region}). The result, using a short-hand notation 
\be
\widetilde{\cal F}(k^2,q^2,m_{D_{\cal F}}^2)\equiv {\cal F}(k^2\!,q^2)\Big(1-q^2/m_{D_{\cal F}}^2\Big)\,,
\ee
can be written as: 
\ba
&&{\cal F}(k^2,0)=\frac{1}{\zeta^{\cal F}\big(q^2_{0}\big)-\zeta^{\cal F}\big(q^2_{1}\big)}
\bigg[ \widetilde{\cal F}(k^2\!,q^2_{1},m_{D_{\cal F}}^2)\zeta^{\cal F}\big(q^2_0)
-  \widetilde{\cal F}(k^2\!,q^2_{0},m_{D_{\cal F}}^2)\zeta^{\cal F}\big(q^2_1)
\bigg]\,,
\nonumber\\
&&\beta^{\cal F}(k^2)=\frac{ \widetilde{\cal F}(k^2\!,q^2_{0},m_{D_{\cal F}}^2)-
\widetilde{\cal F}(k^2\!,q^2_{1},m_{D_{\cal F}}^2)}{\bigg[ \widetilde{\cal F}(k^2\!,q^2_{1},m_{D_{\cal F}}^2)\zeta^{\cal F}\big(q^2_0)
-  \widetilde{\cal F}(k^2\!,q^2_{0},m_{D_{\cal F}}^2)\zeta^{\cal F}\big(q^2_1)
\bigg]}\,.
\nonumber\\
\label{eq:Ftilbetaequ}
\ea
As a cross-check, we also performed 
a least-square fit of  (\ref{eq:BCLFzabs}) with respect to 
$|{\cal F}(k^2,0)|$ and $\beta^{\cal F}(k^2,0)$
in the same interval of $q^2<0$, and found that 
the results are close to the ones in (\ref{eq:Ftilbetaequ}), mainly due to a smooth 
behavior of the form factors at large spacelike $q^2$.
Finally, substituting the results 
of (\ref{eq:Ftilbetaequ})  into (\ref{eq:BCLFzabs}), we use the $z$-expansion to extrapolate 
all $D^0\to \pi^+\pi^-$ form factors to the region 
(\ref{eq:q2reg}). 

Our results for the absolute values of the $P$-wave ($S$-wave) form factors
at the central values of all input parameters
are plotted 
in Figs.~\ref{fig:FPwavVA}, \ref{fig:FPwavT} (Fig.~\ref{fig:FSwav}).
In Table~\ref{tab:FFPwz} (Table ~\ref{tab:FFSwz})
we also present  the mean absolute values 
and standard deviations of all seven $P$-wave (three $S$-wave) form factors at the boundaries of the 
physical $q^2$-region  and at $k^2=m_\rho^2$ ($k^2=1.0$ GeV$^2$) 
\footnote{ The values of 
$\sqrt{q^2}F_{t,0}^{(\ell)}(k^2,0)$ 
are understood as $\lim_{q^2\to 0}\sqrt{q^2}F_{t,0}^{(\ell)}(k^2,q^2)$, 
following the same 
normalization as in \cite{ Faller:2013dwa, Cheng:2017sfk}.}.
Errors shown in these Tables
take into account only the -- treated as uncorrelated --
parametric uncertainties of the four LCSR parameters. 
as explained in the previous section.
{\small
\begin{table}[H]
\centering 
\begin{tabular}{|c||c|c|}
\hline 
&&\\[-2.5mm]
${\cal F}$ & 
$|{\cal F}(m_\rho^2,0)|$  &
 $|{\cal F}(m_\rho^2,q^2_{max})|$\\
&&\\[-1.5mm]
\hline
&&\\[-2.5mm]
$F^{(\ell=1)}_\perp$ &
$ 10.39\,\pm 0.46 $ &
$ 11.34\,\pm 0.65$\\  
&&\\[-2.5mm]
\hline
&&\\[-2.5mm]
$ \!\sqrt{q^2} F^{(\ell=1)}_t$ [GeV]&
$ 24.71\,\pm 1.16$   & 
 $ 29.25\,\pm 1.39$  \\
&&\\[-2.5mm]
\hline
&&\\[-2.5mm]
$ F^{(\ell=1)}_\parallel$ & 
$ 11.96 \,\pm 0.49  $ &
$  13.61\pm 0.49$
\\
&&\\[-2.5mm]
\hline
&&\\[-2.5mm]
$ \sqrt{q^2}F^{(\ell=1)}_0 $ [GeV] & 
$ 30.68~\pm 1.33 $  &
$ 31.27~\pm 1.44 $ 
\\
&&\\[-2.5mm]
\hline
&&\\[-2.5mm]
$ F^{T(\ell=1)}_\perp$ [GeV]   &
$ 12.19~\pm 0.43 $ &
$ 13.31~\pm 0.56$ 
\\
&&\\[-2.5mm]
\hline
&&\\[-2.5mm]
$ F^{T(\ell=1)}_\parallel$ [GeV] &
$ 12.30~\pm 0.56$  &
 $ 13.64~\pm 0.60 $ 
\\
&&\\[-2.5mm]
\hline
&&\\[-2.5mm]
$ F^{T(\ell=1)}_0$ [GeV]& 
$ 1.20 \pm 0.57 $ & 
$ -22.11 \pm 2.52 $ \\[2mm]
\hline
\end{tabular}
\caption{ Absolute values of the  
$P$-wave $D^0\to \pi^+\pi^-$ form factors at $k^2=m_\rho^2$, 
$q^2=0$, 
and at $q_{max}^2=(m_D-m_\rho)^2$,
obtained from the $z$-expansion of the LCSR results.
Shown are the mean values and standard deviations.
}
\label{tab:FFPwz}
\end{table}
}

{\small
\begin{table}[H]
\centering 
\begin{tabular}{|c||c|c|}
\hline 
&&\\[-2.5mm]
${\cal F}$ 
&$|{\cal F}(1.0~\mbox{GeV}^2,0)|$
 & $|{\cal F}(1.0~\mbox{GeV}^2,q^2_{max})|$\\
&&\\[-2.5mm]
\hline
&&\\[-2.5mm]
$ \sqrt{q^2} F^{(\ell=0)}_t$ [\mbox{GeV}]
&
$ -0.30 \pm 0.20 $
&$-1.43 \pm 0.30 $ 
 \\
&&\\[-2.5mm]
\hline
&&\\[-2.5mm]
$ \sqrt{q^2}F^{(\ell=0)}_0$ [\mbox{GeV}]
&$  0.30 \pm 0.18   $ &
$ 0.39~\pm 0.24 $ \\
&&\\[-2.5mm]
\hline
&&\\[-2.5mm]
$ F^{T(\ell=0)}_0$ [\mbox{GeV}] 
&$  -2.88 \pm 0.37  $ &
$ -5.31\pm  0.55  $ \\
\hline
\end{tabular}
\caption{  The same as in Table \ref{tab:FFPwz} 
for the $S$-wave form factors at 
$k^2=1.0$ GeV$^2$, $q^2=0$  and $q^2_{max}=(m_D-1.0~\mbox{GeV})^2$.}
 \label{tab:FFSwz}
\end{table}
}

In Fig.~\ref{fig:Fperp} we demonstrate, as a typical example, our result for the absolute value of the $P$-wave form factor $F_\perp^{(\ell=1)}(k^2,q^2=0)$  plotted as a function of the dipion mass squared. It is  dominant in the region around $\rho$ resonance, as expected  from the behaviour of the underlying coefficient function $B^\perp_{01(I=1)}(k^2)$ determined by the pion e.m. form factor. Other $P$-wave form factors have
a very similar dependence on  $k^2$, hence we do not display them.
Quite a different behaviour is revealed by  the $S$-wave form factors, which are determined from LCSRs with the coefficient
function $B^\parallel_{10(I=0)}(k^2)$.
One of them,  $\sqrt{q^2}F^{(\ell=0)}_0(k^2,q^2=0)$ is plotted in  Fig.~\ref{fig:Ftel0}.

\begin{figure}[t]
\begin{center}
\includegraphics[scale=0.95]{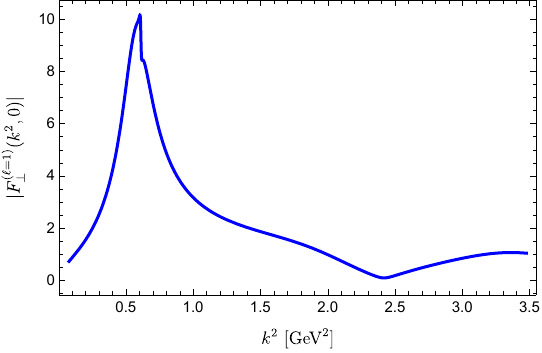}
\end{center}
\caption{The absolute value of the $D^0\to \pi^+\pi^-$  $P$-wave form factor $F^{(\ell=1)}_\perp(k^2,q^2=0)$ 
obtained via $z$-expansion of LCSR (\ref{eq:FperpPw}) 
at central values of the
input.}
\label{fig:Fperp}
\end{figure}
\begin{figure}[H]
\begin{center}
\includegraphics[scale=0.95]{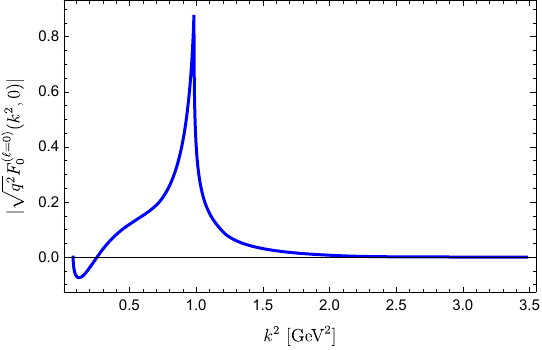}
\end{center}
\caption{The same as in Fig.~\ref{fig:Fperp} for the $D^0\to \pi^+\pi^-$  $S$-wave form factor $\sqrt{q^2}F^{(\ell=0)}_0(k^2,q^2=0)$.
}
\label{fig:Ftel0}
\end{figure}

\subsection{Branching ratios  of $D^0\to \pi^+\pi^- {\cal I}$ decays  }
\begin{figure}[h]
\begin{center}
\includegraphics[scale=0.8]{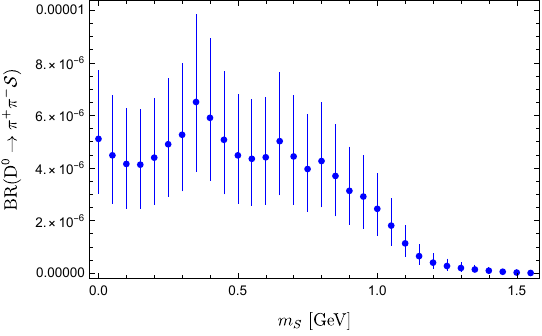}\\
\end{center}
\caption{ Branching ratio  of the $D^0\to\pi^+\pi^-{\cal S}$ decay, where the invisible spin-zero particle 
${\cal S}$ interacts with the pseudoscalar $c\to u$ current. Plotted is the dependence on $m_{\cal S}$, and the points correspond to the central input.
}
\label{fig:BRD2piSmS}
\end{figure}
\begin{figure}[hbt!]
\begin{center}
\includegraphics[scale=0.8]{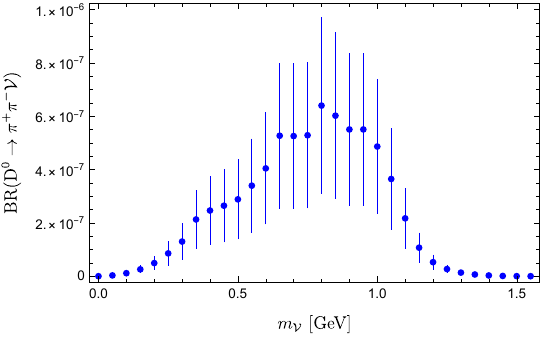}\\
\includegraphics[scale=0.8]{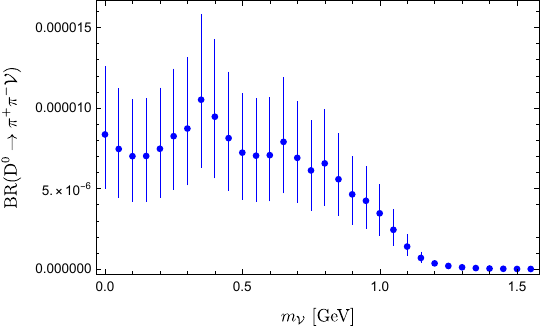}
\end{center}
\caption{ The same as in Fig.~\ref{fig:BRD2piSmS} for the $D^0\to\pi^+\pi^-{\cal V}$ decay, in which the invisible spin-one particle ${\cal V}$
interacts with the vector (upper panel) or axial (lower panel) $c\to u$ current.
}
\label{fig:BRD2piVmV}
\end{figure}
Having at hand all relevant $S$- and $P$-wave form factors, we  use them to calculate branching ratios of the $D^0\to\pi^+\pi^-{\cal I}$ decays. We start from $D^0\to \pi^+\pi^- \nu\bar{\nu}$,
which is the only SM decay considered in this paper. 
Note that the formula (\ref{eq:dBRdkdq}) for the branching ratio of this decay contains a combination of four different  
$D^0\to \pi^+\pi^-$ form factors.
Performing  double integration over the physical
region of $k^2$ and $q^2$, we obtain
\be
BR(D^0\to \pi^+\pi^- \nu\bar{\nu})= \left(1.8^{+0.9}_{-0.7}\right)\times 10^{-18}\,. 
\label{eq:2pi2nu}
\ee
As expected, this branching ratio
is too small for an experimental measurement.
In addition, we investigated the mechanism 
providing the $D^0\to \pi^+\pi^- \nu\bar{\nu}$ decay
via an intermediate, slightly
virtual $\tau$-lepton and found that it has an almost order of magnitude larger branching ratio:
\be
BR\left(
\begin{array}{lll}
\!D^0(p)\to \pi^-(k_2)&\!\!\tau^+&\!\!\nu_\tau(q_1)\\
& \!\hookrightarrow & \pi^+(k_1)\overline{\nu}_\tau(q_2)
\end{array}\right)= (1.3 \pm 0.1) \times 10^{-17}\,.
\label{eq:BRtau}
\ee
In App.~\ref{app:viatau}, a detailed description of obtaining 
this estimate is presented.

Moreover, as already mentioned in Section~\ref{ssect:SMint}, there are also  long-distance contributions to the $D^0\to \pi^+\pi^- \nu\bar{\nu}$ decay, emerging as a combination of 
a weak transition  and neutrino pair  emission
via $Z$-boson. Based on the estimates \cite{Burdman:2001tf}  of 
this mechanism for a simpler decay $D\to \pi \nu \bar{\nu}$, we can expect the branching ratio of $D^0\to \pi^+\pi^- \nu\bar{\nu}$ to be up to two orders of magnitude larger than the  one in (\ref{eq:2pi2nu}). But even in that case,
this decay remains  extremely rare, paving the way for efficient null tests
\footnote{ A discussion of possible BSM interactions of 
massless neutrinos with $c$ and $u$ quarks  remains out of our scope, and can be found in a recent comprehensive analysis in \cite{DiCanto:2025fpk,Hiller:2025zgr}.}.
\begin{figure}[t!]
\begin{center}
\includegraphics[scale=0.8]{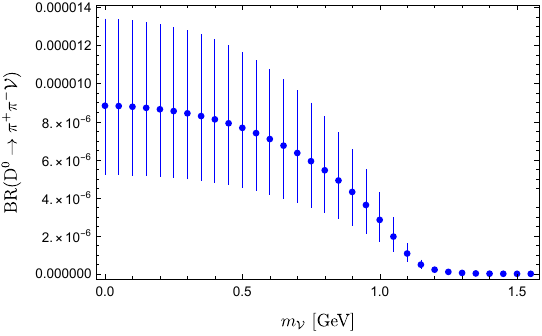}
\includegraphics[scale=0.8]{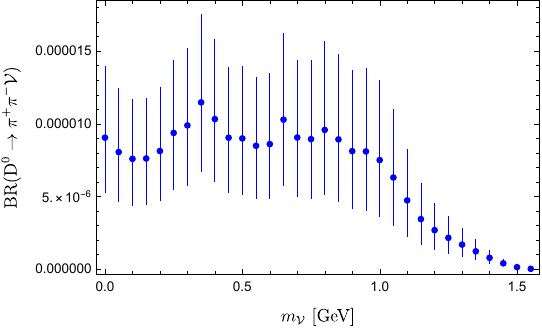}
\end{center}
\caption{ The same as in Fig.~\ref{fig:BRD2piVmV} 
for the derivative interaction of invisible $\V$ 
with the tensor (upper panel)  or pseudotensor (lower panel) $c\to u$ current.}
\label{fig:BRD2piDVmV}
\end{figure}

Turning to the decays into BSM 
invisible particles, we use our $D^0\to \pi^+\pi^-$ form factors 
in the formulas given in Section~\ref{sect:amplw} and,
integrating over $k^2$, obtain branching ratios 
depending  on the mass $m_{\cal I}$. 
Our prediction for  $D^0\to\pi^+\pi^-{\cal S}$
in the model of spin-zero invisible particle ${\cal S}$,
coupled to the pseudoscalar $c\to u$ current, 
is plotted in Fig.~\ref{fig:BRD2piSmS}
as  a function of the mass $m_{\cal S}$. Branching ratios of
the decay $D^0\to\pi^+\pi^-{\cal V}$ for all  four different versions of the coupling
with the $c\to u$ currents (a direct coupling with the vector and  axial currents,
a derivative coupling with 
the tensor  and pseudotensor currents) 
are displayed in Figs \ref{fig:BRD2piVmV},\ref{fig:BRD2piDVmV}.

For the model  of  light dark fermions, we obtain 
the differential branching ratio of 
$D^0\to\pi^+\pi^-\chi\bar{\chi}$  as a function 
of the invariant mass squared $q^2$. For illustration, this distribution is plotted
in Fig.~\ref{fig:BRD2piDVmV} at $m_\chi=200$ MeV, a mass value which is close 
to the lower limit of the allowed interval discussed in Sect.~\ref{sect:chimod}.  Integrating over $q^2$, we obtain 
the total branching ratio of this decay. The results,  
at three different values of the mass $m_\chi$,
are presented  in Table~\ref{tabBRtot}.

Comparing with each other our results for the models
with the invisible scalar (${\cal S}$) and vector (${\cal V}$) bosons, we see that the values of branching ratios -- all within the range $10^{-6}-10^{-5}$ -- markedly depend  on the model, even though, according to our choice in (\ref{eq:Ceff}), we use the same
effective coupling for all these models. One of the reasons is that 
  each model is associated with different form factors.
The dependence of $BR(D^0\to \pi^+\pi^-{\cal I})$ on the mass $m_{\cal I}$ is also partially determined by the $q^2$ dependence of the form factors,  
but kinematical factors play a larger role here. Altogether,
relatively large branching ratios are obtained  at  $m_{\cal I}\lesssim $ 1 GeV, including the massless case.
The only exclusion is the model of direct coupling of ${\cal V}$, where  -- due to the mass factor in the amplitide -- the branching fraction vanishes at $m_{\cal V}=0$.

For the model of dark fermions, the effective coupling equal to the upper limit
(\ref{eq:CRR}) yields a comparatively  large branching ratio
of the $D^0\to\pi^+\pi^-\chi\bar{\chi}$ decay, reaching  the level of several units times $10^{-5}$, but only  if the mass $m_\chi$ is small.  The reason is that
the $D^0\to \chi\bar{\chi}$ decay which provides the existing bound  
has a proportional to $m_\chi$ (i.e. chirally suppressed) amplitude, whereas the decay
amplitude into dipion and $\chi\bar{\chi}$ has no chiral suppression.

\begin{table}[t!]
\centering 
\begin{tabular}{|c||c|}
\hline 
&\\[-2.5mm]
$m_\chi$ [MeV]& $BR(D^0\to\pi^+\pi^-\chi \bar{\chi})$\\
&\\[-2.5mm]
\hline
&\\[-2.5mm]
200  &  $(2.80^{+1.4}_{-0.9} )\times 10^{-5}$\\
&\\[-2.5mm]
\hline
&\\[-2.5mm]
400  &  $(2.34^{+1.3}_{-1.0}  ) \times 10^{-6} $  \\
&\\[-2.5mm]
\hline
&\\[-2.5mm]
600  &  $(3.45^{+3.53}_{-2.07} )\times10^{-8} $  \\
&\\[-1.5mm]
\hline
\end{tabular}
\caption{Total branching ratios of $D^0$ decay in the model of dark
fermions with various masses.}
\label{tabBRtot}
\end{table}

\begin{figure}[hbt!]
\begin{center}
\includegraphics[scale=0.8]{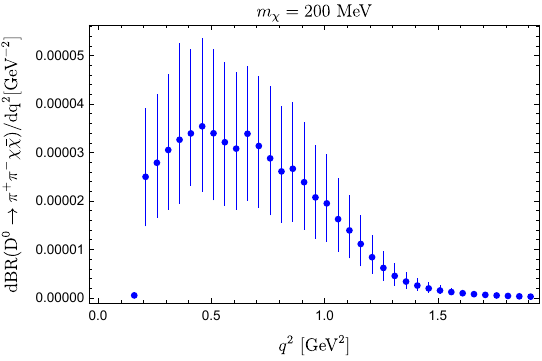}
\end{center}
\caption{ The differential branching ratio of 
$D^0\to \pi^+\pi^-\chi\bar{\chi}$ decay  as a function 
of the invariant mass squared of the dark fermion-antifermion pair,
at $m_\chi=200$ MeV.}
\label{fig:BRD2pi2chi}
\end{figure}

\section{Perspectives for $D^0\to \pi^+\pi^-{\cal I}$ at Belle II}
\label{sect:belleII}
To search for $D^0 \to \pi^+\pi^- {\cal I}$  at the Belle II detector, we suggest to use production processes and tagging techniques similar to those in the previous Belle search \cite{Belle:2016qek} for the decay $D^0 \to {\cal I}$, 
in which the entire  energy of $D^0$ is missing.
\begin{figure}
\begin{center}
\includegraphics[scale=0.95]{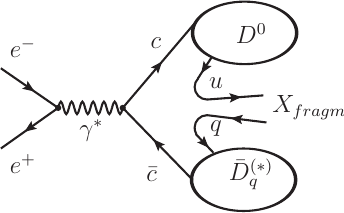}~~
\end{center}
\caption{$e^+e^-$-production of $\bar{c}c$ pair evolving into $D^0$ (signal), $\bar{D}^{(*)}_q$ (tagged) and 
accompanying hadronic fragmentation state $X_{f}$.}
\label{fig:diagDDX}
\end{figure}
We conisder the processes
\be
\begin{array}{ll}
e^+e^-\to c\,\bar{c}\to& D^0 \bar{D}^{(*)}X_{fragm}\,,\\
 &\hookrightarrow  \pi^+\pi^-{\cal I}
\end{array}
\label{eq:process}
\ee
where a $c\bar{c}$ quark pair,  directly produced at the Belle II energy $\sqrt{s}=10.518 $ GeV, hadronizes into a $D^0\bar{D}^{(*)}$-meson pair 
accompanied by a certain  light-meson fragmentation state  denoted as $X_{fragm}$.  
In these processes, the produced $D^0$-meson decays
\footnote{ For definiteness, 
we consider $D^0$-meson as a default signal in (\ref{eq:process}).
It is implied that the charge-conjugated process
of (\ref{eq:process}) with the $\bar{D}^0$ decay has an equal amplitude
and doubles the number of events. $CP$-violation effects  in $D^0$ decays are assumed negligible.}
into a charged pion pair and an invisible  particle (or a pair of invisible particles) ${\cal I}$,  with the mass (or the invariant mass) equal to  $m_{\cal{I}}$, spanning from zero up to $m_D-2m_\pi$. The corresponding region of dipion invariant mass is shown in Fig.~\ref{fig:region}.  

The  tagged component of the final states in (\ref{eq:process})
consists of: (1) a pseudoscalar ($\bar{D}_q$) or vector ($\bar{D}^{*}_q$) charmed  meson ($q=u,d,s$), and (2) a fragmentation state  $X_{f}$.
A schematic quark  diagram of the production part of this process is depicted in Fig.~\ref{fig:diagDDX}).
The main difference from the search in \cite{Belle:2016qek} lies is in the conditions that should be imposed on the decay products of the signal $D^0$-meson. Here one has  to detect  a $\pi^+\pi^-$ pair
and veto  all other particles, searching for a missing energy-momentum as the main indicator of invisible particles. 

For the reconstruction of tagged $\bar{D}^0$, $D^- $ and $D^-_s$ mesons in (\ref{eq:process}), we adopt three Cabibbo-favoured decay modes for each meson. The selected modes   are listed in Table~\ref{tab:Dqdec2},
together with their branching ratios taken from \cite{PDG}. 
Note that these decay modes were also included in the signatures of tagged $D_q$ mesons  in \cite{Belle:2016qek}.
\begin{table}[h]
\begin{center}
\begin{tabular}{|c|c|l|l|l|}
\hline
&&&&\\[-3mm]
$q$ & $\bar{D}_q$  & decay mode & $BR$ (in \%)& $BR_{sum}(\bar{D}_q)$ (in \%) \\
\hline
&&&&\\[-3mm]
u &  $\bar{D}^0$& $K^+\pi^-$ & $3.936\pm 0.030$ &\\
  &             &$K^+\pi^-\pi^0$ &$14.4\pm 0.5$ & 
  $26.536\pm 0.520$\\
  &             &$K^+\pi^+\pi^-\pi^-$ & $8.20\pm 0.14 $&\\
  \hline 
&&&&\\[-3mm]
 $d$ &  $D^-$ & $K_S\,\pi^-$ &   $1.554\pm 0.033$ & \\
  &      &   $K^+\pi^-\pi^-$  &  $9.31\pm 0.20$ &
  $17.214\pm 0.218$
  \\
   &       & $K^+\pi^-\pi^- \pi^0$ & $ 6.35\pm 0.08$ &\\
   \hline 
&&&&\\[-3mm]
 $s$ &  $D^-_s$  & $K^- K_S$   & $1.500\pm 0.014$ &\\
 &  & $K^+K^-\pi^-$ &    $5.45\pm 0.08$  & $16.260\pm 0.216$ \\
&  & $K^+K^-\pi^-\pi^0$ &  $9.31\pm 0.20$ &\\
\hline
\hline
\end{tabular}
\end{center}
\caption{Selected weak decay channels of the tagged $\bar{D}_q$ meson.}
\label{tab:Dqdec2}
\end{table}
%
The sums of branching ratios $BR_{sum}(\bar{D}_q)$
over all three
chosen modes of the tagged  $\bar{D}_q$-mesons are shown in  the same Table, with the errors added in quadrature.

For the tagged charmed vector mesons we assume the reconstruction of all main
decay modes: $\bar{D}^{*0}\to \bar{D}^0\pi^0\,, \bar{D}^0\gamma$;~
$\bar{D}^{*-}\to \bar{D}^0\pi^-\!, D^-\pi^0$; $ D^{*-}_s\to D^-_s\gamma$.
Multiplying their branching ratios by  the above mentioned summed branching ratios of the $\bar{D}_q$ -mesons,  we obtain analogous characteristics 
for the $\bar{D}^*_q$ mesons:  
\ba
BR_{sum}(\bar{D}^{*0})&= &
\big[BR(\bar{D}^{*0}\to \bar{D}^0\pi^0)
+ BR(\bar{D}^{*0}\to \bar{D}^0\gamma)\big] BR_{sum}(\bar{D}^0)
\nonumber\\
&=& (26.5 \pm 0.62)\%\,,
\nonumber \\
BR_{sum}(\bar{D}^{*-})&=& BR(\bar{D}^{*-}\to \bar{D}^0\pi^-)
BR_{sum}(\bar{D}^0) 
\nonumber\\
&+&BR(\bar{D}^{*-}\to \bar{D}^-\pi^0)BR_{sum}(D^-) 
=(23.3 \pm 0.39)\%, 
\nonumber\\
BR_{sum}(D^{*-}_s)&=& \big[BR(D^{*-}_s \to D^{-}_s \gamma) +
BR(D^{*-}_s \to D^{-}_s \pi^0)\big] BR_{sum}(D^-_s) \\
&=& (15.2 \pm 0.23)\%.
\nonumber
\label{eq:BRtot2}
\ea
Furthermore, we select several  hadronic fragmentation states
$X_{f}$ in (\ref{eq:process}), consisting of up to three pions and/or kaons. 
The selected combinations of tagged final states are listed in Tables~\ref{tab:DXeps}, \ref{tab:DstarXeps}, for, respectively, pseudoscalar and vector charmed mesons.

Applying  PYTHIA-8 \cite{Sjostrand:2014zea, Bierlich:2022pfr}, we generated
$5.0\times 10^7$ events for each combination 
of $D^0$, $\bar{D}_q$ or $\bar{D}^*_q$ and $X_{f}$. We also 
used  the standard value of  
the total cross section at $\sqrt{s}=10.52$ GeV
(see e.g., \cite{Belle-II:2018jsg},  \cite{BaBar:2014omp})
:
$$\sigma(e^+e^-\to c\bar{c})=1.30\pm 0.10 ~{\rm nb}. $$ 
As a result, we 
obtain predictions for the partial cross sections
\be
\sigma(e^+e^-\to D^0\bar{D}^{(*)}_q X_{f})\equiv 
\sigma_{(\bar{D}^{(*)}_q,\, X_{f})}\,,
\label{eq:Xsect}
\ee
presented in the same Tables. 
Their quoted errors, all at the same level of $\pm 8\%$ stem mainly from the uncertainty  of the total  
cross section. 

To estimate  the expected total number of events for the  processes
(\ref{eq:process}) at Belle II, we also need the  reconstruction  
efficiency for each final state, consisting of the decay products of 
tagged $\bar{D}^{(*)}$, of light hadrons combined in $X_{fragm}$ and including the two charged pions from the $D^0$ decay.
To this end, we used available information on the 
particle identification (PID) and event reconstruction characteristics
of Belle II detector. More specifically, we used:
\begin{itemize}
\item the  particle identification average efficiency for charged tracks given in \cite{Belle-II:2025tpe}\,;
\item  the average reconstruction efficiency given in \cite{BelleIITrackingGroup:2020hpx} 
for charged and in \cite{Belle-II:2023cal, Grossman:2025uwz} for neutral particles\,;
\item
the average efficiency of the Full Event Interpretation (FEI) algorithm for the charmed-meson tag-side reconstruction (see \cite{Belle-II:2023vra})\,.

\end{itemize}
The resulting estimated values of efficiencies 
are presented in the fifth columns in tables \ref{tab:DXeps}, \ref{tab:DstarXeps}. 
\begin{table}[t]
\begin{center}
\begin{tabular}{|c|c|c|c|c|}
\hline
&&&&\\[-3mm]
 $q$ & $\bar{D}_q$  & $X_{f}$ &
 $\sigma[\bar{D}_q\,;X_{f}]$ (pb) & $\epsilon[\bar{D}_q\,;X_{f}]$ \\
 \hline
 &&&&\\[-3mm]
 $u$ & $\bar{D}^{0}$ & $\pi^0$ & 3.411 $\pm$ 0.273  & 0.19 $\pm$ 0.01 \\
    &                   & $\pi^+\pi^-$ & 5.437 $\pm$ 0.435  & 0.31 $\pm$ 0.02\\
    &                   & $K^+K^-$ & 1.402 $\pm$ 0.112  & 0.31 $\pm$ 0.02     \\
    &                    &  $\pi^+\pi^-\pi^0$& 3.618 $\pm$ 0.290 
     & 0.15 $\pm$ 0.01 \\
    \hline
 $d$ & $D^{-}$ & $\pi^+$ & 6.141 $\pm$ 0.491 & 0.35 $\pm$ 0.02 \\
    &                   & $\pi^+\pi^0$ & 5.989 $\pm$ 0.479  & 0.17 $\pm$ 0.01       \\
    &                    & $K^+\bar{K}^0$ &  1.401 $\pm$ 0.112  & 0.17 $\pm$ 0.01      \\
    &                    &  $\pi^+\pi^- \pi^+$& 2.046 $\pm$ 0.164  &  0.28 $\pm$ 0.02\\
    \hline
 $s$ & $D^{-}_s$ & $K^+$ & 1.712 $\pm$ 0.137   & 0.35 $\pm$ 0.02 \\
    &                    & $\pi^+K^0$ &  1.385 $\pm$ 0.111 & 0.17  $\pm$ 0.01     \\
    &                    &  $\pi^+\pi^-K^+$ & 0.425 $\pm$ 0.034  & 0.28 $\pm$ 0.02   \\
    \hline 
\hline 
\end{tabular}
\caption{The cross sections (\ref{eq:Xsect}) 
obtained with PYTHIA-8 
and corresponding 
estimated values of reconstruction efficiency for channels with  tagged $\bar{D}_q$ meson.}
\label{tab:DXeps}
\end{center}
\end{table}


\begin{table}[t]
\begin{center}
\begin{tabular}{|c|c|c|c|c|}
\hline
&&&&\\[-3mm]
 $q$ & $\bar{D}_q^{*}$  & $X_{f}$ &
 $\sigma[\bar{D}_q^*\,; X_{f}] $~(pb) & $\epsilon[\bar{D}_q^*\,; X_{f}]$ \\
 \hline
 &&&&\\[-3mm]
 $u$ & $\bar{D}^{*0}$ & $\pi^0$ &3.307 $\pm$ 0.265 & 0.19 $\pm$ 0.01 \\
    &                   & $\pi^+\pi^-$ & 5.210 $\pm$ 0.417 & 0.31 $\pm$ 0.02\\
    &                   & $K^+K^-$ & 1.296 $\pm$ 0.104 & 0.31 $\pm$ 0.02    \\
    &                    &  $\pi^+\pi^-\pi^0$& 3.174 $\pm$ 0.254 & 0.15 $\pm$ 0.01  \\
    \hline
 $d$ & $D^{*-}$ & $\pi^+$ & 5.916 $\pm$ 0.473 & 0.35 $\pm$ 0.02 \\
    &                   & $\pi^+\pi^0$ & 5.767 $\pm$ 0.462 & 0.17 $\pm$ 0.01       \\
    &                    & $K^+\bar{K}^0$ &  1.315 $\pm$ 0.105 & 0.17 $\pm$ 0.01     \\
    &                    &  $\pi^+\pi^- \pi^+$& 1.808 $\pm$ 0.145 &  0.28 $\pm$ 0.02\\
    \hline
 $s$ & $D^{*-}_s$ & $K^+$ & 1.643 $\pm$ 0.132 & 0.35 $\pm$ 0.02\\
    &                    & $\pi^+K^0$ &  1.288 $\pm$ 0.103 & 0.17 $\pm$ 0.01     \\
    &                    &  $\pi^+\pi^-K^+$ & 0.369 $\pm$ 0.030  & 0.28 $\pm$ 0.02  \\
    \hline 
\hline 
\end{tabular}
\caption{ The same as in Table (\ref{tab:DXeps}) for channels with  tagged $\bar{D}^*_q$ meson.
}
\label{tab:DstarXeps}
\end{center}
\end{table}
Finally, we denote by $N_{tot}$  the expected total number 
of all events of (\ref{eq:process}) containing a signal $D^0$ meson decaying to the two pions with a veto on other particles, combined 
with: (1) a tagged $\bar{D_q}$ or $\bar{D^*_q}$ meson, the latter decaying in one of the selected channels, and (2) one of the  fragmentation states
$X_{f}$. Altogether,
\ba
N_{tot}=\! 
\Bigg(\!
\sum_{\bar{D}_q} BR_{tot}(\bar{D}_q)
\!\!\left[\sum_{X_{f}}
\sigma(\bar{D}_q;X_{f})\,
\epsilon(\bar{D}_q\,;X_{f})\right]
+ \big\{\bar{D}_q\!\to \!\bar{D}_q^*\big\}
\!\Bigg)L_{int}\,,
\label{eq:ntotav}
\ea
where $L_{int}$ is the integrated luminosity. 

Here we adopt a benchmark value $L_{int}=1$ ab $^{-1}$ 
for the integrated luminosity of  $e^+e^-\to c\bar{c}$ events at Belle II.
Using the estimated values of 
cross sections and efficiencies from
Tables~(\ref{tab:DXeps}) and (\ref{tab:DstarXeps}), 
after summation, we obtain
\be
N_{tot}=(3.56\pm 0.23)\times10^6.
\ee

With this result, we are in a position to estimate the expected number $N_{exp}$
of detectable  $D^0\to \pi^+\pi^-{\cal I}$
decay events  at Belle II.
Employing theoretically predicted branching ratios of these decay 
modes, we obtain: 
\be
N_{exp}(D^0\to \pi^+\pi^-{\cal I})=BR(D^0\to \pi^+\pi^-{\cal I})N_{tot}\,.
\label{eq:Nobs}
\ee
For this estimate, we determine the maximal possible value of branching ratio
for each model of ${\cal I}$ and for each selected mass value $m_{\cal I}$. 
To this end, we  add 
to the central-input values of predicted branching ratios the estimated $1\sigma$ error. 
The results are  presented in Table~\ref{tab:BR_Nexp} and should be considered as our predictions for the 
current upper limit of  the $D^0\to \pi^+\pi^-{\cal I}$ decay probabilities.
The corresponding numbers of events obtained from (\ref{eq:Nobs}) are shown 
in the same Table. We see that all models of BSM invisibles 
except the one with the vector $c\to u$ current have good chances to be probed at Belle II.
\begin{table}[htb!]
{\small
\begin{center}
\begin{tabular}{|c|c|l|c|c|}
\hline
Model,(eq.) & coupling & $m_{\cal I}$[GeV] & 
$BR \times10 ^{6} $ &$N_{exp}/(1~\rm{ab}^{-1})$ \\ 
&&&&\\[-3mm]
\hline 
(\ref{eq:HS}) & $C^{(\s5)}_{cu}$ & $m_{\cal S}=0$  &
 $7.7$ & $27\pm 2$ \\
 & & $m_{\cal S}=0.5$ & 6.8& $24\pm 7$\\
 & & $m_{\cal S}=1.0$ & 3.8 &\\
&&&&\\[-3mm]
\hline 
(\ref{eq:L1}) & $C^{(\V)}_{cu}$ & $m_{\V}=0$  &
 $0$ & 0 \\
 & & $m_{\cal V}=0.5$ & 0.4 &$1\pm 0$\\
 & & $m_{\cal V}=1.0$ & 0.7 &$2\pm 0$\\
&&&&\\[-3mm]
\hline 
(\ref{eq:L1}) & $C^{(\V 5)}_{cu}$ & $m_{\V}=0$  &
 $12.6 $ & $45\pm 3$  \\
 & & $m_{\cal V}=0.5$ & 10.9 &$39\pm 2$\\
 & & $m_{\cal V}=1.0$ & 5.2 &$18\pm 1$\\
&&&&\\[-3mm]
\hline 
(\ref{eq:L1d}) & $C^{(\D)}_{cu}$ & $m_{\V}=0$ &
 13.4 & $48\pm 3$ \\
 & & $m_{\cal V}=0.5$ &11.6  &$41\pm 3$\\
 & & $m_{\cal V}=1.0$ & 4.3 & $15\pm 1$\\
&&&&\\[-3mm]
\hline 
(\ref{eq:L1d}) & $C^{(\D 5)}_{cu}$ & $m_{\V}=0$  &
 $13.9$ & $49\pm 3$ \\
 & & $m_{\cal V}=0.5$ & 13.9 &$49\pm 3$\\
 & & $m_{\cal V}=1.0$ & 13.0 &$46\pm 3$\\
&&&&\\[-3mm]
\hline 
\hline
(\ref{eq:Hchi}) & $C^{(RR)}_{cu}$ & 
$m_{\chi}=0.2$   &
 42.0 & $150\pm 10$ \\
&&&&\\[-3mm]
 &  & $m_{\chi}=0.4$  &
 3.64 & $13\pm 1$ \\
&&&&\\[-3mm]
 &  & $m_{\chi}=0.6$  &
 0.07 & 0 \\[1mm]
\hline 
\end{tabular}
\caption{ Maximal branching ratios of $D^0\to \pi^+\pi^-{\cal I}$ decays for different  models of invisible particles ${\cal I}$
at the selected values  of their masses.  In the last column 
the corresponding estimated numbers of events at Belle II are shown per  1 ab$^{-1}$ of
integrated luminosity.
}
\label{tab:BR_Nexp}
\end{center}
}
\end{table}

To express our results in a different way, we invert the equation 
(\ref{eq:Nobs})
and estimate the minimal branching ratio into invisibles 
accessible in the future measurements at Belle II, 
if more than ten events of $D^0\to \pi^+\pi^-$ plus missing energy are detected.
With the integrated luminosity equal to 1~$ab ^{-1}$, we obtain:  
$$BR(D^0\to \pi^+\pi^-{\cal I})\geq (2.81\pm 0.18)\times 10^{-6}\,,
$$
indicating  a rather wide gap between this lower bound and the upper bounds shown in Table~\ref{tab:BR_Nexp} for almost all models of invisible particles.

\section{Discussion}
\label{sect:concl}
In this paper, we investigated the decay channel
$D^0\to \pi^+\pi^-{\cal I}$, where ${\cal I}$ is 
a feebly interacting (invisible) particle or a pair of such particles,
produced in the $c\to u$ FCNC transition. 
Our main goal was to assess  the perspectives of Belle II to search for 
$D^0$ decays with more than one hadron in the final state, combined with a missing energy.

On the theory side, we considered several
generic BSM interactions of $c$ and $u$ quarks with a spin-zero
$({\cal I}\equiv {\cal S})$ or spin-one 
$({\cal I}\equiv {\cal V})$ invisible particle. In addition, we 
adopted a model of light dark fermions $({\cal I}\equiv \chi\bar{\chi})$. For completeness, we included in our analysis also the SM case,
with neutrino-antineutrino pair playing the role of invisible state
$({\cal I}\equiv \nu\bar{\nu})$.
Without going into inner details of 
BSM interactions, we assumed 
for the models with invisible bosons (fermions)
a benchmark value of the effective coupling 
given in (\ref{eq:Ceff}) (in (\ref{eq:CRR}))  which  satisfies the  upper limits from the previous searches for the charmed hadron decays with a missing energy.

We paid special attention at the hadronic input in the 
$D^0\to \pi^+\pi^-{\cal I}$ decays. It was reduced to a set
of $D^0\to \pi^+\pi^-$ form factors, which, in general, are considerably less studied
than the $D\to \pi $ form factors.
One  of the main results of this paper is a full set of 
the $S$- and $P$-wave  $D^0\to \pi^+\pi^-$  form factors, calculated with the QCD-based method of LCSRs with dipion DAs. This application  of LCSRs, previously
used for the heavy-meson transitions to the isospin-one and $P$-wave dipion state,
is extended to the transitions, where the final state of $\pi^+\pi^-$ has   isospin-zero and is in the $S$-wave.
We calculated the form factors  directly from LCSRs at spacelike values
of momentum transfer to the  $c\to u$ current and 
after that applied the standard $z$-expansion to continue the 
form factors into the physical timelike region. 

Our results for the form factors were used to calculate 
the branching ratios of $D^0\to \pi^+\pi^-{\cal I}$
decays in all adopted models of invisible particles.
We found that the values of branching ratios in the range $10^{-6}-10^{-5}$ are still allowed, depending on the model and on the mass of the invisible particles. In addition,
we confirmed that the SM version of this decay, with ${\cal I}$ being a neutrino-antineutrino  pair, has a vanishingly small probability, also including a long-distance mechanism
with an intermediate $\tau$-lepton.  

Our results on the form factors can be used in 
other, more BSM-oriented theoretical studies of $c\to u $ transitions.
E.g.,  in \cite{Hiller:2025zgr,DiCanto:2025fpk}, 
the $D$-meson decays into dipion and invisibles were also considered. 
However, only some of the $D\to \pi\pi$ form factors taken from a  data-driven approach and semileptonic $D\to \pi\pi \ell\nu_{\ell}$ decays, were available there.

Our study can be extended to other similar decay modes, such as the kaon channel 
$D^0\to K^+K^- {\cal I}$. In fact, we noticed  that the $D^0\to K^+K^-$ form factors are equal  to the $D^0\to \pi^+\pi^-$ ones, due to the $U$-spin flavour symmetry. However, the $U$-spin relations for $D$-meson decays 
are usually strongly violated. Hence, in order to study the $D^0\to K^+K^- {\cal I}$ decays, it is advisable to use instead LCSRs with the $K^+K^-$ (dikaon) DAs,
which, in turn,  require a dedicated study.

The accuracy of the $D\to\pi\pi$ form factors obtained in this paper,
can be further improved. To advance beyond LO and beyond leading twist-two
approximation adopted here, one has, respectively, to compute perturbative gluon corrections to the OPE and to work out the   
twist 3,4  dipion DAs. Updated estimates of the Gegenbauer coefficient functions  are also desirable. One possibility for the latter  is to use the same LCSRs for the $D\to \pi\pi \ell\nu_{\ell}$
semileptonic decays  and to compare the sum rule predictions to the 
existing data on these decays \cite{RKAKGTX}. 
Angular distributions for the pions in the final state were not considered here, but are also interesting for a future exploration.

The second main  result of this paper is an estimate
of a number of events in a possible search for $D^0\to \pi^+\pi^-{\cal I}$
at Belle II. To this end, we selected a set of certain final states originating
from $e^+e^-\to c\bar{c}$. In these states 
the signal $D^0$, decaying into two pions plus missing energy, is accompanied by a fully tagged $\bar{D}^{(*)}$ meson and a combination of 
light hadrons. The
probabilities of these processes 
were estimated one by one, using PYTHIA 8  and taking into account the   detection efficiency at Belle II.

Our results for the branching ratios of 
$D^0\to \pi^+\pi^-{\cal I}$ decays
clearly indicate  that there is still a significant room 
between the 
theoretically estimated upper bounds and experimentally accessible 
lower bounds for many viable BSM scenarios in the charm sector. 
This finding strongly motivates to perform an actual search for these 
processes with Belle II data.

\section*{Acknowledgements}
This work is funded by the Higher Education and Science Committee of the Republic of Armenia Grant No. 23LCG-1C011. A.K. acknowledges  the travel support for his
visits to AANL. The research of A.K. was supported by the
Deutsche Forschungsgemeinschaft
(DFG, German Research Foundation) Grant No.396021762-TRR 257 and under Germany’s Excellence Strategy – EXC 3107 – Project-ID 533766364.

\appendix
\numberwithin{equation}{section}

\section{Formulas for 4-particle phase space}
\label{app:PS}
Here we collect useful formulas for 
 kinematical variables and phase space 
of the four-particle decay 
$D^0(p)\to \pi^+(k_1)\pi^-(k_2) \ell(q_1)
\bar{\ell}(q_2)$, where the nomenclature of 
four-momenta is shown in parentheses,
such that $p=k_1+k_2+q_1+q_2$ and $p^2=m_D^2$, $k_1^2=k_2^2=m_\pi^2$.
The mass $m_{\ell}$ of the neutral lepton $l$ and antilepton $\bar{\ell}$ 
is in general nonvanishing, hence, $q_{1}^2=q_{2}^2=m_\ell^2$.
This is the case of  
the decay $D^0\to \pi^+\pi^-\chi \bar{\chi}$, where $\ell$
is replaced by a dark fermion $\chi$ with the mass $m_\ell=m_\chi$. 
In the case of neutrino pair  the mass $m_\ell=m_\nu$ 
vanishes.

To handle kinematics, 
it is convenient to introduce  the  sums and differences of the pion and lepton momenta:
$$k =k_1+k_2, ~\bar{k} =k_1-k_2, ~~ q=q_1+q_2, ~~\bar{q}=q_1 -q_2,  $$
so that :
\be 
k_1=\frac{k+\bar{k}}2,~~k_2=\frac{k-\bar{k}}2,~~ q_1=\frac{q+\bar{q}}2,~~
q_2=\frac{q-\bar{q}}2\,.
\label{eq:combi}
\ee

The standard set of  
five variables determining the four-particle phase space
\footnote{These variables were originally used in  the analysis \cite{Pais:1968zza}
of a kinematically similar $K_{e4}$ decay.}
includes: the  two invariant mass squared $k^2$ and $q^2$ and  the three angular variables defined in the following way.  We choose the line of flight of the $\pi^+\pi^-$ system 
in the $D^0$-meson rest frame as a $z$-axis and denote as  
$\theta_\pi$ the polar angle of the $\pi^+ $ in the 
$\pi^+\pi^-$ c.m. frame
with respect to this axis. Similarly, 
$\theta_{\ell}$ is  the polar angle of the $\ell$ in the $\ell\bar{\ell}$ 
rest frame with respect to the line of flight of this pair in the rest frame of $D$. Finally, $\phi$ is the  angle between the planes formed by these two frames. 

The following equations relate scalar products of the four-momenta 
$k,\bar{k},q,\bar{q}$ with the variables $k^2$, $q^2$, $\theta_\pi,\theta_\nu,\phi$\,:
\ba
&& \bar{k}^2=-\beta_\pi^2\,k^2, ~~k\cdot \bar{k}=q\cdot \bar{q}=0, ~~\bar{q}^{\,2}=-\beta^2_\ell q^2\,,
\nonumber\\
&& (q\cdot k)=\frac{1}{2}(m_D^2-k^2-q^2)\,,
\nonumber\\
&&(q \cdot\bar{k})=\frac{\beta_\pi}2\,\sqrt{\lambda_D}\cos\theta_\pi, ~~
(k \cdot\bar{q})=\frac{\beta_{\ell}}2\sqrt{\lambda_D}\cos\theta_\nu,
\nonumber\\
&&\bar{k}\cdot \bar{q}=\frac{\beta_\pi\beta_{\ell}}{2}\bigg[(m_D^2\!-\!k^2\!-\!q^2)\cos\theta_\pi\!\cos\theta_\ell\!-\!2\sqrt{k^2 q^2}\sin\theta_\pi\!\sin\theta_\ell\cos\phi\bigg],
\nonumber\\
&&\varepsilon_{\mu\nu\rho\sigma}k_1^\mu k_2^\nu q_1^\rho q_2^\sigma=
\frac14 \varepsilon_{\mu\nu\rho\sigma}k^\mu \bar{k}^\nu q^\rho \bar{q}^\sigma=\frac{\sqrt{\lambda_D}\sqrt{k^2q^2}}{8}\beta_\pi\beta_\ell
\sin\theta_\pi \sin\theta_\ell \sin\phi\,, \nonumber\\
\label{eq:4-kinematics}
\ea
where we use the same notation as in the rest of the paper:
$$\lambda_D=\lambda(m_D^2,k^2,q^2),~~\beta_\pi=\sqrt{1-4m_\pi^2/k^2}.~~~\beta_\ell=\sqrt{1-4m_\ell^2/q^2}\,.$$

The  formula
for the differential branching ratio   reads  
\be
\frac1{\tau_{D^0}}dBR\big(D^0\to \pi^+\pi^-\ell\,\bar{\ell}\big)=\frac{\overline{|{\cal A}|^2}}{2m_D}
\frac{\sqrt{\lambda_D}\beta_\pi\beta_\ell}{2^{14}\pi^6 m_D^2}dk^2dq^2 d\!\cos\theta_\pi\, d\!\cos\theta_\ell \,d\phi\,,
\label{eq:width}
\ee
where  $\overline{|{\cal A}|^2}$ is  the decay amplitude squared and summed over polarizations of leptons.
The total width is obtained using
the folllowing limits of integration:
\ba 
&&0\leq \phi \leq 2\pi\,,~~
-1 \leq \cos \theta_{\pi,\ell} \leq 1\,, \nonumber\\ 
&&~~4m_\pi^2\leq k^2<(m_{D^0}-\sqrt{q^2})^2,~~~
4m_\ell^2\leq q^2<(m_{D^0}-2m_\pi)^2\,.
\label{eq:limits}
\ea

\section{$D^0\to \pi^+\pi^-$ form factors}
\label{app:FFs}
Here we present the decompositions of the  $D^0\to \pi^+\pi^-$ hadronic matrix element into form factors for various spin-parities of the $c\to u$ current. For the vector current one has  a single 
possible Lorentz structure, hence there is a single 
form factor:
\footnote{we use the same phase convention as in \cite{Hambrock:2015aor}. }
:
\begin{equation}
    \langle \pi^+(k_1) \pi^-(k_2)|\bar{u}\gamma_\mu c|D^0(p)\rangle
    = \, \frac{2}{\sqrt{k^2}\sqrt{\lambda_D}} 
    \varepsilon_{\mu\nu\alpha\beta} q^\nu k^\alpha \bar{k}^\beta
    \,F_\perp\,.
    \label{eq:vectFF}
\end{equation}
We use  the same momentum assignment as throughout this paper, such that  $k=k_1+k_2$ 
($\bar{k}=k_1-k_2$)
is the sum
(difference) of the on-shell pion momenta, $k_{1,2}^2=m_\pi^2$,
and $\lambda_D= \lambda(m_D^2,k^2,q^2)$. The momentum conservation yields $p=q+k$,  where 
$q$ is the four-momentum transfer to the current.

The matrix element of the axial $c\to u$ current 
contains three independent form factors

\begin{eqnarray}
   && -i\langle \pi^+(k_1) \pi^-(k_2)|\bar{u}\gamma_\mu \gamma_5 c|D^0(p)\rangle= \, \frac{q_\mu}{\sqrt{q^2}}\, F_t
   + \, \frac{2\sqrt{q^2}}{\sqrt{\lambda_D}}\Big(k_\mu-\frac{(q\cdot k)}{q^2}q_\mu\Big)F_0 \nonumber\\
   && +\, \frac{1}{\sqrt{k^2}} 
    \Big( \bar{k}_\mu-\frac{4(q\cdot k)(q\cdot \bar{k})}{\lambda_D}k_\mu
    +\frac{4k^2(q\cdot\bar{k})}{\lambda_D}q_\mu\Big)F_\parallel\,.
\label{eq:axiFF}
\end{eqnarray}
To complete the list of $D^0\to \pi^+\pi^-$ form factors for all $c\to u$ currents listed in Section.~\ref{sect:models}\,,
we first notice that
one of the form factors in
(\ref{eq:axiFF}) determines also the matrix element of the pseudoscalar current, because this current 
is related to the divergence of the axial current:
\be
\langle \pi^+(k_1)\pi^-(k_2)|m_c\bar{u}\,i\gamma_5 \, c| D^0(p)\rangle =\sqrt{q^2}F_t\,.
\label{eq:g5FF}
\ee
Finally, the form factors of the tensor 
and pseudotensor $c\to u$ currents 
are defined, respectively, as
\be
\langle \pi^+(k_1) \pi^-(k_2)|\bar{u}\sigma_{\mu\nu} q^\nu c|D^0(p)\rangle
=  \frac{2}{\sqrt{k^2} \sqrt{ \lambda_D}} \,
i\varepsilon_{\mu\nu\alpha\beta} \, q^\nu \, k^{\alpha} \, \bar{k}^{\beta}\,F_\perp^T \,,
\label{eq:tensFF}
\ee
and
\ba
\langle \pi^+(k_1) \pi^-(k_2)|\bar{u} \sigma_{\mu\nu}
q^\nu\gamma_5 c|D^0(p)\rangle
= \, \frac{2\sqrt{q^2}}{\sqrt{\lambda_D}} \, \Big(k_\mu - \frac{(q \cdot k)}{q^2} q_\mu\Big)\ F_0^T 
\nonumber\\
+ \, 
\frac{1}{\sqrt{k^2}} \,
\Big(\overline{k}_\mu - \frac{4 (q\cdot k) (q \cdot \overline{k})}{\lambda_D} \, k_\mu
+ \frac{4 k^2 (q\cdot \overline{k})}{\lambda_D} \, q_\mu \Big)\,
F_\parallel^T \,,
\label{eq:pstensFF}
\ea

The form factors defined above 
depend on  the three independent invariant variables:
\be
 F_i\equiv F_i(k^2,q^2,q\cdot \bar{k}), ~~
(i=\perp,t,0,\parallel)\,,~~
F^{T}_i\equiv F^T_i(k^2,q^2,q\cdot \bar{k}), ~~
(i=\perp,0,\parallel)\,.
\label{eq:ffvar}
\ee
The first two variables, 
 $k^2=(k_1+k_2)^2$ and  $q^2$ are, respectively, 
the squared invariant mass 
of the dipion state and the squared external momentum transfer in  the vertex of $c\to u$ current, i.e. the squared mass of the 
${\cal I}$ particle, $q^2=m^2_{\cal I}$.
The third variable 
$q\cdot \bar{k}$
is related to the polar angle $\theta_\pi$ (see this and other useful  relations in (\ref{eq:4-kinematics})).

Altogether  there are seven independent form factors determining  all possible  hadronic  matrix elements emerging in the decays
$D^0\to \pi^+\pi^-{\cal I}$ both in SM 
(where ${\cal I}=\nu \bar{\nu}$) and in BSM scenarios considered in this paper.

We will also use the expansion of the $D^0\to \pi^+\pi^-$  form factors in partial waves of the dipion system: 
\begin{align}
	F_{\perp,\parallel}(k^2,q^2,q\cdot\bar{k}) & =  \sum_{\ell=1}^{\infty} \sqrt{2\ell + 1}F_{\perp,\parallel}^{(\ell)}(k^2,q^2) \frac{P_\ell^{(1)}\left(\cos \theta_\pi\right)}{\sin \theta_\pi} \, , 
 \label{eq:pwexpFpar}\\
F_{t}(k^2\!,q^2,\,q\cdot\bar{k}) & =  \sum_{\ell=0}^{\infty} \sqrt{2\ell + 1}F_{t}^{(\ell)}(k^2,q^2) P_\ell^{(0)}\left(\cos \theta_\pi\right) \, , 
\label{eq:pwexpFt}\\
F_{0}(k^2\!,q^2,\,q\cdot\bar{k}) & =  \sum_{\ell=0}^{\infty} \sqrt{2\ell + 1}F_{0}^{(\ell)}(k^2,q^2) P_\ell^{(0)}\left(\cos \theta_\pi\right) \, , 
\label{eq:pwexpF0}
\end{align}
and 
\begin{align}
F^T_{\perp,\parallel}(k^2,q^2,q\cdot\bar{k})  
=  \sum_{\ell=1}^{\infty} \sqrt{2\ell + 1}F_{\perp,\parallel}^{T(\ell)}(k^2,q^2) \frac{P_\ell^{(1)}\left(\cos \theta_\pi\right)}{\sin \theta_\pi} \, , 
 \label{eq:pwexpFparT}\\
F^T_{0}(k^2\!,q^2,\,q\cdot\bar{k})  =  \sum_{\ell=0}^{\infty} \sqrt{2\ell + 1}F_{0}^{T(\ell)}(k^2,q^2) P_\ell^{(0)}\left(\cos \theta_\pi\right) \, , 
\label{eq:pwexpFT}
\end{align}
where $P_l^{(m)}$ are the (associated) Legendre polynomials and their dependence on $\cos\theta_\pi$ corresponds to the  dependence of the form factors on the variable $q\cdot \bar{k}$.   We only retain the $S$- and $P$-waves in these expansions, neglecting higher 
partial waves, that are assumed suppressed  \footnote{ In \cite{Hambrock:2015aor} this suppression was 
shown for $B\to \pi\pi$ form factors based on the numerical analysis of LCSRs for higher partial waves.}.
In the adopted approximation, we have 
\ba
&& F_{\perp,\parallel}(k^2\!,q^2,\,q\cdot\bar{k})= 
\sqrt{3}F^{(\ell=1)}_{\perp, \parallel}(k^2,q^2)\,,
\label{eq:spwavperp}\\
&&F_{t,0}(k^2\!,q^2,\,q\cdot\bar{k})= F_{t,0}^{(\ell=0)}(k^2,q^2)+
\sqrt{3}F_{t,0}^{(\ell=1)}(k^2,q^2)\cos\theta_\pi\,.
\label{eq:spwav}
\ea
and, similarly,
\ba
&&F^T_{\perp,\parallel}(k^2\!,q^2,\,q\cdot\bar{k})= 
\sqrt{3}F^{T(\ell=1)}_{\perp, \parallel}(k^2,q^2)\,,
\nonumber\\
&&  F^T_0(k^2\!,q^2,\,q\cdot\bar{k})=F_0^{T(\ell=0)}(k^2,q^2)+
\sqrt{3}F_0^{T(\ell=1)}(k^2,q^2)\cos\theta_\pi\,.
\label{eq:spwavT}
\ea

\section{Dipion distribution amplitudes}
\label{app:DAs}

\subsection{Definitions and normalization conditions}

To evaluate the correlation function (\ref{eq:corr}) with 
the final $\pi^+\pi^-$ state,
we need dipion distribution amplitudes (DAs) for both isospins $I=1$ and $I=0$. 
In  previous applications of the LCSR method \cite{Hambrock:2015aor,Cheng:2017sfk}, only DAs for the isovector $\pi^\pm\pi^0$ state were used.

For the $I=1$ chirally-even operator we have: 
\begin{eqnarray}
&&\bra{\pi^+(k_1)\pi^-(k_2)}\Big(\bar{u}(x)\gamma_\mu[x,0] u(0)-
\bar{d}(x)\gamma_\mu[x,0] d(0)\Big)\ket{0}\nonumber\\
&&= 2k_\mu \int\limits_0^1 du \, e^{iu(k \cdot x)} \Phi_{(I=1)}^{\parallel}(k^2\!,u,\zeta)
	\label{eq:Phipar1} \, ,
\end{eqnarray}
where $[x,0]$ is the gauge factor.
The right-hand side of the above expression represents
the leading twist-2 term in  the expansion of that matrix element near the light-cone, $x^2\sim 0$. The 
DA denoted as $\Phi^{\parallel}_{(I=0)}$ depends on the three variables: 
\footnote{In order to 
retain the notation of  DAs and form-factors as in the literature,  we use the lower (upper) indices $\perp$ and $\parallel$ in the form-factors (DAs).}

\begin{enumerate}
\item[$\bullet$] $k^2$- the dipion invariant mass,   
\item[$\bullet$] $u$ - the fraction  of the dipion 
longitudinal momentum carried by the $u$ quark, 
hence $\bar{u}=1-u$ is carried by $\bar{u}$ quark\,,
\item[$\bullet$] $\zeta$ - a parameter determined by the light-cone momentum fraction 
carried by $\pi^+$; respectively, $1-\zeta$ is the fraction carried by $\pi^-$.
\end{enumerate}
The latter variable is related to the invariant $q\cdot\bar{k}$, 
hence, to the angle $\theta_\pi$: 
\be
 (2\zeta-1)= \frac{2\, (q\cdot \bar{k})}{\sqrt{\lambda_D}}= \beta_\pi\cos\theta_\pi\,.
 \label{eq:zetarel}
 \ee
Accordingly, the interval of this variable is
\be
\frac{1 -\beta_\pi}2\leq\zeta\leq\frac{1+\beta_\pi}2\,,
\label{eq:xilim}
\ee
shrinking to a point $\zeta=1/2$ at the threshold $k^2=4m_\pi^2 ~(\beta_\pi=0)$.

In the local limit $x\to 0$ and assuming isospin-symmetry, the hadronic matrix element  on 
left-hand side of (\ref{eq:Phipar1})  is reduced to the pion e.m. form factor
\begin{align}
	\bra{\pi^+(k_1)\pi^-(k_2)}\Big(\bar{u}\gamma_\mu u
    -\bar{d}\gamma_\mu d\Big)
    \ket{0} = 2(k_1-k_2)_\mu F^{em}_\pi(k^2)
	\label{eq:pivectFF} \, 
\end{align}
in the timelike region $k^2\geq 4m_\pi^2$, according to
the standard definition:
$$ \bra{\pi^+(k_1)\pi^-(k_2)} j^{em}_\mu\ket{0} =(k_1-k_2)_\mu F^{em}_\pi(k^2)\,,$$ where $j_\mu^{em}=Q_u\bar{u}\gamma_\mu u +Q_d\,\bar{d}\gamma_\mu d$ is the
e.m. current, and $F^{em}_\pi(0)=1$.

Using the relation (\ref{eq:pivectFF}), comparing light-cone projections on both parts of (\ref{eq:Phipar1}) and 
putting the limit $x\to 0$, yields the 
normalization condition for the $I=1$ 
chirally-even DA:
\begin{eqnarray}
\int\limits_0^1 du\,
\Phi^{\parallel}_{(I=1)}(k^2\!, u,\zeta)=(2\zeta-1)F^{em}_\pi(k^2)\,.
\label{eq:PhiI0norm}
\end{eqnarray}

 To extend the  definition  (\ref{eq:Phipar1}) to the isoscalar state, we follow  
\cite{Polyakov:1998ze}, \cite{Polyakov:1999gs}  and define:
\begin{eqnarray}
&&\bra{\pi^+(k_1)\pi^-(k_2)}\Big(\bar{u}(x)\gamma_\mu[x,0] u(0)+
\bar{d}(x)\gamma_\mu[x,0] d(0)\Big)\ket{0}\nonumber\\
&&= -2k_\mu \int\limits_0^1 du \, e^{iu(k \cdot x)} 
\Phi^{\parallel}_{(I=0)}(k^2\!, u,\zeta)
	\label{eq:Phipar0} \,,
\end{eqnarray}

The normalization condition for this DA, was  obtained 
in \cite{Polyakov:1999gs} :
\begin{eqnarray}
\int\limits_0^1 du \,(1-2u)
\Phi^{\parallel}_{(I=0)}(k^2\!, u,\zeta)=2\zeta(1-\zeta)M_2^{(\pi)}  F_\pi^{EMT}(k^2)\,,
\label{eq:PhiI0norm1}
\end{eqnarray}
where $M_2^{(\pi)}$ is the momentum fraction carried by quarks in the pion
and $F_\pi^{EMT}(k^2)$ is the form factor of the quark part of the energy-momentum
tensor in QCD.

For the $I=1$  chirally-odd DA of twist-2, 
we use a  definition which -- in the isospin symmetry limit -- follows from the DA for the $\pi^+\pi^0$ dipion
introduced in
\cite{Polyakov:1998ze} (see also \cite{Hambrock:2015aor}) :
\begin{eqnarray}
&&\bra{\pi^+(k_1)\pi^-(k_2)}\big(\bar{u}(x)\sigma_{\mu\nu} [x,0] u(0)-
\bar{d}(x)\sigma_{\mu\nu}[x,0] d(0)\big)\ket{0}\nonumber\\
&&= 
- 4i \frac{k_{1\mu} k_{2\nu} - k_{2\mu} k_{1\nu}}{2\zeta - 1} 
\int\limits_0^1 du \, e^{iu(k \cdot x)} 
\Phi^{\perp}_{{\scriptstyle (I=1)}}
(k^2\!, u,\zeta)\,.
\label{eq:uubarphiperpI0}
\end{eqnarray}
The local limit of this DA
is expressed \cite{Polyakov:1998ze} via the pion tensor form factor in the timelike region: 
\begin{align}
	\begin{split}
		\bra{\pi^+(k_1)\pi^-(k_2)}\big(\bar{u}\sigma_{\mu\nu} u-\bar{d}\sigma_{\mu\nu}d\big)\ket{0}
        =  
  -4i\left( k_{1\mu} k_{2\nu} - k_{2\mu} k_{1\nu} \right) F_\pi^t(k^2) \, ,
\label{eq:pitensFF}
	\end{split}
\end{align}
yielding the normalization condition:
\begin{align}
\int\limits_0^1\! du \, \Phi^{\perp}_{(I=1)}(k^2,u,\zeta) &= (2\zeta - 1) F_\pi^{t}(k^2)\,.
\label{eq:Nphiperp}
\end{align}
At $k^2=0$, the pion tensor form factor $F_\pi^{t}(k^2)$ is normalized to the inverse  parameter $f_{2\pi}^{\perp}$ as defined in \cite{Polyakov:1998ze}:
\begin{align}
	F_\pi^{t}(0) = 1/f_{2\pi}^{\perp} \,.
	\label{eq:fperp2pi}
\end{align}
The $I=0$ chiral-odd dipion DA, $\Phi^{\perp}_{(I=0)}$ was, to our knowledge,  not worked out in such details in the literature. However, this particular DA does not contribute to the LCSRs for the $S$- and $P$-wave form factors
obtained  in this paper, therefore, we will not dwell on that.

Finally, to clarify the OPE result
(\ref{eq:OPEtot}), we note that
the diagram for the correlation function yields
a vacuum-to-dipion matrix element of the bilocal operator
$\bar{u}(x)u(0)$, which is a linear combination of 
$I=0$ and $I=1$ operators. Combining (\ref{eq:Phipar0}) and  
(\ref{eq:Phipar1}), we obtain for the chirally-even DAs:
\begin{eqnarray}
&&\bra{\pi^+(k_1)\pi^-(k_2)}\bar{u}(x)\gamma_\mu[x,0] u(0)\ket{0}\nonumber\\
&&= -k_\mu \int\limits_0^1 du \, e^{iu(k \cdot x)} \Big[ 
\Phi_{(I=0)}^{\parallel}(k^2\!,u, \zeta)-
\Phi_{(I=1)}^{\parallel}(k^2\!,u,\zeta)\Big]
\label{eq:uubarphiparI0} \, .
\end{eqnarray}
For  the chirally-odd DAs we only retain 
the $I=1$ component   (\ref{eq:uubarphiperpI0}), since its
$I=0$ counterpart does not contribute to the resulting 
partial-wave LCSRs:
\begin{eqnarray}
&&\bra{\pi^+(k_1)\pi^-(k_2)}\bar{u}(x)\sigma_{\mu\nu}[x,0] u(0)\ket{0} = -2i(k_{1\mu} k_{2\nu} - k_{2\mu} k_{1\nu})
\nonumber\\
&&\times\int_0^1 du \, e^{iu(k \cdot x)} 
\frac{\Phi_{(I=1)}^{\perp}(k^2\!, u, \zeta)}{2\zeta - 1} 
\,.
\label{eq:uubarphiperp}
\end{eqnarray}
Furthermore, computing the OPE diagrams in terms
of dipion  DAs, it is convenient
to use the expression with open Dirac-indices, similar to 
(\ref{eq:uubarphiparI0}) and (\ref{eq:uubarphiperpI0}) 
:
\begin{eqnarray}
&&\bra{\pi^+(k_1)\pi^-(k_2)}\bar{u}_\alpha(x)[x,0] u_\beta(0)\ket{0}
= \frac14  \int\limits_0^1 du \, e^{iu(k \cdot x)}
\bigg[-\slashed k_{\beta \alpha}
\Big(\Phi_{(I=0)}^{\parallel}(k^2\!,u,\zeta)
\nonumber\\
&&-\Phi_{(I=1)}^{\parallel}(k^2\!,u, \zeta)\Big)
+\big(\slashed k_{1} \slashed k_{2} - 
\slashed k_{2} \slashed k_{1}\big)_{\beta\alpha}
\frac{\Phi_{(I=1)}^{\perp}(k^2\!,u, \zeta)}{2\zeta -1}
\bigg]\,
\nonumber\\
&&
\label{eq:decompPhi}\,,
\end{eqnarray}

\subsection{Double expansion of DAs}
\label{app:expDA}
In \cite{Polyakov:1998ze}, a 
double expansion of the twist-2 dipion DAs in series over Gegenbauer and Legendre polynomials was introduced.
Following \cite{Hambrock:2015aor,Cheng:2017sfk} we use this expansion in section~\ref{sect:pwe} to obtain LCSRs for the $S$- and $P$-wave $D\to \pi\pi$ form factors. 

The expansion for the chirally-even dipion DA
 with isospin $I=1$ is:
\ba
	\Phi^{\parallel}_{(I=1)}(k^2,u,\zeta)\! =\! 6u\bar{u} \sum_{n}^\infty \sum_{l}^{n+1} B_{nl(I=1)}^{\parallel}(k^2) C_n^{3/2}(u-\bar{u}) 
   \beta_\pi \,  P_l^{(0)} \left(\frac{2\zeta-1}{\beta_\pi}\right)\,,
\label{eq:phiparCPWI1}
\ea 
where dependence of the coefficients 
$B_{nl(I=1)}^{\parallel}(k^2)$
on the renormalization scale $\mu$ is implied but not shown explicitly.

The expansion for the chirally-odd DA $\Phi^{\perp}_{(I=1)}$
differs from the above expression only by additional normalization factor
of the coefficient functions, that is, one has to replace: 
\be
B_{nl(I=1)}^{\parallel}(k^2) \to \frac{B_{nl(I=1)}^{\perp}(k^2)}{
f_{2\pi}^{\perp}}.~~~
\label{eq:coeff_replac}
\ee
The corresponding double expansion for the isospin-zero chirally-even dipion DA reads:
\ba
\Phi^{\parallel}_{(I=0)}(k^2,u,\zeta)\! =\! 6u\bar{u} \sum_{n}^\infty \sum_{l}^{n+1} B_{nl(I=0)}^{\parallel}(k^2) C_n^{3/2}(u-\bar{u}) 
   \,  \beta_\pi P_l^{(0)} \left(\frac{2\zeta-1}{\beta_\pi}\right)\!. 
\label{eq:phiparCPWI0}
\ea 
The expansion over Gegenbauer polynomials in
(\ref{eq:phiparCPWI1}) and (\ref{eq:phiparCPWI0})
describes the distribution over longitudinal momenta of the $u$ and $\bar{u}$ quarks emitted at short light-cone separations and evolved into a  dipion system. This is similar to the well familiar Gegenbauer expansion 
for  the single-pion twist-2 DA.
The essential difference is that  
the coefficients $B_{n\ell(I=0,1)}^{\,\parallel,\perp}$ are not constant parameters, but functions of dipion invariant
mass squared $k^2$. Defined in the timelike region $k^2>4m_\pi^2$,
these functions are also complex-valued,
due to final-state 
rescattering of pions, involving resonances such as $\rho$ in the $P$-wave 
or $f_0$ in the $S$-wave.

Due to symmetry, the summation over the indices $n$ and $l$ in these double expansions depends on isospin. Only
the following combinations are allowed: 
\ba
&I=0:& \{n=1,3,5,\dots\}, \{l=0,2,\dots <n+1\}\,,
\nonumber\\
&I=1:&  \{n=0,2,4,\dots\}, \{l=1,3,\dots <n+1\}\,.
\label{eq:sumnl}
\ea
The series over Legendre polynomials $P_\ell^{(0)}$ has a one-to-one correspondence with the  partial wave expansion of dipion states in the form factors, given in Appendix~\ref{app:FFs}).
Since we are interested only in  the $\ell=0,1$ 
components ($S$- and $P$-waves), we hereafter neglect all $\ell>1$ partial waves in the above expansions, retaining,
according to (\ref{eq:sumnl}) only the 
combinations $(n,\ell)=(0,1)$ at $I=1$ and $(n,\ell)=(1,0)$ at $I=0$,
which correspond to the three Gegenbauer functions entering LCSRs and 
listed in (\ref{eq:allcoeffs}).
For the coefficient with $n=1$ , the scale-dependence of 
$B_{10(I=0)}^{\parallel}(k^2)$
should be taken into account. We use  (see e.g., \cite{Polyakov:1998ze}) 
\be
 B_{nl(I)}^{\parallel}(k^2;\mu)=B_{nl(I)}^{\parallel}(k^2;\mu_0)
 \Big( \frac{\alpha_s(\mu)}{\alpha_s(\mu_0)} \Big)^{\gamma^{\parallel}_n/\beta_0}\,,
 \label{eq:ERBL}
\ee
where the leading-order anomalous dimension  and the beta-function are,
respectively:
$$\gamma^\parallel_n=C_F\bigg(1-\frac{2}{(n+1)(n+2)}
+4\sum\limits_{k=2}^{n+1}\frac{1}{k}\bigg), ~~~\beta_0=11-\frac23 N_f\,.$$

Substituting the expansion  
(\ref{eq:phiparCPWI1})  for the isovector chirally-even DA into the normalization condition (\ref{eq:PhiI0norm}), we relate
the lowest coefficient function 
$B_{01(I=1)}^\parallel$
with the pion e.m. form factor:
\be
B_{01(I=1)}^\parallel(k^2)=F^{em}_\pi(k^2)\,,~~B_{01(I=1)}^\parallel(0)=1\,.
\label{eq:B01par}
\ee
Similarly, for the chirally-odd isovector DA, using (\ref{eq:Nphiperp}), we have:
\be
B_{01(I=1)}^\perp(k^2)=f_{2\pi}^\perp F_\pi^t(k^2)
\,,~~B_{01(I=1)}^\perp(0)=1\,.
\label{eq:B01perp}
\ee
For the remaining chirally-odd isoscalar DA $\Phi_{(I=0)}^\parallel$,  using 
the expansion  (\ref{eq:phiparCPWI0}) in the relation (\ref{eq:PhiI0norm})
does not bring a direct
relation for the lowest coefficient function $B_{10(I=0)}^\parallel$  with a certain form factor. We therefore use as an input the Omnes representation (\ref{eq:Omnes0}).

  Note that the LCSRs  (\ref{eq:FperpSR}), (\ref{eq:FparSR}), 
(\ref{eq:FTperpSR}) and (\ref{eq:FTparSR}) for the form  factors, respectively, $F_\perp$,$F_\parallel$,
$F^T_\perp$ and $F^T_\parallel$,  contain the chiral-odd DA. Since the lowest partial wave for these form factors 
is the $P$-wave,  only the 
isovector DA  $\Phi^{\perp}_{(I=1)}$  contributes to these sum rules, 
since, according to (\ref{eq:sumnl}), there is no term with odd $\ell=1$  in the double expansion of the isoscalar chiral-odd DA. 

\section{ Decay $D^0\to\pi^+\pi^-\nu_\tau\bar{\nu}_\tau$ via $\tau$-lepton }
\label{app:viatau}

The decay $D^0\to\pi^+\pi^-\nu\bar{\nu}$ can be 
realized as a sequence of two SM weak decays.
We  start from  
$D^0\to \pi^-\tau^+ \bar{\nu}_\tau$ which is  then followed by $\tau^+\to
\pi^+\nu_\tau $, resulting in an overall  final state containing the pion pair and an invisible neutrino pair. The fact that the mass difference 
$m_{D^0}-m_{\pi^+}$ is about 50 MeV less than $m_\tau$ does not 
yet exclude a possibility to have a slightly off-shell
intermediate $\tau$ lepton. 

This combination of tree-level processes depicted diagrammaticaly in Fig.~\ref{fig:diagtau},   
serves as a ``long-distance'' background 
to the direct  $D^0\to \pi^+\pi^-\nu\bar{\nu}$ decay emerging 
due to the short-distance electroweak loops, with one of the diagrams shown in Fig.~\ref{fig:diag2nu}.  
Note that in the case of one-pion final state with dineutrino 
the  $D^0\to \tau \nu_\tau$ decay  followed by  
$\tau^-\to \pi^-\nu_\tau$ has a considerably larger partial width than
the direct  decay $D^+\to \pi^+ \nu \bar{\nu}$ 
(for details see e.g.\cite{Kamenik:2009kc}).

To estimate the partial width of  the decay chain 
with intermediate $\tau$ lepton, we start from the
full decay amplitude which is of the second order
in the Fermi coupling:
\begin{eqnarray}
&&{\cal A}\left(
\begin{array}{lll}
\!\! D^0(p)\to \pi^-(k_2)&\!\!\tau^+&\!\!\nu_\tau(q_1)\\
& \!\hookrightarrow& \pi^+(k_1)\overline{\nu}_\tau(q_2)
\end{array}
\right) \equiv {\cal A}^{(interm.\,\tau)}
\nonumber\\
&&=\langle \pi^+(k_1)\pi^-(k_2)\nu_\tau(q_1)\overline{\nu}_\tau(q_2)|
T\bigg\{i\!\int d^4x\, {\cal H}_W^{(ud)}(x),{\cal H}_W^{(cd)\dagger}(0)\bigg\}|D^0(p)\rangle\,,
\nonumber\\
\label{ampl_D2pi2nu}
\end{eqnarray}
where the relevant parts  of the weak 
effective Hamiltonian in SM are:
\begin{equation}
{\cal H}_W^{(ud)}=\frac{G_F}{\sqrt{2}}V_{ud}
\big(\overline{\tau}\, \Gamma_\mu\, \nu_\tau \big)
\big(\overline{u}\, \Gamma^\mu d \big )\,,~~
{\cal H}_W^{(cd)\dagger}=\frac{G_F}{\sqrt{2}}V_{cd}^*
\big(\overline{\nu}_\tau \Gamma_\mu \tau\big)
\big(\overline{d}\, \Gamma^\mu c \big )\,,
\label{eq:Hw}
\end{equation}
using a notation $\Gamma_\mu=\gamma_\mu(1-\gamma_5)$.

The amplitude (\ref{ampl_D2pi2nu}) is factorized to a $\tau$-leptonic part and two hadronic matrix elements: the $D^0\to \pi^-$ transition form factors and the $\pi^+$ decay constant. 
Contracting the  $\tau$ fields into a free propagator, we 
obtain
\begin{eqnarray}
&&{\cal A}^{(interm.\,\tau)}=
\frac{G_F^2}{2}V_{ud}V_{cd}^*
f_\pi \bar{u}^{(\nu)}(q_1)\Gamma_\alpha\frac{m_\tau-(\slashed{k}_1+\slashed{q}_2)}{(k_1+q_2)^2-m_\tau^2}\Gamma_\mu v^{(\nu)}(q_2)
\nonumber\\
&&\times \bigg[(p+k_2)_\alpha 
f^+_{D\pi}\big( (p-k_2)^2 \big)
+(p-k_2)_\alpha f^-_{D\pi}\big( (p-k_2)^2 \big)
\bigg]k_1^\mu\,,
\label{eq:Atau}
\end{eqnarray}
where the four-momentum conservation yields $p=k_1+k_2+q_1+q_2$. In the above equation,
the pion decay constant is defined as 
\begin{equation}
\langle \pi^-(k_1)|\bar{u}\gamma_\mu\gamma_5 d|0\rangle =-if_\pi k_1^\mu\,,
\label{eq:fpi}
\end{equation}
and the expression in squared brackets in (\ref{eq:Atau})
is the standard expansion of the $D\to\pi$  matrix element of the weak $c\to d$ current 
in terms of the two form factors $f^{\pm}_{D\pi}$, which depend on
the four-momentum transfer  squared $(p-k_2)^2$
to that current. The form factor $f^{-}_{D\pi}$ will later 
be replaced by a linear combination 
\begin{equation}
f^{-}_{D\pi}\big((p-k_2)^2\big)= \frac{(m_D^2-m_\pi^2)}{(p-k_2)^2}\bigg[f^{0}_{D\pi}\big((p-k_2)^2\big)-f^{+}_{D\pi}\big((p-k_2)^2\big)\bigg]\,,
\label{eq:fpi0}
\end{equation}
of the scalar $D\to\pi$ form factor $f^0_{D\pi}$ 
and vector form factor $f^{+}_{D\pi}$. Note the condition $f^{0}_{D\pi}(0)= f^{+}_{D\pi}(0)$.
\begin{figure}
\begin{center}
\includegraphics[scale=0.95]{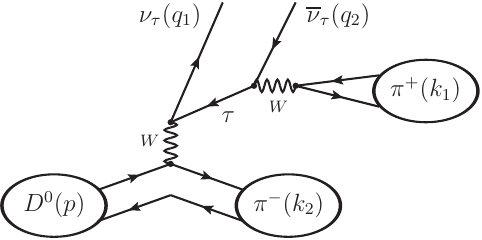}
\end{center}
\caption{ Intermediate $\tau$-lepton  contribution to the decay $D\to \pi^+\pi^-\nu_\tau \bar{\nu}_\tau $ in SM.}
\label{fig:diagtau}
\end{figure}
Hereafter, for brevity, we suppress the dependence of the form factors on the variable $(p-k_2)^2$.
After contracting Lorentz indices, applying 
Dirac equation for spinors and some Dirac algebra, the expression (\ref{eq:Atau}) is reduced to
\begin{eqnarray}
&&{\cal A}^{(interm.\,\tau)}=
-G_F^2 V_{ud}V_{cd}^*
f_\pi f_{D\pi}^+ \frac{\ell^2}{\ell^2-m_\tau^2}
\nonumber\\
&&\times\bar{u}^{(\nu)}(q_1)
\big[ (1+r_{D\pi})\slashed{k}_1+2\slashed{k}_2\big]
(1-\gamma_5)v^{(\nu)}(q_2)\,,
\label{eq:Atau2}
\end{eqnarray}
where we introduce the ratio of $D\to \pi$ form factors, 
$
r_{D\pi}\equiv f_{D\pi}^-/f^+_{D\pi}\,,
$
and denote by 
$\ell=k_1+q_2=p-k_2-q_1$ the four-momentum of the intermediate $\tau$-lepton.
We also use the notation 
$k=k_1+k_2$, $q=q_1+q_2$, so that  $p=k+q$, and
 $k^2$ and $q^2$ are the squared invariant masses
of, respectively, the $\pi^+\pi^-$ and  $\nu_\tau \bar{\nu}_\tau$ pairs. 

The amplitude, squared and summed over polarizations, is
obtained as:
\begin{eqnarray}
\overline{|{\cal A}^{(interm.\,\tau)}|^2}=
2(G_F^2 V_{ud}V_{cd}^*)^2
f^2_\pi |f^+_{D\pi}|^2 \frac{(\ell^2)^2}{(\ell^2-m_\tau^2)^2}
\nonumber\\
\times{\mbox Tr} \big\{\slashed{q}_1\big[(1+r_{D\pi})\slashed{k}_1+2\slashed k_2\big]
\slashed q_2\big[(1+r_{D\pi})\slashed k_1+2\slashed k_2\big] (1-\gamma_5)\big\}\,.
\label{eq:Atausq}
\end{eqnarray}

Furthermore, there are two combinations of momenta squared, 
entering the matrix element. Using (\ref{eq:combi}) and (\ref{eq:4-kinematics}), both of them are expressed via integration variables: 
(1) the momentum squared of the virtual $\tau$-lepton:
\ba
&&\ell^2=\frac14\bigg( \big[ m_D^2-\beta_\pi^2k^2-q^2+
\sqrt{\lambda_D}(\beta_\pi\cos\theta_\pi -\cos\theta_\nu)\big]
\nonumber\\
&&-\beta_\pi\big[(m_D^2\!-\!k^2\!-\!q^2)\cos\theta_\pi\!\cos\theta_\nu\!
-\!2\sqrt{k^2 q^2}\sin\theta_\pi\!\sin\theta_\nu\cos\phi\big]\bigg)\,,
\label{eq:ell2}
\ea
and (2) the momentum-transfer squared in the $D^0\to \pi^-$ transition:
\be
(p-k_2)^2=\frac12 \big(m_D^2+2m_\pi^2-k^2+q^2+\beta_\pi\sqrt{\lambda_D}
\cos\theta_\pi\big)\,.
\label{eq:Dpimom}
\ee

The branching ratio of the $D^0$ decay via intermediate $\tau$ is then: 
\begin{eqnarray}
&& BR\left(
\begin{array}{lll}
\!D^0(p)\to \pi^-(k_2)&\!\!\tau^+&\!\!\nu_\tau(q_1)\\
& \!\hookrightarrow & \pi^+(k_1)\overline{\nu}_\tau(q_2)
\end{array}\right)
=\frac{(G_F^2 V_{ud}V_{cd}^*)^2f^2_\pi}{4(4\pi)^6 m_D^3}\tau_{D^0}\nonumber\\ 
&&\times\int\!d[PS]
\sqrt{\lambda_D}\beta_\pi
 \frac{(\ell^2)^2}{(\ell^2-m_\tau^2)^2}\, |f^+_{D\pi}|^2\nonumber\\
&&\times \Bigg\{ \frac{1}{2}
    \left(-4 \text{q2} \left(2 \text{k2}+\text{mpi}^2\right)-\big[\text{qbarkbar}-3
    \text{qbark}\big]^2+\big[\text{qkbar}-3 \text{qk}\big]^2\right)
    \nonumber\\
&&+\text{rf} \Big(-4 \text{k2} \text{q2}+4 \text{mpi}^2 \text{q2}-\big[3
    \text{qbark}-\text{qbarkbar}\big] \big[\text{qbark}+\text{qbarkbar}\big]
    \nonumber\\
   && +\big[3\text{qk}-\text{qkbar}\big] \big[\text{qk}+\text{qkbar}\big]\Big)
    \nonumber\\
 &&   +\text{rf}^2 \Big(-2
    \text{mpi}^2 \text{q2}-\frac{1}{2}
    \big[\text{qbark}+\text{qbarkbar}-\text{qk}-\text{qkbar}\big]
   \nonumber\\
  &&  \times \big[\text{qbark}+\text{qbarkbar}+\text{qk}+\text{qkbar}\big]\Big)\Bigg\}\,,
  \label{eq:Dvstauwidth}
  \end{eqnarray}
where the four-particle phase space integration  
is transformed to the integrals over the five variables defined in 
Appendix~\ref{app:PS}. 
Note that all scalar products of momenta,  
$\ell^2$ and $(p-k_2)^2$  in the above  are expressed via these variables, 
according to, respectively  (\ref{eq:4-kinematics}), (\ref{eq:ell2}) and (\ref{eq:Dpimom}).

Furthermore, the dependence of the $D\to \pi$ form factors on the variable $(p-k_2)^2$ deserves a comment.   
In terms of the chosen kinematical variables, this 
invariant variable is a  function  of $k^2$, $q^2$ and the angular variable $cos\theta_\pi$ .  However, since we expect that the dominant contribution to the 
integrated branching ratio originates from the region 
of $\tau$ virtuality close to the mass shell, $\ell^2\sim m_\tau^2$,
it is conceivable to take the form factors at maximal value
of momentum transfer $(p-k_2)^2=(m_D-m_\pi)^2=2.98$ GeV$^2$. 
Hence, to simplify numerical evaluation, we first approximate the form factor $f^+_{D\pi}\big((p-k)^2\big)$  and the ratio $r_{D\pi}\big((p-k)^2\big)$ with their values at the maximal momentum transfer. 
For the latter ratio it is more convenient to replace the form factor
$f^-_{D\pi}$ by the scalar
form factor $f^0_{D\pi}$ using their relation (\ref{eq:fpi0}), 
so that at the maximal momentum transfer squared,
\be
r_{D\pi}\big((m_D-m_\pi)^2\big)=\frac{m_D+m_\pi}{m_D-m_\pi}
\left(\frac{f_{D\pi}^0\big((m_D-m_\pi\big)^2)}{f_{D\pi}^+((m_D-m_\pi)^2)} -1\right)\,.
\label{eq:rf0}
\ee
We adopt the values of the $D\to \pi$ form factors
from lattice QCD result with $N_f=2+1+1$
\cite{FermilabLattice:2022gku}:
$$f^+_{D\pi}\big(3.0 ~\mbox{GeV}^2\big)=3.119\pm 0.057\,, ~~
f^0_{D\pi}\big(3.0 ~\mbox{GeV}^2\big)=1.278\pm 0.061$$
We parenthetically note that the 
$z$-expanded LCSR prediction \cite{Khodjamirian:2009ys}
for both form factors is 
in good agreement with the above results,
albeit having larger uncertainties.
All other  input parameters
are  in Table \ref{tab:inputs1}. 
Finally, the numerical integration of 
(\ref{eq:Dvstauwidth}) over five variables
yields the value presented in (\ref{eq:BRtau}), where
where the error is obtained by combining the variations of the input parameters in quadrature.

\bibliographystyle{bibstyle}
\bibliography{references}

@inproceedings{Li:2024bmx,
    author = "Li, Longke",
    title = "{Charm physics at the Belle and Belle II experiments}",
    booktitle = "{2024 International Workshop on Future Tau Charm Facilities}",
    eprint = "2405.16293",
    archivePrefix = "arXiv",
    primaryClass = "hep-ex",
    reportNumber = "BELLE2-CONF-PROC-2024-011; UCHEP-24-03",
    month = "5",
    year = "2024"
}

@article{Belle-II:2018jsg,
    author = "Altmannshofer, W. and others",
    editor = "Kou, E. and Urquijo, P.",
    collaboration = "Belle-II",
    title = "{The Belle II Physics Book}",
    eprint = "1808.10567",
    archivePrefix = "arXiv",
    primaryClass = "hep-ex",
    reportNumber = "KEK Preprint 2018-27, BELLE2-PUB-PH-2018-001, FERMILAB-PUB-18-398-T, JLAB-THY-18-2780, INT-PUB-18-047, UWThPh 2018-26",
    doi = "10.1093/ptep/ptz106",
    journal = "PTEP",
    volume = "2019",
    number = "12",
    pages = "123C01",
    year = "2019",
    note = "[Erratum: PTEP 2020, 029201 (2020)]"
}

@article{BelleIITrackingGroup:2020hpx,
    author = "Bertacchi, Valerio and others",
    collaboration = "Belle II Tracking Group",
    title = "{Track finding at Belle II}",
    eprint = "2003.12466",
    archivePrefix = "arXiv",
    primaryClass = "physics.ins-det",
    doi = "10.1016/j.cpc.2020.107610",
    journal = "Comput. Phys. Commun.",
    volume = "259",
    pages = "107610",
    year = "2021"
}

@article{Belle-II:2023vra,
    author = "Adachi, I. and others",
    collaboration = "Belle-II",
    title = "{Novel method for the identification of the production flavor of neutral charmed mesons}",
    eprint = "2304.02042",
    archivePrefix = "arXiv",
    primaryClass = "hep-ex",
    reportNumber = "Belle II Preprint 2023-005, KEK Preprint 2023-1",
    doi = "10.1103/PhysRevD.107.112010",
    journal = "Phys. Rev. D",
    volume = "107",
    number = "11",
    pages = "112010",
    year = "2023"
}

@article{Belle-II:2025tpe,
    author = "Adachi, I. and others",
    collaboration = "Belle-II",
    title = "{Charged-hadron identification at Belle II}",
    eprint = "2506.04355",
    archivePrefix = "arXiv",
    primaryClass = "hep-ex",
    reportNumber = "Belle II Preprint 2025-016, KEK Preprint 2025-15",
    doi = "10.1140/epjc/s10052-025-14627-7",
    journal = "Eur. Phys. J. C",
    volume = "85",
    number = "11",
    pages = "1237",
    year = "2025"
}

@article{Bierlich:2022pfr,
    author = "Bierlich, Christian and others",
    title = "{A comprehensive guide to the physics and usage of PYTHIA 8.3}",
    eprint = "2203.11601",
    archivePrefix = "arXiv",
    primaryClass = "hep-ph",
    reportNumber = "LU-TP 22-16, MCNET-22-04, FERMILAB-PUB-22-227-SCD",
    doi = "10.21468/SciPostPhysCodeb.8",
    journal = "SciPost Phys. Codeb.",
    volume = "2022",
    pages = "8",
    year = "2022"
}

@article{Belle-II:2023esi,
    author = "Adachi, I. and others",
    collaboration = "Belle-II",
    title = "{Evidence for $B^+\to K^+\nu \bar{\nu}$ decays}",
    eprint = "2311.14647",
    archivePrefix = "arXiv",
    primaryClass = "hep-ex",
    reportNumber = "Belle II Preprint 2023-017, KEK Preprint 2023-35",
    doi = "10.1103/PhysRevD.109.112006",
    journal = "Phys. Rev. D",
    volume = "109",
    number = "11",
    pages = "112006",
    year = "2024"
}

@article{Belle-II:2025lfq,
    author = "Abumusabh, Merna and others",
    collaboration = "Belle-II",
    title = "{Model-agnostic likelihood for the reinterpretation of the 
    $B^+\to K^+v\bar{v}$ measurement at Belle II}",
    eprint = "2507.12393",
    archivePrefix = "arXiv",
    primaryClass = "hep-ex",
    reportNumber = "Belle II Preprint 2025-021 KEK Preprint 2025-20",
    doi = "10.1103/pr66-sd36",
    journal = "Phys. Rev. D",
    volume = "112",
    number = "9",
    pages = "092016",
    year = "2025"
}

@article{Belle:2026kum,
    author = "Abumusabh, M. and others",
    collaboration = "Belle, Belle-II",
    title = "{Search for Feebly Interacting Particles in B Decays with Missing Energy at Belle}",
    eprint = "2601.07104",
    archivePrefix = "arXiv",
    primaryClass = "hep-ex",
    reportNumber = "Belle II Preprint: 2025-029 KEK Preprint: 2025-36",
    doi = "10.1103/1rl4-j3np",
    journal = "Phys. Rev. Lett.",
    volume = "136",
    number = "23",
    pages = "231802",
    year = "2026"
}

@article{Belle:2016qek,
    author = "Lai, Y. -T. and others",
    collaboration = "Belle",
    title = "{Search for $D^{0}$ decays to invisible final states at Belle}",
    eprint = "1611.09455",
    archivePrefix = "arXiv",
    primaryClass = "hep-ex",
    reportNumber = "BELLE-PREPRINT-2013-13, KEK-PREPRINT-2013-51, BELLE-PREPRINT-2016-13, KEK-PREPRINT-2016-51",
    doi = "10.1103/PhysRevD.95.011102",
    journal = "Phys. Rev. D",
    volume = "95",
    number = "1",
    pages = "011102",
    year = "2017"
}

@article{BESIII:2022vrr,
    author = "Ablikim, M. and others",
    collaboration = "BESIII",
    title = "{Search for a massless dark photon in $\Lambda^+_c\to p\gamma$ decay}",
    eprint = "2208.04496",
    archivePrefix = "arXiv",
    primaryClass = "hep-ex",
    doi = "10.1103/PhysRevD.106.072008",
    journal = "Phys. Rev. D",
    volume = "106",
    number = "7",
    pages = "072008",
    year = "2022"
}

@article{BESIII:2021slf,
    author = "Ablikim, M. and others",
    collaboration = "BESIII",
    title = "{Search for the decay $D^{0} \to \pi^{0} \nu \bar{\nu}$}",
    eprint = "2112.14236",
    archivePrefix = "arXiv",
    primaryClass = "hep-ex",
    doi = "10.1103/PhysRevD.105.L071102",
    journal = "Phys. Rev. D",
    volume = "105",
    number = "7",
    pages = "L071102",
    year = "2022"
}

@article{Badin:2010uh,
    author = "Badin, Andriy and Petrov, Alexey A",
    title = "{Searching for light Dark Matter in heavy meson decays}",
    eprint = "1005.1277",
    archivePrefix = "arXiv",
    primaryClass = "hep-ph",
    reportNumber = "NSF-KITP-0862, WSU-HEP-1001",
    doi = "10.1103/PhysRevD.82.034005",
    journal = "Phys. Rev. D",
    volume = "82",
    pages = "034005",
    year = "2010"
}

@article{Bause:2020xzj,
    author = "Bause, Rigo and Gisbert, Hector and Golz, Marcel and Hiller, Gudrun",
    title = "{Rare charm $\boldsymbol{c\to u\,\nu\bar{\nu}}$ dineutrino null tests for $e^+e^-$ machines}",
    eprint = "2010.02225",
    archivePrefix = "arXiv",
    primaryClass = "hep-ph",
    reportNumber = "DO-TH 20/10",
    doi = "10.1103/PhysRevD.103.015033",
    journal = "Phys. Rev. D",
    volume = "103",
    number = "1",
    pages = "015033",
    year = "2021"
}

@article{Fajfer:2021woc,
    author = "Fajfer, Svjetlana and Novosel, Anja",
    title = "{Colored scalars mediated rare charm meson decays to invisible fermions}",
    eprint = "2101.10712",
    archivePrefix = "arXiv",
    primaryClass = "hep-ph",
    doi = "10.1103/PhysRevD.104.015014",
    journal = "Phys. Rev. D",
    volume = "104",
    number = "1",
    pages = "015014",
    year = "2021"
}

@article{Bauer:2021mvw,
    author = "Bauer, Martin and Neubert, Matthias and Renner, Sophie and Schnubel, Marvin and Thamm, Andrea",
    title = "{Flavor probes of axion-like particles}",
    eprint = "2110.10698",
    archivePrefix = "arXiv",
    primaryClass = "hep-ph",
    reportNumber = "MITP/21-025, CERN-TH-2021-148, IPPP/21/37",
    doi = "10.1007/JHEP09(2022)056",
    journal = "JHEP",
    volume = "09",
    pages = "056",
    year = "2022"
}

@article{Hiller:2025zgr,
    author = "Hiller, Gudrun and Suelmann, Dominik",
    title = "{Probing invisible particles with charm hadron decays}",
    eprint = "2512.19794",
    archivePrefix = "arXiv",
    primaryClass = "hep-ph",
    reportNumber = "CERN-TH-2025-246",
    doi = "10.1103/h81c-5ss4",
    journal = "Phys. Rev. D",
    volume = "113",
    number = "9",
    pages = "095008",
    year = "2026"
}

@article{DiCanto:2025fpk,
    author = {Di Canto, Angelo and Hacheney, Tabea and Hiller, Gudrun and Mitzel, Dominik Stefan and Monteil, St{\'e}phane and R{\"o}hrig, Lars and Suelmann, Dominik},
    title = "{New opportunities for rare charm from $Z\rightarrow c\bar{c}$ decays}",
    eprint = "2509.10447",
    archivePrefix = "arXiv",
    primaryClass = "hep-ph",
    doi = "10.1140/epjc/s10052-025-15221-7",
    journal = "Eur. Phys. J. C",
    volume = "86",
    number = "1",
    pages = "18",
    year = "2026"
}

@article{MartinCamalich:2025srw,
    author = "Martin Camalich, Jorge and Ziegler, Robert",
    title = "{Flavor phenomenology of light dark sectors}",
    eprint = "2503.17323",
    archivePrefix = "arXiv",
    primaryClass = "hep-ph",
    doi = "10.1146/annurev-nucl-121423-100931",
    month = "3",
    year = "2025"
}

@article{Li:2023sjf,
    author = "Li, Geng and Tandean, Jusak",
    title = "{FCNC charmed-hadron decays with invisible singlet particles in light of recent data}",
    eprint = "2306.05333",
    archivePrefix = "arXiv",
    primaryClass = "hep-ph",
    doi = "10.1007/JHEP11(2023)205",
    journal = "JHEP",
    volume = "11",
    pages = "205",
    year = "2023"
}

@article{MartinCamalich:2020dfe,
    author = "Martin Camalich, Jorge and Pospelov, Maxim and Vuong, Pham Ngoc Hoa and Ziegler, Robert and Zupan, Jure",
    title = "{Quark Flavor Phenomenology of the QCD Axion}",
    eprint = "2002.04623",
    archivePrefix = "arXiv",
    primaryClass = "hep-ph",
    doi = "10.1103/PhysRevD.102.015023",
    journal = "Phys. Rev. D",
    volume = "102",
    number = "1",
    pages = "015023",
    year = "2020"
}

@article{Eguren:2024oov,
    author = "Eguren, Jordi Folch and Klingel, Sophie and Stamou, Emmanuel and Tabet, Mustafa and Ziegler, Robert",
    title = "{Flavor phenomenology of light dark vectors}",
    eprint = "2405.00108",
    archivePrefix = "arXiv",
    primaryClass = "hep-ph",
    doi = "10.1007/JHEP08(2024)111",
    journal = "JHEP",
    volume = "08",
    pages = "111",
    year = "2024"
}

@article{Burdman:2001tf,
    author = "Burdman, Gustavo and Golowich, Eugene and Hewett, JoAnne L. and Pakvasa, Sandip",
    title = "{Rare charm decays in the standard model and beyond}",
    eprint = "hep-ph/0112235",
    archivePrefix = "arXiv",
    reportNumber = "SLAC-PUB-9057, LBNL-49074, UH-511-957-01",
    doi = "10.1103/PhysRevD.66.014009",
    journal = "Phys. Rev. D",
    volume = "66",
    pages = "014009",
    year = "2002"
}

@article{Ziegler:2026kis,
    author = "Ziegler, Robert",
    title = "{Flavor phenomenology of light dark particles}",
    eprint = "2606.07749",
    archivePrefix = "arXiv",
    primaryClass = "hep-ph",
    reportNumber = "TTP26-019, P3H-26-043",
    month = "6",
    year = "2026"
}

@article{Inami:1980fz,
    author = "Inami, T. and Lim, C. S.",
    title = "{Effects of Superheavy Quarks and Leptons in Low-Energy Weak Processes $K(L) 
    \to \mu \bar{\mu}$, $K^+\to  \pi^+ \nu \bar{\nu}$ and $ K^0 \leftrightarrow \bar{K}^0$}",
    reportNumber = "UT-KOMABA-80-8",
    doi = "10.1143/PTP.65.297",
    journal = "Prog. Theor. Phys.",
    volume = "65",
    pages = "297",
    year = "1981",
    note = "[Erratum: Prog.Theor.Phys. 65, 1772 (1981)]"
}

@article{BaBar:2014omp,
    author = "Bevan, A. J. and others",
    collaboration = "BaBar, Belle",
    title = "{The Physics of the B Factories}",
    eprint = "1406.6311",
    archivePrefix = "arXiv",
    primaryClass = "hep-ex",
    reportNumber = "SLAC-PUB-15968, KEK-PREPRINT-2014-3, FERMILAB-PUB-14-262-T",
    doi = "10.1140/epjc/s10052-014-3026-9",
    journal = "Eur. Phys. J. C",
    volume = "74",
    pages = "3026",
    year = "2014"
}

@article{Faller:2013dwa,
    author = "Faller, Sven and Feldmann, Thorsten and Khodjamirian, Alexander and Mannel, Thomas and van Dyk, Danny",
    title = "{Disentangling the Decay Observables in $B^- \to \pi^+\pi^-\ell^-\bar\nu_\ell$}",
    eprint = "1310.6660",
    archivePrefix = "arXiv",
    primaryClass = "hep-ph",
    reportNumber = "SI-HEP-2013-07, QFET-2013-06",
    doi = "10.1103/PhysRevD.89.014015",
    journal = "Phys. Rev. D",
    volume = "89",
    number = "1",
    pages = "014015",
    year = "2014"
}

@article{Hambrock:2015aor,
    author = "Hambrock, Christian and Khodjamirian, Alexander",
    title = "{Form factors in $\bar B^0 \to \pi\pi\ell\bar\nu_\ell$ from QCD light-cone sum rules}",
    eprint = "1511.02509",
    archivePrefix = "arXiv",
    primaryClass = "hep-ph",
    reportNumber = "SI-HEP-2015-16, QFET-2015-20",
    doi = "10.1016/j.nuclphysb.2016.02.035",
    journal = "Nucl. Phys. B",
    volume = "905",
    pages = "373--390",
    year = "2016"
}

@article{Cheng:2017sfk,
    author = "Cheng, Shan and Khodjamirian, Alexander and Virto, Javier",
    title = "{Timelike-helicity $B\to \pi\pi$ form factor from light-cone sum rules with dipion distribution amplitudes}",
    eprint = "1709.00173",
    archivePrefix = "arXiv",
    primaryClass = "hep-ph",
    reportNumber = "SI-HEP-2017-02, QFET-2017-02, NIOBE-2017-2, TUM-HEP-1096-17, MIT-CTP-4919",
    doi = "10.1103/PhysRevD.96.051901",
    journal = "Phys. Rev. D",
    volume = "96",
    number = "5",
    pages = "051901",
    year = "2017"
}

@article{Meissner:2013hya,
    author = "Mei{\ss}ner, Ulf-G. and Wang, Wei",
    title = "{Generalized Heavy-to-Light Form Factors in Light-Cone Sum Rules}",
    eprint = "1312.3087",
    archivePrefix = "arXiv",
    primaryClass = "hep-ph",
    doi = "10.1016/j.physletb.2014.02.009",
    journal = "Phys. Lett. B",
    volume = "730",
    pages = "336--341",
    year = "2014"
}

@article{Polyakov:1998td,
    author = "Polyakov, Maxim V. and Weiss, C.",
    title = "{Two pion light cone distribution amplitudes from the instanton vacuum}",
    eprint = "hep-ph/9806390",
    archivePrefix = "arXiv",
    reportNumber = "RUB-TPII-7-98",
    doi = "10.1103/PhysRevD.59.091502",
    journal = "Phys. Rev. D",
    volume = "59",
    pages = "091502",
    year = "1999"
}

@article{Polyakov:1998ze,
    author = "Polyakov, Maxim V.",
    title = "{Hard exclusive electroproduction of two pions and their resonances}",
    eprint = "hep-ph/9809483",
    archivePrefix = "arXiv",
    reportNumber = "RUB-TPII-14-98",
    doi = "10.1016/S0550-3213(99)00314-4",
    journal = "Nucl. Phys. B",
    volume = "555",
    pages = "231",
    year = "1999"
}

@article{Polyakov:1999gs,
    author = "Polyakov, Maxim V. and Weiss, C.",
    title = "{Skewed and double distributions in pion and nucleon}",
    eprint = "hep-ph/9902451",
    archivePrefix = "arXiv",
    reportNumber = "RUB-TPII-1-99",
    doi = "10.1103/PhysRevD.60.114017",
    journal = "Phys. Rev. D",
    volume = "60",
    pages = "114017",
    year = "1999"
}

@article{Kamenik:2009kc,
    author = "Kamenik, Jernej F. and Smith, Christopher",
    title = "{Tree-level contributions to the rare decays $B^+\to \pi^+ \nu \bar{\nu}$, 
$B^+\to K^+ \nu \bar{\nu}$, and 
$B^+\to K^{*+} \nu \bar{\nu}$
in the Standard Model}",
    eprint = "0908.1174",
    archivePrefix = "arXiv",
    primaryClass = "hep-ph",
    reportNumber = "TTP09-27, SFB-CPP-09-71",
    doi = "10.1016/j.physletb.2009.09.041",
    journal = "Phys. Lett. B",
    volume = "680",
    pages = "471--475",
    year = "2009"
}

@article{Baum:2011rm,
    author = "Baum, I. and Lubicz, V. and Martinelli, G. and Orifici, L. and Simula, S.",
    title = "{Matrix elements of the electromagnetic operator between kaon and pion states}",
    eprint = "1108.1021",
    archivePrefix = "arXiv",
    primaryClass = "hep-lat",
    reportNumber = "PREPRINT-RM3-TH-11-09",
    doi = "10.1103/PhysRevD.84.074503",
    journal = "Phys. Rev. D",
    volume = "84",
    pages = "074503",
    year = "2011"
}

@article{Pais:1968zza,
    author = "Pais, A. and Treiman, S. B.",
    title = "{Pion Phase-Shift Information from $K_{\ell 4}$ Decays}",
    doi = "10.1103/PhysRev.168.1858",
    journal = "Phys. Rev.",
    volume = "168",
    pages = "1858--1865",
    year = "1968"
}

@article{PDG, author = "Takahashi, F. and others",
    collaboration = "Particle Data Group",
    title = "{Review of Particle Physics}",
    doi = "10.1142/S0217751X26300115",
    journal = "Int. J. Mod. Phys. A",
    volume = "41",
    pages = "2630011",
    year = "2026"
}

@article{FLAG:2024oxs,
    author = "Aoki, Y. and others",
    collaboration = "Flavour Lattice Averaging Group (FLAG)",
    title = "{FLAG Review 2024}",
    eprint = "2411.04268",
    archivePrefix = "arXiv",
    primaryClass = "hep-lat",
    reportNumber = "CERN-TH-2024-192, FERMILAB-PUB-24-0785-T",
    month = "11",
    year = "2024"
}

@article{Garcia-Martin:2011iqs,
    author = "Garcia-Martin, R. and Kaminski, R. and Pelaez, J. R. and Ruiz de Elvira, J. and Yndurain, F. J.",
    title = "{The Pion-pion scattering amplitude. IV: Improved analysis with once subtracted Roy-like equations up to 1100 MeV}",
    eprint = "1102.2183",
    archivePrefix = "arXiv",
    primaryClass = "hep-ph",
    doi = "10.1103/PhysRevD.83.074004",
    journal = "Phys. Rev. D",
    volume = "83",
    pages = "074004",
    year = "2011"
}

@article{Blackstone:2024ouf,
    author = "Blackstone, Patrick J. and Tarr{\'u}s Castell{\`a}, Jaume and Passemar, Emilie and Zupan, Jure",
    title = "{Hadronic Decays of a Higgs-mixed Scalar}",
    eprint = "2407.13587",
    archivePrefix = "arXiv",
    primaryClass = "hep-ph",
    month = "7",
    year = "2024"
}

@article{Colangelo:2018mtw,
    author = "Colangelo, Gilberto and Hoferichter, Martin and Stoffer, Peter",
    title = "{Two-pion contribution to hadronic vacuum polarization}",
    eprint = "1810.00007",
    archivePrefix = "arXiv",
    primaryClass = "hep-ph",
    reportNumber = "INT-PUB-18-048",
    doi = "10.1007/JHEP02(2019)006",
    journal = "JHEP",
    volume = "02",
    pages = "006",
    year = "2019"
}

@article{Khodjamirian:2009ys,
    author = "Khodjamirian, A. and Klein, Ch. and Mannel, Th. and Offen, N.",
    title = "{Semileptonic charm decays $D \to  \pi \ell \nu_\ell $
    and $D \to K \ell \nu_\ell$ from QCD Light-Cone Sum Rules}",
    eprint = "0907.2842",
    archivePrefix = "arXiv",
    primaryClass = "hep-ph",
    reportNumber = "SI-HEP-2009-06, LPT-09-60",
    doi = "10.1103/PhysRevD.80.114005",
    journal = "Phys. Rev. D",
    volume = "80",
    pages = "114005",
    year = "2009"
}

@article{Cheng:2020vwr,
    author = "Cheng, Shan and Khodjamirian, Alexander and Rusov, Aleksey V.",
    title = "{Pion light-cone distribution amplitude from the pion electromagnetic form factor}",
    eprint = "2007.05550",
    archivePrefix = "arXiv",
    primaryClass = "hep-ph",
    reportNumber = "SI-HEP-2020-15, P3H-20-032, IPPP/20/27",
    doi = "10.1103/PhysRevD.102.074022",
    journal = "Phys. Rev. D",
    volume = "102",
    number = "7",
    pages = "074022",
    year = "2020"
}

@article{BaBar:2012bdw,
    author = "Lees, J. P. and others",
    collaboration = "BaBar",
    title = "{Precise Measurement of the $e^+ e^- \to \pi^+\pi^- (\gamma)$ Cross Section with the Initial-State Radiation Method at BABAR}",
    eprint = "1205.2228",
    archivePrefix = "arXiv",
    primaryClass = "hep-ex",
    reportNumber = "BABAR-PUB-12-003",
    doi = "10.1103/PhysRevD.86.032013",
    journal = "Phys. Rev. D",
    volume = "86",
    pages = "032013",
    year = "2012"
}

@article{Hoferichter:2018zwu,
    author = "Hoferichter, Martin and Kubis, Bastian and Ruiz de Elvira, Jacobo and Stoffer, Peter",
    title = "{Nucleon Matrix Elements of the Antisymmetric Quark Tensor}",
    eprint = "1811.11181",
    archivePrefix = "arXiv",
    primaryClass = "hep-ph",
    reportNumber = "INT-PUB-18-057",
    doi = "10.1103/PhysRevLett.122.122001",
    journal = "Phys. Rev. Lett.",
    volume = "122",
    number = "12",
    pages = "122001",
    year = "2019",
    note = "[Erratum: Phys.Rev.Lett. 124, 199901 (2020)]"
}

@article{Bruch:2004py,
    author = "Bruch, Christine and Khodjamirian, Alexander and Kuhn, Johann H.",
    title = "{Modeling the pion and kaon form factors in the timelike region}",
    eprint = "hep-ph/0409080",
    archivePrefix = "arXiv",
    reportNumber = "TTP-04-20, SI-HEP-2004-09, TTP04-20",
    doi = "10.1140/epjc/s2004-02064-3",
    journal = "Eur. Phys. J. C",
    volume = "39",
    pages = "41--54",
    year = "2005"
}

@article{Bourrely:2008za,
    author = "Bourrely, Claude and Caprini, Irinel and Lellouch, Laurent",
    title = "{Model-independent description of B ---{\ensuremath{>}} pi l nu decays and a determination of |V(ub)|}",
    eprint = "0807.2722",
    archivePrefix = "arXiv",
    primaryClass = "hep-ph",
    reportNumber = "CPT-P36-2007",
    doi = "10.1103/PhysRevD.82.099902",
    journal = "Phys. Rev. D",
    volume = "79",
    pages = "013008",
    year = "2009",
    note = "[Erratum: Phys.Rev.D 82, 099902 (2010)]"
}

@article{Sjostrand:2014zea,
    author = {Sj{\"o}strand, Torbj{\"o}rn and Ask, Stefan and Christiansen, Jesper R. and Corke, Richard and Desai, Nishita and Ilten, Philip and Mrenna, Stephen and Prestel, Stefan and Rasmussen, Christine O. and Skands, Peter Z.},
    title = "{An introduction to PYTHIA 8.2}",
    eprint = "1410.3012",
    archivePrefix = "arXiv",
    primaryClass = "hep-ph",
    reportNumber = "LU-TP-14-36, MCNET-14-22, CERN-PH-TH-2014-190, FERMILAB-PUB-14-316-CD, DESY-14-178, SLAC-PUB-16122",
    doi = "10.1016/j.cpc.2015.01.024",
    journal = "Comput. Phys. Commun.",
    volume = "191",
    pages = "159--177",
    year = "2015"
}

@article{Grossman:2025uwz,
    author = "Grossman, Yuval and Leo, Paolo and Martini, Alberto and Papiri, Guglielmo and Rostomyan, Armine",
    title = "{CP violation in decays into states with neutral kaons}",
    eprint = "2509.07071",
    archivePrefix = "arXiv",
    primaryClass = "hep-ph",
    doi = "10.1007/JHEP04(2026)179",
    journal = "JHEP",
    volume = "04",
    pages = "179",
    year = "2026"
}

@article{Belle-II:2023cal,
    author = "Wemmer, F. and others",
    collaboration = "Belle-II",
    title = "{Photon Reconstruction in the Belle~II Calorimeter Using Graph Neural Networks}",
    eprint = "2306.04179",
    archivePrefix = "arXiv",
    primaryClass = "hep-ex",
    doi = "10.1007/s41781-023-00105-w",
    journal = "Comput. Softw. Big Sci.",
    volume = "7",
    number = "1",
    pages = "13",
    year = "2023"
}

@article{FermilabLattice:2022gku,
    author = "Bazavov, Alexei and others",
    collaboration = "Fermilab Lattice, MILC",
    title = "{D-meson semileptonic decays to pseudoscalars from four-flavor lattice QCD}",
    eprint = "2212.12648",
    archivePrefix = "arXiv",
    primaryClass = "hep-lat",
    reportNumber = "MIT-CTP/5513, FERMILAB-PUB-22-943-T",
    doi = "10.1103/PhysRevD.107.094516",
    journal = "Phys. Rev. D",
    volume = "107",
    number = "9",
    pages = "094516",
    year = "2023"
}

@article{Bansal:2025hcf,
    author = "Bansal, Anshika and Khodjamirian, Alexander and Mannel, Thomas",
    title = "{$D\to P\ell^+\ell^-$ decays assisted by QCD light-cone sum rules}",
    eprint = "2505.21369",
    archivePrefix = "arXiv",
    primaryClass = "hep-ph",
    doi = "10.1007/JHEP08(2025)026",
    journal = "JHEP",
    volume = "08",
    pages = "026",
    year = "2025"
}

@misc{RKthesis,
  author       = {Kellermann, Ryan },
  title        = {{The Decay $D^0\to \pi^-\pi^0
  \ell^+\nu_\ell$}},
  howpublished = {{Master Thesis, Technical University of Dortmund}},
  year         = {2020}
}

@article{RKAKGTX,
    author = "Kellermann,Ryan and Khodjamirian, Alexander and
Tetlalmatzi-Xolocotzi,Gilberto",
    title = "{ Dipion distribution amplitudes from the $D\to \pi\pi
\ell\nu_\ell$ decay (in preparation)}"
}

\end{document}